\documentclass[aps,prx,reprint,superscriptaddress,nofootinbib,floatfix,longbibliography]{revtex4-2}
\usepackage[T1]{fontenc}
\usepackage{amsmath,amssymb,bm,graphicx,booktabs}
\usepackage{placeins}
\usepackage[colorlinks,citecolor=blue,linkcolor=blue,urlcolor=blue]{hyperref}
\usepackage{soul}
\usepackage{xcolor}
\graphicspath{{figures/}}

\begin{document}
\title{Self-Binding and Chiral Pairing in
Microwave-Shielded Fermionic Polar Molecules:
Physics-Guided Neural Quantum States}
\author{Leonard Paul Bleiziffer}
\affiliation{Institute of Theoretical Physics, Chinese Academy of Sciences, Beijing 100190, China}
\affiliation{School of Physical Sciences, University of Chinese Academy of Sciences, Beijing 100190, China}
\author{Lei Wang}
\email{wanglei@iphy.ac.cn}
\affiliation{Institute of Physics, Chinese Academy of Sciences, Beijing 100190, China}
\author{Tao Shi}
\email{tshi@itp.ac.cn}
\affiliation{Institute of Theoretical Physics, Chinese Academy of Sciences, Beijing 100190, China}
\affiliation{School of Physical Sciences, University of Chinese Academy of Sciences, Beijing 100190, China}

\begin{abstract}
Strong attraction can enhance $p$-wave pairing in microwave-shielded fermionic polar molecules while also favoring self-bound droplets. We develop
a neural quantum-state description of this competition in
quasi-two-dimensional fermionic molecules at zero temperature.
A compact Pfaffian--Jastrow ansatz with about $300$
parameters captures the principal physical signatures of a message--passing backflow representation containing about $8000$
parameters, while allowing for an explicit interpretation of pairing
and short-range correlations. An analytic core factor imposes the
short-distance asymptotics and stabilizes optimization.
We resolve the finite-system gas--droplet crossover in periodic
and trapped geometries. Density correlations and connected
structure factors distinguish internal clustering from collective
center-of-mass motion, revealing compact droplets even when the
laboratory density remains uniform. For droplets much smaller
than the confinement scales, their intrinsic structure factors
agree closely across the two geometries and resemble those of
finite helium droplets. In the extended gas, symmetry resolution
and the two-body density matrix identify chiral $p_x\pm ip_y$
pairing. Shell--corrected odd--even energy staggering yields
finite-size gap estimates reaching about $4\%$ of
the Fermi energy, consistent in scale with an independent
Fermi-hypernetted-chain calculation near the homogeneous-fluid
instability. The selected chiral states are accurately reconstructed
as number-projected Bardeen--Cooper--Schrieffer references dressed
by Jastrow correlations. A common continuum occupation profile
captures most of the particle-number dependence of the reference
pair spectra and permits their continuation to larger systems.
Together with finite-size spectral-weight trends, this supports
an estimated thermodynamic condensate fraction of $0.083$ for
the correlated state. 

\end{abstract}
\maketitle

\section{Introduction}
\label{sec:introduction}

Two-dimensional (2D) chiral $p$-wave superfluids have attracted sustained interest since the connection between their weak-pairing phase, Majorana zero modes, and non-Abelian vortex statistics was established more than two decades ago~\cite{readPairedStatesFermions2000,ivanovNonAbelianStatistics2001}. The nonlocal encoding of quantum information in Majorana modes
and its manipulation through non-Abelian braiding provide
building blocks for topological quantum
computation~\cite{nayakNonAbelianAnyons2008}. Signatures of chiral superconductivity have recently been reported in rhombohedral graphene~\cite{hanSignaturesChiralSuperconductivity2025}.
Ultracold polar molecules offer a distinct and promising route to chiral
$p$-wave superfluidity because their long-range interactions can
support pairing between identical fermions~
\cite{cooperStableTopologicalSuperfluid2009,levinsenTopologicalSuperfluid2011}. Realizing an appreciable pairing scale, however, requires sufficiently strong attraction while maintaining collisional stability and controlling competing many-body instabilities.

Recent experimental progress with microwave-shielded polar molecules (MSPMs) has brought this problem within reach~\cite{schindewolfStronglyDipolarMolecular2026}.
Microwave shielding suppresses close molecular encounters and the associated inelastic losses.
Its experimental demonstration~\cite{andereggObservationMicrowaveShielding2021} was followed by evaporative cooling of fermionic molecules to quantum degeneracy~\cite{schindewolfEvaporationMicrowaveShielded2022} and the preparation of collisionally stable gases of bosonic NaCs and NaRb molecules~\cite{bigagliCollisionallyStableGas2023,linMicrowaveShieldingBosonic2023}.
The observation of field-linked resonances and the association of ultracold tetratomic molecules further demonstrate control over the attractive interaction and molecular binding~\cite{chenFieldLinkedResonances2023,chenUltracoldFieldLinkedTetratomic2024}.
Dual-microwave dressing provides additional control by tuning the long-range interaction while maintaining a repulsive shielding core~\cite{dengTwoManybodyPhysics2025,karmanDoubleMicrowaveShielding2025}.
This approach has enabled molecular Bose--Einstein condensates~\cite{bigagliObservationBoseEinstein2024,shiBoseEinsteinCondensateNaRb2026}, strong loss suppression over a broad range of dipolar interactions~\cite{yuanExtremeLossSuppression2026}, and self-bound droplets of bosonic molecules~\cite{zhangObservationSelfBoundDroplets2026,shiBoseEinsteinCondensateNaRb2026}.
In fermionic molecules, the recent observation of a controllable Fermi-surface deformation provides a direct many-body signature of the tunable dipolar interaction~\cite{biswasControlledSymmetryBreaking2026}.

These advances make the competition between pairing and self-binding a central issue.
The attraction that enhances Cooper pairing can also favor a dense droplet, whose equilibrium is governed by attraction, Fermi pressure, and the short-range shielding repulsion.
This competition connects molecular Fermi gases to the physics of strongly correlated quantum liquids such as $^3$He~\cite{vollhardtSuperfluidPhasesHelium2013}.
Microscopic interaction models have established the prospects for molecular $p$-wave pairing~\cite{dengEffectivePotentialSuperfluidity2023,dengTwoManybodyPhysics2025}, while studies of bosonic MSPMs have revealed correlated condensates, self-bound droplets, and ordered phases~\cite{jinBoseEinsteinCondensatesMicrowaveShielded2025,langenDipolarDropletsStrongly2025,ciardiSelfBoundSuperfluidMembranes2025,zhangQuantumPhasesFiniteTemperature2025,zhangSupersolidPhasesMicrowaveShielded2025}.
Few-body studies have also identified bound structures with an effective one-dimensional character~\cite{shiUniversalBoundStates2026,wangInteractionInducedDimensionReduction2026}.
For quasi-2D fermionic molecules, a quantitative treatment must establish how the spatial reorganization into a droplet competes with pairing in the extended fluid.

Our companion Fermi-hypernetted-chain (FHNC) study treats correlations, density response, and $p$-wave pairing in the homogeneous fluid~\cite{shiWherePWaveSuperfluid2026}.
It finds the largest pairing gap near the boundary of local stability, where attractive correlations are strong but the fluid is close to a long-wavelength density instability.
The homogeneous formulation identifies this instability but does not determine the structure and correlations of self-bound configurations.
A complementary many-body approach must therefore accommodate both extended and clustered states and resolve pairing without imposing spatial homogeneity.
This is also essential for interpreting finite systems, where a compact droplet can have a translationally invariant many-body state and a uniform laboratory-frame density because its center of mass (COM) is delocalized.

Neural quantum states (NQSs) provide flexible variational
representations for correlated many-body
wave functions~\cite{carleoSolvingQuantumManyBody2017,
pfauInitioSolutionManyelectron2020,
pesciaNeuralnetworkQuantumStates2022,weizhang2026},
with applications to fermionic
pairing~\cite{kimNeuralnetworkQuantumStates2024,louNeuralWaveFunctions2024,liAttentionAllYou2025} and bosonic molecular
droplets~\cite{freitasHowDipolarInteractions2026}. Here, we develop a unified NQS description of self-binding and chiral pairing in single-component fermionic MSPMs at zero temperature in a quasi-2D geometry. 
We construct two neural-network ans\"atze: a compact
Pfaffian--Jastrow multilayer perceptron representation (PfJMLP),
whose neural networks take the coordinates of individual particles
or particle pairs as input, and a more expressive
Pfaffian--Jastrow backflow representation (PfJB), whose orbital
and correlation functions also depend on the positions of
the surrounding particles.
The implementations contain approximately $300$ and $8000$ variational parameters, respectively.
PfJMLP captures the same principal physical signatures as PfJB with substantially fewer variational parameters, while its explicit orbital structure and pairwise Jastrow factor also allow a
direct physical interpretation of pairing and short-range
correlations. The additional flexibility of PfJB yields further energetic
improvements in some regimes and provides a general variational
benchmark for the compact, physically motivated PfJMLP ansatz. 

Physical information is also important for stable optimization and Monte Carlo sampling.
For repulsive interactions $V(s)\propto s^{-p}$ with $p>2$,
an analytic core Jastrow factor builds in the short-distance
two-body behavior needed for the kinetic energy to cancel
the leading potential divergence, suppressing rare, exceptionally
large local energies that can otherwise destabilize optimization.
Further, particle-transfer moves help improve ergodicity in sampling by facilitating
transitions between gas-like, droplet-like, and fragmented particle
configurations encountered during optimization that are difficult to explore through local displacements alone.

We first characterize the finite-system gas--droplet crossover in a periodic box and a harmonic trap.
The optimized energies and contraction of the relative coordinates identify self-binding, while intrinsic densities, pair correlations, and connected structure factors distinguish internal clustering from collective COM motion.
In particular, a large low-momentum structure factor in the box can arise from the freely distributed position of a compact droplet. For droplets much smaller than the box size and trap
oscillator length, removing the COM contribution reveals
closely agreeing internal correlations in the two geometries.
Their intrinsic structure factors also resemble those of
finite helium droplets~\cite{fabrociniIntroductionModernMethods2002}. These results establish how a self-bound quantum liquid can be identified even when the finite-system state preserves translational symmetry.

We then examine pairing in the extended gas under dual-microwave shielding.
Rotation and mirror projection resolve the finite-system symmetry sectors and distinguish opposite chiral branches from symmetry-restored combinations of degenerate states in the ground state manifold. The optimized energies exhibit the odd--even staggering
associated with the occupied zero-momentum mode of the
weak-pairing state. The resulting finite-size gap estimates reach approximately $0.04\varepsilon_F$, where $\varepsilon_F$ is the Fermi energy, and agree in scale with the companion FHNC prediction near the homogeneous-fluid instability.
The two-body density matrix (TBDM) also reveals a dominant coherent pair mode with the phase winding of chiral $p_x\pm ip_y$ pairing.
The explicit orbital structure of PfJMLP further permits a high-overlap reconstruction of the selected chiral states as number-projected Bardeen--Cooper--Schrieffer (BCS) references dressed by Jastrow correlations. 
This representation separates the coherent pairing structure
from the additional short-range correlations introduced by
the Jastrow factor.
A single momentum-occupation profile describes the BCS reference
states across different particle numbers, accounts for most of
the variation in their leading TBDM eigenvalues, and allows us
to extend the reference model to larger systems.
Combining this continuation with the
observed finite-size trends in the relative spectral weights
supports an estimate $f_c^{\mathrm{PfJMLP}}\simeq0.083$
for the thermodynamic condensate fraction of the full
correlated state.

Section~\ref{sec:method} presents the model and NQS framework,
Sec.~\ref{sec:results} characterizes the gas--droplet crossover,
and Sec.~\ref{sec:pwave} examines chiral pairing and pair
condensation. Section~\ref{sec:conclusion} summarizes the main
findings and discusses future directions. Technical details
and additional results are provided in the Appendices.

\section{Model and NQS method}
\label{sec:method}

We consider $N$ identical single-component fermions of mass $M$ confined to a quasi-2D geometry. Their in-plane motion is governed by
\begin{equation}
 H=-\frac{\hbar^2}{2M}\sum_i\nabla_i^2
   +\sum_i V_{\mathrm{trap}}(\mathbf r_i)
   +\sum_{i<j}V(\mathbf r_i-\mathbf r_j),
 \label{eq:H}
\end{equation}
where $\nabla_i=\nabla_{\mathbf r_i}$, $\mathbf r_i\in\mathbb R^2$, $V_{\mathrm{trap}}(\mathbf r)$ denotes the external trapping potential, and
$V(\mathbf r_i-\mathbf r_j)$ represents the effective interaction obtained after averaging over the confined transverse motion.
We set $\hbar=1$ in the numerical calculations and restore physical units when presenting the results.

We study droplet formation in two complementary geometries,
a periodic box and a harmonic trap, while investigating pairing only in the periodic box. In a square periodic
box of side length $L$, $V_{\mathrm{trap}}=0$, and pair separations
$\mathbf r_i-\mathbf r_j$ are evaluated using the minimum-image
convention~\cite{Allen:152581}. This finite-volume geometry
accommodates both extended states and internally localized
clusters. We also consider an isotropic harmonic trap,
$V_{\mathrm{trap}}(\mathbf r)=M\omega_0^2 r^2/2$, without a finite
simulation cell. Comparing the two geometries allows us to
characterize the internal structure of compact droplets and
assess its dependence on in-plane confinement.

\subsection{Pfaffian--Jastrow wave functions with neural-network correlations}
\label{sec:ansatz}

We represent the many-body wave function by a Pfaffian--Jastrow ansatz,
\begin{equation}
 \Psi_\theta(\mathbf R)=
 e^{J_\theta(\mathbf R)}\operatorname{Pf}A_\theta(\mathbf R),
 \label{eq:ansatz}
\end{equation}
where $\mathbf R=(\mathbf r_1,\ldots,\mathbf r_N)$. The real Jastrow exponent $J_\theta(\mathbf R)$ introduces
correlations beyond those captured by the antisymmetric Pfaffian
reference state, which provides a flexible representation of pairing~\cite{bajdichPfaffianPairing2006,bajdichPfaffianPairingBackflow2008,kimNeuralnetworkQuantumStates2024,kimVariationalMonteCarlo2026}. The antisymmetric matrix $A_\theta$ has the block structure
\begin{equation}
A_\theta=
\begin{pmatrix}
\Phi_\theta&X_\theta\\
-X_\theta^{\mathsf T}&0
\end{pmatrix},
\label{eq:A}
\end{equation}
The elements $\Phi_{\theta,ij}=\phi_\theta(\mathbf r_i,\mathbf r_j)=-\Phi_{\theta,ji}$ and $X_{\theta,ia}=\chi_\theta^{(a)}(\mathbf r_i)$ describe pair and unpaired orbitals, respectively, with $a=1,...,n_u$. We choose $0\leq n_{\rm u}\leq N$ unpaired orbitals such that $N+n_{\rm u}$ is even. The real vector $\theta\in\mathbb R^P$ contains all trainable parameters, including those specifying complex orbital amplitudes, where $P$ is the number of variational parameters. Next, we consider the detailed construction of the PfJMLP and PfJB wavefunctions.

\subsubsection{Pfaffian--Jastrow multilayer perceptron}
\label{sec:PfJMLP}

In PfJMLP, multilayer perceptrons (MLPs)~\cite{hornikApproximationCapabilitiesMultilayer1991} parametrize the Jastrow exponent and the orbitals in $A_\theta(\mathbf R)$. In the periodic geometry, the translationally invariant pair orbital $\phi_\theta(\mathbf r_i-\mathbf r_j)$ depends only on the relative coordinate, and therefore its Fourier transform describes pairing between opposite momenta
$(\mathbf k,-\mathbf k)$. For single-component fermions, antisymmetry requires its zero-momentum component to vanish. For odd $N$, we introduce the constant unpaired orbital
$\chi^{(0)}(\mathbf r_i)=1$, so the Pfaffian reference contains an occupied zero-momentum mode and $(N-1)/2$ pairs. The resulting correlated state is translationally invariant. For even $N$, additionally to the constant orbital $\chi^{(0)}$ we introduce one trainable unpaired orbital $\chi_\theta(\mathbf r_i)$, so that the Pfaffian reference contains two unpaired orbitals and $(N-2)/2$ pairs. Note that we impose no translational or $C_4$ rotational symmetry
constraints on the trainable unpaired orbital. The relevant momentum or rotational symmetry sectors of PfJMLP can be resolved
by projection, as discussed in Sec.~\ref{symmetry}.

For harmonic confinement and interactions depending only on relative coordinates, the COM motion separates exactly. We define the COM coordinate $\mathbf R_{\mathrm{COM}}=\sum_i\mathbf r_i/N$ and relative coordinates $\mathbf X=(\mathbf x_1,\ldots,\mathbf x_N)$, where $\mathbf x_i=\mathbf r_i-\mathbf R_{\mathrm{COM}}$
and $\sum_i\mathbf x_i=0$. The variational wave function can then be factorized as
\begin{equation}
\Psi_\theta(\mathbf R)
=
e^{-\frac{N}{2a_0^2}|\mathbf R_{\mathrm{COM}}|^2}
\Psi_\theta^{\mathrm{int}}(\mathbf X),
\label{eq:trapinternal}
\end{equation}
where $a_0=\sqrt{\hbar/(M\omega_0)}$ is the harmonic oscillator length, and the internal wave function $\Psi_\theta^{\mathrm{int}}(\mathbf X)=e^{J_\theta^{\mathrm{int}}(\mathbf X)}
\operatorname{Pf}A_\theta(\mathbf X)$ contains all interaction-induced correlations. In this geometry, we use one trainable unpaired orbital
$\chi_\theta(\mathbf x_i)$ for odd $N$ and set $n_u=0$ for even $N$. In the limit of turning off the trap potential, as $a_0\to\infty$, the COM confinement vanishes and the COM becomes
delocalized, restoring translational invariance, while an internally
bound state can keep its finite intrinsic size.

We now construct the single-particle orbitals $\chi_\theta$, pairing orbital $\phi_\theta$, and Jastrow exponent $J_\theta$ using MLPs. For both the periodic box and harmonic trap geometries, the trainable unpaired orbitals are represented as
\begin{equation}
\chi_\theta(\mathbf r_i)=
\mu_\theta(\mathbf f_i^{\mathrm{box}}),\qquad
\chi_\theta(\mathbf x_i)=
\mu_\theta(\mathbf f_i^{\mathrm{trap}}),
\label{eq:singleorbital}
\end{equation}
where $\mu_\theta:\mathbb R^{d_1}\rightarrow\mathbb C$ is an MLP, and the corresponding one-particle feature vectors are
\begin{equation}
\mathbf f_i^{\mathrm{box}}
=
\left(
\sin\frac{2\pi\mathbf r_i}{L},
\cos\frac{2\pi\mathbf r_i}{L}
\right),
\qquad
\mathbf f_i^{\mathrm{trap}}
=
\frac{\mathbf x_i}{a_0}.
\label{eq:onefeatures}
\end{equation}
The sine and cosine act componentwise, giving $d_1=4$ for the
periodic box and $d_1=2$ for the harmonic trap.
The box features $\mathbf f_i^{\mathrm{box}}$ enforce periodicity, while the trap features $\mathbf f_i^{\mathrm{trap}}$ depend only on the internal coordinates. Network architectures and optimization settings are summarized in Table~\ref{tab:numerics} of Appendix~\ref{app:numerics}.

We enforce pair antisymmetry explicitly through
\begin{equation}
\phi_\theta(\mathbf r_i,\mathbf r_j)
=
\nu_\theta(\mathbf f_{ij})
-
\nu_\theta(\mathbf f_{ji}),
\label{eq:pairorbital}
\end{equation}
with an MLP $\nu_\theta:\mathbb R^{d_2}\rightarrow\mathbb C$. For the periodic box and the harmonic trap, the two-particle features are
\begin{equation}
\mathbf f_{ij}^{\mathrm{box}}
=
\left(
\sin\frac{2\pi\mathbf s_{ij}}L,
\cos\frac{2\pi\mathbf s_{ij}}L,
\frac{d_{\mathrm P}(\mathbf s_{ij})}{L}
\right),
\label{eq:two_featurebox}
\end{equation}
and
\begin{equation}
\mathbf f_{ij}^{\mathrm{trap}}
=
\left(
\frac{\mathbf C_{ij}}{a_0},
\frac{C_{ij}}{a_0},
\frac{\mathbf s_{ij}}{a_0},
\frac{s_{ij}}{a_0}
\right),
\label{eq:two_featuretrap}
\end{equation}
respectively. Here, $\mathbf s_{ij}=\mathbf r_j-\mathbf r_i$, $s_{ij}=|\mathbf s_{ij}|$, and $d_{\mathrm P}(\mathbf s)=(L/\pi)\left[\sum_{\mu=1}^{2}\sin^2\left(\pi s_\mu/L\right)\right]^{1/2}$
is a periodic distance~\cite{pesciaNeuralnetworkQuantumStates2022}. For the trap features, we define $\mathbf C_{ij}=(\mathbf x_i+\mathbf x_j)/2$ and $C_{ij}=|\mathbf C_{ij}|$. Thus, the dimensions of the two-particle features are $d_2=5$ and $d_2=6$ for the box and trap geometries, respectively. The box features $\mathbf f_{ij}^{\mathrm{box}}$ make the pairing
orbital translationally invariant and periodic, while the trap
features depend only on internal coordinates and preserve the
separation in Eq.~\eqref{eq:trapinternal}.

The Jastrow exponent is decomposed into three contributions, $J_\theta=J_{\mathrm{corr}}+J_{\mathrm{env}}+J_{\mathrm{core}}$, where $J_{\mathrm{corr}}$ describes the learned many-body correlations,
$J_{\mathrm{env}}$ provides a smooth envelope to facilitate optimization, and
$J_{\mathrm{core}}$ imposes the known short-distance asymptotic behavior induced by strongly repulsive interactions. The correlation term is constructed as
\begin{equation}
J_{\mathrm{corr}}=
\frac12\sum_{i<j}
\left[
\eta_\theta(\mathbf t_{ij})
+
\eta_\theta(\mathbf t_{ji})
\right],
\label{eq:Jcorr}
\end{equation}
where $\eta_\theta$ is a real-valued MLP mapping the bounded features $\mathbf t_{ij}=\mathbf f_{ij}/(1+|\mathbf f_{ij}|)$ to a real scalar. The absolute value and division in $\mathbf t_{ij}$ are applied componentwise, and the bounded representation $|\mathbf t_{ij}|<1$ prevents uncontrolled growth of the neural correlator at large distances. The explicit symmetrization guarantees invariance under particle exchange.

The envelope term is chosen according to the geometry, providing a length scale for sampling. In the box, we use
\begin{equation}
J_{\mathrm{env}}^{\mathrm{box}}=-\frac{\kappa_{\mathrm{rel}}}{2N}
\sum_{i<j}d_{\mathrm P}(\mathbf s_{ij})^2 ,
\label{eq:boxenvelope}
\end{equation}
where $\kappa_{\mathrm{rel}}$ is an unconstrained real variational parameter.
A positive initial value of $\kappa_{\mathrm{rel}}$ favors compact droplet-like configurations without fixing their COM. This initialization helps the optimization explore clustered
states and reduces the risk of becoming trapped in diffuse
configurations or metastable high-energy states associated with
fragmented clusters. As $\kappa_{\mathrm{rel}}\rightarrow0$, the
envelope no longer favors localization, allowing the same
optimization procedure to explore the gas regime. For the trap, the envelope takes the form
\begin{equation}
J_{\mathrm{env}}^{\mathrm{trap}}
=
-\frac{N}{2a_0^2}|\mathbf R_{\mathrm{COM}}|^2
-\frac{\kappa_{\mathrm{int}}}{2}\sum_i|\mathbf x_i|^2 ,
\label{eq:envelopes}
\end{equation}
where $\kappa_{\mathrm{int}}>0$ is trainable and the first term corresponds to the factored out COM contribution in Eq.~\eqref{eq:trapinternal}. This term sets the
spatial scale of the initial sampling and suppresses configurations
with widely separated particles in the initial unoptimized wave function.

Although neural wave functions can learn Coulomb cusps without an explicit cusp factor~\cite{pfauInitioSolutionManyelectron2020}, our tests show that, for interactions of the form
$V(\mathbf s_{ij})\sim b s_{ij}^{-p}$ with $p>2$, such as the interaction of MSPMs~\cite{dengEffectivePotentialSuperfluidity2023,dengTwoManybodyPhysics2025}, learning the short-range behavior solely from an unconstrained network produces rare but exceptionally large local-energy outliers, leading to unstable optimization updates. 
This motivates constructing the short-range factor from the
two-body Schr\"odinger equation in the $|m|=1$ angular momentum
channel and incorporating it into the many-body ansatz through a pairwise core Jastrow factor.

As derived in Appendix~\ref{app:core}, we thus impose the leading short-range behavior analytically through
$J_{\mathrm{core}}(\mathbf R)=\sum_{i<j}j_{\mathrm{core}}(s_{ij})$, where
\begin{equation}
j_{\mathrm{core}}(s_{ij})
=
\log K_{1/q}\!\left(\alpha_\mathrm{core} s_{ij}^{-q}\right)
-\log s_{ij},
\label{eq:Jcore}
\end{equation}
with $q=(p-2)/2$, $\alpha_{\mathrm{core}}=\sqrt{Mb}/q$, and $K_\nu(z)$ denoting the modified Bessel function of the second kind. Note that in the box $s_{ij}$ is replaced by the periodic distance $d_\mathrm{P}(s_{ij})$. When two particles approach each other while remaining separated
from the others, the Pfaffian generically vanishes linearly with
their separation $s$ because of fermionic antisymmetry.
This factor of $s$ cancels the $1/s$ in
$\exp[j_{\mathrm{core}}(s)]$, leaving the short-distance radial
form of the decaying two-body $|m|=1$ solution $K_{1/q}(\alpha_\mathrm{core} s_{ij}^{-q})$.
The relative kinetic contribution then cancels the leading
repulsion $bs^{-p}$ in the local energy.
Other many-body contributions may still produce weaker
power-law divergences, such as $s^{-t}$ with $0<t<p$.
However, the exponential factor
$\exp[-\alpha_{\mathrm{core}}s^{-q}]$ in the wave function
makes such close encounters sufficiently rare that these
remaining divergences give finite contributions to both
the energy and the local-energy variance.
At large $s$, $K_{1/q}(\alpha_{\mathrm{core}}s^{-q})\propto s$, so
$j_{\mathrm{core}}(s)$ approaches a constant that can be absorbed
into the normalization of the wave function. Correlations beyond
the shielding core therefore remain variationally determined by
the other components of the ansatz.

\subsubsection{Pfaffian--Jastrow Backflow}
\label{sec:backflow}

To test whether the compact, physically interpretable PfJMLP ansatz
captures the relevant many-body correlations, we introduce PfJB
as a more expressive fermionic NQS benchmark. Its backflow construction
makes the features entering the orbitals and Jastrow correlator depend
on the full configuration $\mathbf R$, extending the variational
description beyond PfJMLP's one- and two-particle input features.
The expressive power of configuration-dependent orbitals
is illustrated by the formal universality of generalized Slater
determinants with unrestricted permutation-equivariant orbitals,
which can represent any antisymmetric wave
function~\cite{pfauInitioSolutionManyelectron2020}.

In PfJB, we use the same orbital and Jastrow constructions of PfJMLP, with two modifications.
First, in the periodic box, we use only the constant unpaired orbital $\chi^{(0)}(\mathbf r)=1$ for odd $N$ and introduce no explicit unpaired orbital for even $N$ since the pairing orbital no longer explicitly pairs opposite momenta $\pm\mathbf k$. Second, message-passing interaction layers~\cite{kimNeuralnetworkQuantumStates2024} generate configuration-dependent one- and two-particle features $\mathbf h_i(\mathbf R)$ and $\mathbf g_{ij}(\mathbf R)$~\cite{pesciaMessagePassingNeural2024} replacing $\mathbf f_i$ and $\mathbf f_{ij}$ in the neural maps defining the Pfaffian entries and the learned Jastrow correlator. Thus, the same orbital and correlator parametrizations acquire dependence on the surrounding particles.

Using the inputs~\eqref{eq:onefeatures}, ~\eqref{eq:two_featurebox}, and ~\eqref{eq:two_featuretrap}, we initialize
\begin{equation}
\begin{aligned}
 \mathbf h_i^{(0)}&=(\mathbf f_i,W_1\mathbf f_i),\\
 \mathbf h_{ij}^{(0)}&=(\mathbf f_{ij},W_2\mathbf f_{ij}),
\end{aligned}
\label{eq:bfembedding}
\end{equation}
where $W_{1,2}$ are trainable linear embeddings and parentheses denote concatenation. At interaction layer $t>0$, the features are updated through message passing~\cite{kimNeuralnetworkQuantumStates2024}:
\begin{equation}
\begin{aligned}
 \mathbf m_{ij}^{(t)}
 &=\mathcal M_\theta^{(t)}
   (\mathbf h_i^{(t-1)},\mathbf h_j^{(t-1)},\mathbf h_{ij}^{(t-1)}),\\
 \mathbf h_i^{(t)}
 &=\left(\mathbf f_i,\mathcal H_{1,\theta}^{(t)}
   \left(\mathbf h_i^{(t-1)},\sum_{j=1}^N\mathbf m_{ij}^{(t)}\right)\right),\\
 \mathbf h_{ij}^{(t)}
 &=\left(\mathbf f_{ij},\mathcal H_{2,\theta}^{(t)}
   (\mathbf h_{ij}^{(t-1)},\mathbf m_{ij}^{(t)})\right).
\end{aligned}
\label{eq:bfmessages}
\end{equation}
The real vector-valued MLPs $\mathcal M_\theta^{(t)}$, $\mathcal H_{1,\theta}^{(t)}$, and $\mathcal H_{2,\theta}^{(t)}$ share parameters across particle labels within each layer. Exchanging particles $i$ and $j$ consistently exchanges the
corresponding features $\mathbf h_i\leftrightarrow\mathbf h_j$ and
$\mathbf h_{ij}\leftrightarrow\mathbf h_{ji}$.
The message-passing layers are therefore permutation equivariant,
preserving the antisymmetry of the Pfaffian--Jastrow wave function.

At the final interaction layer $T$, we define
\begin{equation}
 \mathbf h_i=\mathbf h_i^{(T)},\qquad
 \mathbf g_{ij}=(\mathbf h_i^{(T)},\mathbf h_j^{(T)},\mathbf h_{ij}^{(T)}),
\label{eq:bfoutputs}
\end{equation}
which enter the orbital and correlator networks as
\begin{equation}
\begin{aligned}
  \chi_i^{\mathrm{BF}}&=\mu_\theta(\mathbf h_i),\quad
  \phi_{ij}^{\mathrm{BF}}=\nu_\theta(\mathbf g_{ij})-\nu_\theta(\mathbf g_{ji}),\\
 J_{\mathrm{corr}}^{\mathrm{BF}}
 &=\frac12\sum_{i<j}\left[
 \eta_\theta(\mathbf t_{ij}^{\mathrm{BF}})
 +\eta_\theta(\mathbf t_{ji}^{\mathrm{BF}})\right],\quad
 \mathbf t_{ij}^{\mathrm{BF}}=\frac{\mathbf g_{ij}}{1+|\mathbf g_{ij}|}.
\label{eq:bfheads}
\end{aligned}
\end{equation}
The first relation in Eq.~\eqref{eq:bfheads} applies where a trainable unpaired orbital is used, and the constant box orbital $\chi^{(0)}=1$ remains fixed. The absolute value and division act componentwise.  All three neural maps now depend on the full configuration through their features, while explicit antisymmetrization of the pair orbital and symmetrization of the Jastrow correlator preserve the required exchange properties. Although the backflow Pfaffian can itself encode many-body
correlations~\cite{pfauInitioSolutionManyelectron2020,kimNeuralnetworkQuantumStates2024},
we still need the envelope and core Jastrow terms to facilitate optimization and impose the short-range asymptotic behavior, respectively.
The learned correlator $J_{\mathrm{corr}}^{\mathrm{BF}}$ is no
longer required to introduce many-body dependence, but we keep it for a direct comparison with PfJMLP.

Even though PfJB generally achieves lower variational energies, consistent with its enhanced flexibility, the comparison in Secs.~\ref{sec:results} and~\ref{sec:pwave} supports the conclusion that the compact PfJMLP ansatz already contains the essential variational structure required for the physics investigated here, despite using only approximately $300$ parameters compared with approximately $8000$ parameters in PfJB. Further, the explicit orbital structure $(\chi_\theta,\phi_\theta)$ and pairwise Jastrow factor $e^{J_\theta}$ of PfJMLP provide a more transparent physical interpretation of the underlying correlations as shown in Appendices~\ref{app:interpretation} and~\ref{app:orbital_BCS}.

\subsection{Variational Monte Carlo sampling}
\label{sec:vmc}

Given the variational wave function $\Psi_\theta(\mathbf R)$, we evaluate its energy using variational Monte Carlo (VMC),
\begin{equation}
 E_\theta=
 \frac{\langle\Psi_\theta|H|\Psi_\theta\rangle}
 {\langle\Psi_\theta|\Psi_\theta\rangle}
 =
 \mathbb E_{p_\theta}[E_{L,\theta}],
\label{eq:vmc}
\end{equation}
where $\mathbb E_{p_\theta}[O]
=
\int d\mathbf R\,p_\theta(\mathbf R)O(\mathbf R)$
denotes the expectation value over the probability distribution $p_\theta(\mathbf R)
=|\Psi_\theta(\mathbf R)|^2/\langle\Psi_\theta|\Psi_\theta\rangle$ with normalization $\langle\Psi_\theta|\Psi_\theta\rangle
=
\int d\mathbf R\,|\Psi_\theta(\mathbf R)|^2$. The local energy $E_{L,\theta}(\mathbf R)
\equiv H\Psi_\theta(\mathbf R)/\Psi_\theta(\mathbf R)$ reads
\begin{equation}
\begin{aligned}
 E_{L,\theta}(\mathbf R)=&
-\frac{1}{2M}
\frac{\nabla_{\mathbf R}^2\Psi_\theta(\mathbf R)}
{\Psi_\theta(\mathbf R)}
+\sum_iV_{\mathrm{trap}}(\mathbf r_i)\\
&+\sum_{i<j}V(\mathbf r_i-\mathbf r_j),
\end{aligned}
\label{eq:localenergy}
\end{equation}
where $\nabla_{\mathbf R}^2=\sum_i\nabla_i^2$. The kinetic contribution is evaluated by automatic differentiation
\cite{baydinAutomaticDifferentiationMachine2018} of the complex logarithmic wave function. In practice, we estimate the energy from $N_{\mathrm w}$ configurations $\mathbf R^{(a)}$ ($a=1,2,...,N_{\mathrm w}$) sampled from $p_\theta$ as $E_\theta=\sum_{a=1}^{N_{\mathrm w}}E_{L,\theta}(\mathbf R^{(a)})/N_{\mathrm w}$.
Although the local energy can be complex for an individual configuration, its exact expectation is real for a Hermitian Hamiltonian.

The walkers evolve under a Metropolis--Hastings sampler designed to efficiently explore the different length scales encountered in both gas and droplet regimes. In particular, the sampler must accommodate diffuse configurations, compact clusters, and metastable fragmented states that may appear during optimization. At each step, a new configuration $\mathbf R'$ is generated using one of three proposals further described below: an all-particle Gaussian move, a particle-transfer move, or a rigid COM move. Their selection probabilities $p_{\rm G}$, $p_{\rm tr}$, and $p_{\rm COM}$ satisfy $\sum_{\ell\in\{\rm G,tr,COM\}} p_\ell=1$.
For a proposal probability density $Q_\ell(\mathbf R'|\mathbf R)$, the acceptance probability is
\begin{equation}
 \mathcal A_\ell(\mathbf R\to\mathbf R')
 =
 \min\left\{1,
 \frac{|\Psi_\theta(\mathbf R')|^2}
      {|\Psi_\theta(\mathbf R)|^2}
 \frac{Q_\ell(\mathbf R|\mathbf R')}
      {Q_\ell(\mathbf R'|\mathbf R)}
 \right\},
\label{eq:MH}
\end{equation}
in order to fulfill detailed balance.

\emph{All-particle Gaussian move.}
This proposal updates all $dN$ coordinates simultaneously. Each particle is displaced independently according to $\mathbf r_i'=\mathbf r_i+w_{\mathrm a}\mathbf z_i$, where $w_{\mathrm a}$ is the move width and the random vectors $\mathbf z_i$ are sampled from the standard Gaussian distribution
$\mathcal N(\mathbf z;\mathbf 0,\mathbb I_d)$. We use the $d$-dimensional Gaussian probability density
\begin{equation}
 \mathcal N(\mathbf z;\boldsymbol\mu,\Sigma)
 =
 \frac{
 \exp\!\left[
 -\frac12(\mathbf z-\boldsymbol\mu)^{\mathsf T}
 \Sigma^{-1}(\mathbf z-\boldsymbol\mu)
 \right]}
 {\sqrt{(2\pi)^d\det\Sigma}},
\label{eq:normal}
\end{equation}
where $\boldsymbol\mu\in\mathbb R^d$ is the mean, $\Sigma$ is a symmetric positive-definite covariance matrix, and $\mathbb I_d$ is the $d$-dimensional identity matrix. Since the all-particle Gaussian proposal is symmetric, its acceptance probability becomes $\mathcal A_{\rm G}=\min\left\{1,|\Psi_\theta(\mathbf R')|^2/|\Psi_\theta(\mathbf R)|^2\right\}$.

\emph{Particle-transfer move.}
To improve ergodicity when sampling configurations containing separated clusters or compact droplets, we select a particle $i$ uniformly and propose a new position from
\begin{equation}
\begin{split}
 q_i(\mathbf r_i'|\mathbf R_{\bar i})={}&
 \frac{1-\epsilon}{N-1}\sum_{j\ne i}
 \mathcal N(\mathbf r_i';\mathbf r_j,w_{\mathrm t}^2\mathbb I_d)\\
 &+\epsilon\mathcal N(\mathbf r_i';\mathbf C_{\bar i},
 w_{\mathrm b}^2\mathbb I_d),
\end{split}
\label{eq:transfer}
\end{equation}
where $\mathbf R_{\bar i}$ denotes the unchanged particles and
$\mathbf C_{\bar i}=\sum_{j\ne i}\mathbf r_j/(N-1)$ is their COM. In the box, $\mathbf C_{\bar i}$ is computed after
minimum-image unwrapping, and the Gaussian densities are wrapped periodically replacing $\mathcal N(\mathbf z;\boldsymbol\mu,\Sigma)$ by $\sum_{n_1,\ldots,n_d=-2}^{2}
\mathcal N(\operatorname{MIC}(\mathbf z-\boldsymbol\mu)+L\mathbf n;\mathbf0,\Sigma)$, where $\operatorname{MIC}$ denotes the minimum-image convention. 
In Eq.~\eqref{eq:transfer}, the first term with weight $1-\epsilon$ and width $w_{\mathrm t}$ relocates the selected particle near another particle, which may
belong to a different cluster. Further, the second term with weight
$\epsilon$ and width $w_{\mathrm b}$ samples a broader region
around the COM of the unchanged particles.
Since $\mathbf R_{\bar i}$ is unchanged by the move, the acceptance probability becomes
\begin{equation}
 \mathcal A_{\rm tr}
 =
 \min\left\{
1,
\frac{|\Psi_\theta(\mathbf R')|^2}
     {|\Psi_\theta(\mathbf R)|^2}
\frac{q_i(\mathbf r_i|\mathbf R_{\bar i})}
     {q_i(\mathbf r_i'|\mathbf R_{\bar i})}
\right\},
\label{eq:mtransferaccept}
\end{equation}
where the proposal-density ratio is required because particle transfer is not a symmetric random walk. This move is particularly useful during optimization, when walkers
evolving through local displacements can remain trapped in fragmented
configurations and direct transfers between spatially separated clusters
can improve mixing.

\emph{Rigid COM move.}
This proposal is used only for the periodic box. We draw a displacement $\mathbf a$ uniformly from $[-L/2,L/2)^d$ and translate every particle according to $\mathbf r_i'=(\mathbf r_i+\mathbf a)\bmod L$. The proposal is symmetric and leaves all internal separations modulo the cell unchanged, giving the acceptance probability $\mathcal A_{\rm COM}=\min\left\{1,|\Psi_\theta(\mathbf R')|^2/|\Psi_\theta(\mathbf R)|^2\right\}$. For a translationally invariant probability density $|\Psi_\theta|^2$, every such move is accepted. The move samples the droplet position without changing its internal configuration and reduces dependence on the initial COM position.

The proposal widths $w_{\mathrm a}$ and $w_{\mathrm t}$ are
adapted during equilibration and optimization to maintain
suitable acceptance rates, while the broad component has
a fixed width $w_{\mathrm b}=L/4$ in the box and
$w_{\mathrm b}=a_0$ in the trap. Independently initialized chains are equilibrated before collecting samples. The proposal ranges and sampling lengths are summarized in Table~\ref{tab:numerics}, and the final measurements at fixed variational parameters are described in Appendix~\ref{app:numerics}.

\subsection{Imaginary-time optimization with stochastic reconfiguration}
\label{sec:SR}

We optimize the real variational parameters $\theta$ using the stochastic reconfiguration (SR) method
\cite{sorellaGeneralizedLanczosAlgorithm2001,
nightingaleOptimizationGroundExcitedState2001,
sorellaWeakBindingTwo2007}, which approximates normalized imaginary-time evolution by projecting it onto the variational manifold.
For a normalized state $|\Psi\rangle$, the imaginary-time evolution is
\begin{equation}
\partial_\tau|\Psi\rangle=-(H-\langle H\rangle)|\Psi\rangle,
\label{imtime}
\end{equation}
where the subtraction of $\langle H\rangle$ preserves the normalization of the state. For the variational state
$|\Psi\rangle=|\Psi_\theta\rangle/
\sqrt{\langle\Psi_\theta|\Psi_\theta\rangle}$,
projecting Eq.~\eqref{imtime} onto the tangent space spanned by
$|v_i\rangle=\partial_{\theta_i}|\Psi\rangle$, with the
physically irrelevant global-phase direction projected out,
gives the equations of motion~\cite{shiVariationalStudyFermionic2018,hacklGeometryVariationalMethods2020}
\begin{equation}
\sum_{j=1}^P S_{ij}\partial_\tau\theta_j
=
-\frac{1}{2}\partial_{\theta_i}E_\theta ,
\label{eq:EOM}
\end{equation}
where $O_i(\mathbf R)=\partial_{\theta_i}\ln\Psi_\theta(\mathbf R)$ and
$\bar O_i=O_i-\mathbb E_{p_\theta}[O_i]$. Thus, $S_{ij}=\operatorname{Re}\mathbb E_{p_\theta}[\bar O_i^*\bar O_j]$ is the real part of the quantum geometric tensor projected onto the variational manifold, and is obtained from the connected correlations of logarithmic derivatives.
We solve Eq.~\eqref{eq:EOM} using the finite-difference update
\begin{equation}
\delta \theta_i=\delta\tau u_i,\quad
\mathbf u=-S^{-1}\mathbf g,
\label{eq:SR_update}
\end{equation}
with components $g_i=\partial_{\theta_i}E_\theta/2=\operatorname{Re}\mathbb E_{p_\theta}
 [O_i^*(E_{L,\theta}-E_\theta)]$.

For neural-network wave functions, redundant parametrizations and finite sampling can make the metric $S$ singular or poorly conditioned. We diagonalize the sampled metric as $S\mathbf v_k=s_k\mathbf v_k$, with eigenvalues
$s_1\ge s_2\ge\cdots\ge0$ and orthonormal eigenvectors $\mathbf v_k$.
Keeping only the leading $m$ modes gives the SR update direction
\begin{equation}
 \mathbf u^{(m)}
 =
 -\sum_{k=1}^m
 \frac{\mathbf v_k^{\mathsf T}\mathbf g}
 {s_k+d_{\mathrm{SR}}}\mathbf v_k,
\label{eq:SRdirection}
\end{equation}
where $d_{\mathrm{SR}}>0$ is a fixed damping parameter. We control the truncation by comparing the displacement in parameter space with the induced change of the normalized quantum state. The Euclidean norm $\|\mathbf u^{(m)}\|_2$ measures the former, whereas $\|\mathbf u^{(m)}\|_S\equiv\sqrt{\mathbf u^{(m)\mathsf T}S\mathbf u^{(m)}}$
is the Fubini--Study norm
\cite{fubiniSullaTeoriaFunzioni1908,studyKrzesteWegeIm1905} of the induced state variation $\sum^{P}_{i=1} u^{(m)}_i\left\vert v_{i}\right\rangle$ in Hilbert space.
Their ratio $q_m\equiv
\|\mathbf u^{(m)}\|_2/\|\mathbf u^{(m)}\|_S$ quantifies the parameter displacement required for a given change of state in the chosen parametrization. A large $q_m$ signals a direction that changes the parameters substantially while producing only a small physical variation.
We therefore keep the largest number of modes satisfying $m_*=\max\{m:q_m\le q_{\max}\}$, where $q_{\max}$ is a cutoff.

The remaining scale of the update is determined by the local Fubini--Study step length $\Delta_{\mathrm{SR}}
=\sqrt{\delta\theta^{\mathsf T}S\delta\theta}=\delta\tau\|\mathbf u^{(m_*)}\|_S$. Thus, the damping $d_{\mathrm{SR}}$ regularizes the kept modes, $q_{\max}$ cuts off updates along poorly conditioned directions, and $\Delta_{\mathrm{SR}}$ controls the physical displacement of the variational state. The latter two parameters are adapted independently along each convergent trajectory to maintain stable and efficient optimization, as described in Appendix~\ref{app:numerics}. Their initial values are summarized in Table~\ref{tab:numerics}.

When the number of variational parameters $P$ exceeds the Monte Carlo batch size $N_{\mathrm w}$, directly constructing and inverting the $P\times P$ metric becomes inefficient. In this regime, we employ the minimum-step SR (MinSR) formulation
\cite{chenEmpoweringDeepNeural2024}, which solves the natural-gradient update in sample space and maps it back to parameter space. After each parameter update, we perform a fixed number of Metropolis steps in order to re-equilibrate to the new wavefunction and to obtain a new approximately independent batch of $N_\mathrm{w}$ configurations $\mathbf{R}^{(a)}$.

\section{Gas--droplet transition}
\label{sec:results}

We first apply the NQS approach to the gas--droplet transition of single-component MSPMs at zero temperature. The effective interaction between two molecules is obtained by averaging over the tightly confined transverse direction. The axially symmetric three-dimensional (3D) interaction is
\begin{equation}
 V_{\mathrm{3D}}(\mathbf r)=
 \frac{C_3}{r^3}(3\cos^2\vartheta-1)
 +\frac{1}{r^6}\sum_{l=0,2,4}C_{6l}Y_{l0}(\hat{\mathbf r}),
 \label{eq:V3D}
\end{equation}
where $r=|\mathbf r|$, $\hat{\mathbf r}=\mathbf r/r$, $\vartheta$ is the angle to the confinement $z$-axis, and $Y_{l0}$ are spherical harmonics. The coefficient $C_3$ determines the long-range dipolar interaction, while the coefficients $C_{6l}$ characterize the short-range shielding potential. These coefficients depend on the molecular
species and can be tuned through the microwave parameters
\cite{dengEffectivePotentialSuperfluidity2023,dengTwoManybodyPhysics2025}.
For the  unaveraged in-plane interaction $V_{\mathrm{3D}}(\boldsymbol\rho,z=0)$, we denote the position
of the potential minimum by $r=r_{\mathrm{min}}$.

A tight harmonic confinement along the $z$ direction restricts the molecules to the transverse oscillator ground state. For oscillator length $\sigma_z=\alpha r_{\mathrm{min}}$, the effective quasi-2D interaction is
\begin{equation}
 V_{\mathrm{2D}}(\rho)=
 \int_{-\infty}^{\infty}\frac{dz}{\sqrt{2\pi}\sigma_z}\,
 e^{-z^2/(2\sigma_z^2)}
 V_{\mathrm{3D}}(\boldsymbol\rho,z),
 \label{eq:V2D}
\end{equation}
where $\rho=|\boldsymbol\rho|$ is the in-plane separation. The competition between the attractive dipolar tail and shielding repulsion produces a minimum at $\rho=\sigma$. For the parameters
considered here, transverse averaging shifts the minimum outward,
so that $\sigma>r_{\mathrm{min}}$. We characterize the effective interaction by $\sigma$ and the dimensionless interaction strength $\lambda=
2|V_{\mathrm{2D}}(\sigma)|/E_\sigma$ corresponding to twice the attractive well depth with $E_\sigma=\hbar^2/(2M\sigma^2)$.
The remaining shape dependence on molecular species, microwave dressing and transverse confinement is specified in Appendix~\ref{app:interaction}. Varying $\lambda$ allows us to follow the evolution from an extended gas to a self-bound droplet.

In this section, we choose the transverse confinement such that $\alpha=0.4$. Lengths and energies are expressed in units of $r_0=10^3a_B$ and $E_0=\hbar^2/(Mr_0^2)$, respectively, where $a_B$ is the Bohr radius. We fix the particle number $N=21$, a closed-shell particle number in the noninteracting limit for both geometries. The periodic box has side length $L=100r_0$, and the harmonic trap has oscillator length $a_0=20r_0$, yielding comparable density scales in the two geometries in the noninteracting limit.

For the odd particle number considered here, PfJMLP
preserves translational invariance in the periodic box. To compare the two ans\"atze under the same symmetry constraint, we omit the absolute one-particle features $\mathbf f_i^{\mathrm{box}}$ from the initialization and subsequent updates of PfJB in Eqs.~\eqref{eq:bfembedding} and
\eqref{eq:bfmessages}. Consequently, its one-particle stream contains no absolute-coordinate information and is generated only through relative-coordinate messages, $\mathbf h_i^{(t)}=
\mathcal H_{1,\theta}^{(t)}
(\mathbf h_i^{(t-1)},\sum_j\mathbf m_{ij}^{(t)})$,
while the pair-feature stream remains unchanged. This construction
ensures that PfJB is invariant under a common
translation of all particles. Nevertheless, as shown below,
droplet formation can still be identified from individual Monte
Carlo configurations, density correlations, and structure
factors, because these quantities resolve clustering in the relative coordinates despite the translational invariance of the many-body
ground state. In the trap, the external potential explicitly breaks translational symmetry and localizes the COM around the trap center, with finite COM fluctuations. Both PfJMLP and PfJB maintain
the exact separation between COM and internal motion in
Eq.~\eqref{eq:trapinternal}.

For an optimized state $\Psi_{\mathrm{GS}}(\mathbf R)$, observables are evaluated as $\mathbb E_p[O]=\int d\mathbf R\,p_{\mathrm{GS}}(\mathbf R)O(\mathbf R)$, where $p_{\mathrm{GS}}(\mathbf R)
=|\Psi_{\mathrm{GS}}(\mathbf R)|^2/\langle\Psi_{\mathrm{GS}}|\Psi_{\mathrm{GS}}\rangle$.
The expectation values are obtained using the same Metropolis--Hastings sampler described in Sec.~\ref{sec:vmc}. For final measurements, the variational parameters are held fixed and we accumulate $M_{\mathrm w}=20000N_{\mathrm w}$ sampled configurations, where $N_{\mathrm w}$ is the batch size used during optimization.

\subsection{Energetics and real-space structure}
\label{GDenergy}

\begin{figure}[tbp]
\includegraphics[width=\columnwidth]{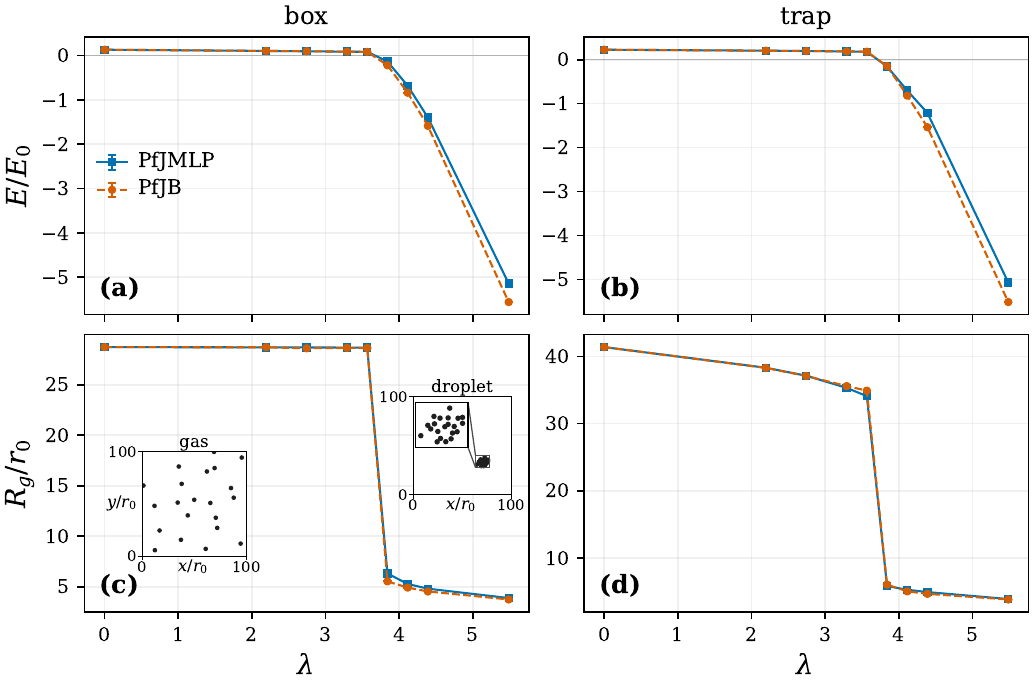}
\caption{Gas--droplet crossover for $N=21$ in the periodic box (left
column) and harmonic trap (right column). Panels (a,b) show the total optimized variational energy $E/E_0$, and panels (c,d) show the cloud-size measure
$R_g/r_0$ defined in Eq.~\eqref{Rg}, as functions of the interaction strength $\lambda$. Blue solid
and orange dashed curves denote PfJMLP and PfJB, respectively, where symbols mark calculated values, and lines
are guides to the eye. Error bars indicate one standard error of the Monte Carlo
estimates and are generally too narrow to be resolved at the
scale shown. The insets in (c) show
representative snapshots of sampled $\mathbf{R}$-configurations in the gas
($\lambda=2.2$, left) and droplet ($\lambda=5.5$, right) regimes. The box has side length $L=100r_0$, the trap has oscillator
length $a_0=20r_0$, and the transverse confinement parameter is $\alpha=0.4$.}
\label{fig:energy}
\end{figure}

We first consider the optimized energy in Eq.~\eqref{eq:vmc}. Figures~\ref{fig:energy}(a,b) compare the optimized energies
in the box and trap obtained with PfJMLP (blue solid curves)
and PfJB (orange dashed curves). Increasing the attraction lowers the energy, which becomes negative near $\lambda_c\simeq3.6$. Together with the contraction of the relative coordinates discussed below, this identifies the formation of a self-bound droplet. Here, $\lambda_c$ denotes the location of the finite-system gas--droplet crossover.

The crossover depends on density, particle number, and interaction shape. The companion FHNC study~\cite{shiWherePWaveSuperfluid2026}
shows that increasing the density stabilizes the homogeneous fluid over the investigated regime and shifts its
density instability toward stronger attraction. This trend reflects the competition between Fermi pressure and attractive correlations. In 3D, the number density scales as
$n\propto k_F^3$, whereas the Fermi energy scales as
$\varepsilon_F\propto k_F^2$. Consequently, the prefactor
$n/\varepsilon_F$ entering the long-wavelength stability
criterion~\cite{shiWherePWaveSuperfluid2026} grows as $k_F$, amplifying the destabilizing
contribution of a given attractive effective interaction. In 2D, by contrast, both $n$ and
$\varepsilon_F$ scale as $k_F^2$, so their ratio is density independent. The remaining density dependence therefore arises from the
correlation-induced renormalization of the effective interaction. In the FHNC calculation, increasing the density enhances the Fermi pressure, suppresses the accumulation of molecules near the attractive minimum, and consequently weakens the effective attraction. This provides the microscopic origin of the stabilization against droplet formation at higher densities~\cite{shiWherePWaveSuperfluid2026}. Finite particle number also shifts the apparent critical interaction strength. In Sec.~\ref{sec:pwave}, we show that the crossover moves toward weaker attraction as $N$ increases. Finite-size effects must therefore be considered when locating the gas--droplet boundary.

In Fig.~\ref{fig:energy}(c), the snapshots of individual Monte Carlo configurations sampled from $|\Psi_{\mathrm{GS}}|^2$ illustrate the change in the periodic box. For $\lambda=2.2<\lambda_c$, particles explore the entire cell, corresponding to a homogeneous gas state. In contrast, for $\lambda=5.5>\lambda_c$, typical configurations form a compact cluster, indicating the formation of a self-bound droplet. Such clustering does not require translational-symmetry breaking of the finite-system state. In the droplet regime, a droplet with its COM fixed at the
origin can be represented formally as $\Psi_{\mathrm d}(\mathbf R)\delta^{(2)}(\mathbf R_\mathrm{COM})$. Translating this state by $\mathbf a$ gives $\Psi_{\mathrm d}(\mathbf r_1-\mathbf a,\ldots,
\mathbf r_N-\mathbf a)\delta^{(2)}(\mathbf R_\mathrm{COM}-\mathbf a)$. To discuss the localization energy, we regularize the delta
function by a smooth normalized COM packet of finite width.
Keeping the internal wave function fixed, COM localization
introduces a kinetic-energy cost
$\langle\mathbf P_c^2\rangle/(2NM)$ relative to the
zero-total-momentum state, where $\mathbf P_c$ is the COM
momentum. Spatial translations leave both the internal energy
and the COM momentum distribution unchanged, so translated
copies of the same packet have the same total energy expectation.
For a fixed packet shape and nonzero localization width,
this cost scales as $1/N$ and vanishes as $N\to\infty$. For finite $N$, the zero-total-momentum state avoids this
localization cost. The translationally invariant optimized
state can therefore be represented as
$\Psi_{\mathrm{GS}}(\mathbf R)\propto
\int_{\mathrm{cell}}d^2a\,
\Psi_{\mathrm d}(\mathbf r_1-\mathbf a,\ldots,
\mathbf r_N-\mathbf a)\delta^{(2)}(\mathbf R_\mathrm{COM}-\mathbf a)$.
Thus, the droplet remains localized in its relative
coordinates, while its COM is uniformly distributed
over the box.

To quantify the gas--droplet crossover, we introduce the cloud size
\begin{equation}
      R_g=\frac{1}{N} \sqrt{\mathbb E_{p}[ \sum_{i<j}s_{ij}^2]}.
      \label{Rg}
\end{equation}
In the periodic box, $s_{ij}$ is the minimum-image distance and $R_g$ is a translation-invariant pair-distance measure. In the self-bound regime, it agrees with the root-mean-square
radius for a compact droplet. In the trap, Eq.~\eqref{Rg} is equivalent to $R_g=(\langle\sum_i|\mathbf r_i-\mathbf R_{\mathrm{COM}}|^2\rangle/N)^{1/2}$ and thus corresponds exactly to the root-mean-square radius about its COM. Figures~\ref{fig:energy}(c,d) show a sharp decrease of $R_g$ near $\lambda_c$, followed by further compression as the attraction increases, confirming the formation of a compact droplet. In the gas regime, particles explore the available volume and the cloud size depends strongly on the geometry. The compact droplets are however much smaller than $L$ and $a_0$, and their similar radii indicate a weak influence of the chosen external confinement on their internal structure, yielding essentially the same value of $R_g$ in the box and trap geometry, respectively.

In Fig.~\ref{fig:energy}, PfJMLP and PfJB give closely agreeing energies in the gas regime and the droplet side near the crossover. Deeper in the droplet phase, PfJB achieves slightly lower variational energies. As the interparticle spacing decreases, this energy advantage
is consistent with an increasing role for many-body
correlations captured by the configuration-dependent orbitals. Nevertheless, the values of $R_g$ obtained from the two ans\"atze remain close throughout the scan. The compact PfJMLP ansatz therefore captures the main structural changes across the crossover, while PfJB achieves a further energetic improvement in the strongly bound droplets.

\begin{figure}[tbp]
\includegraphics[width=\columnwidth]{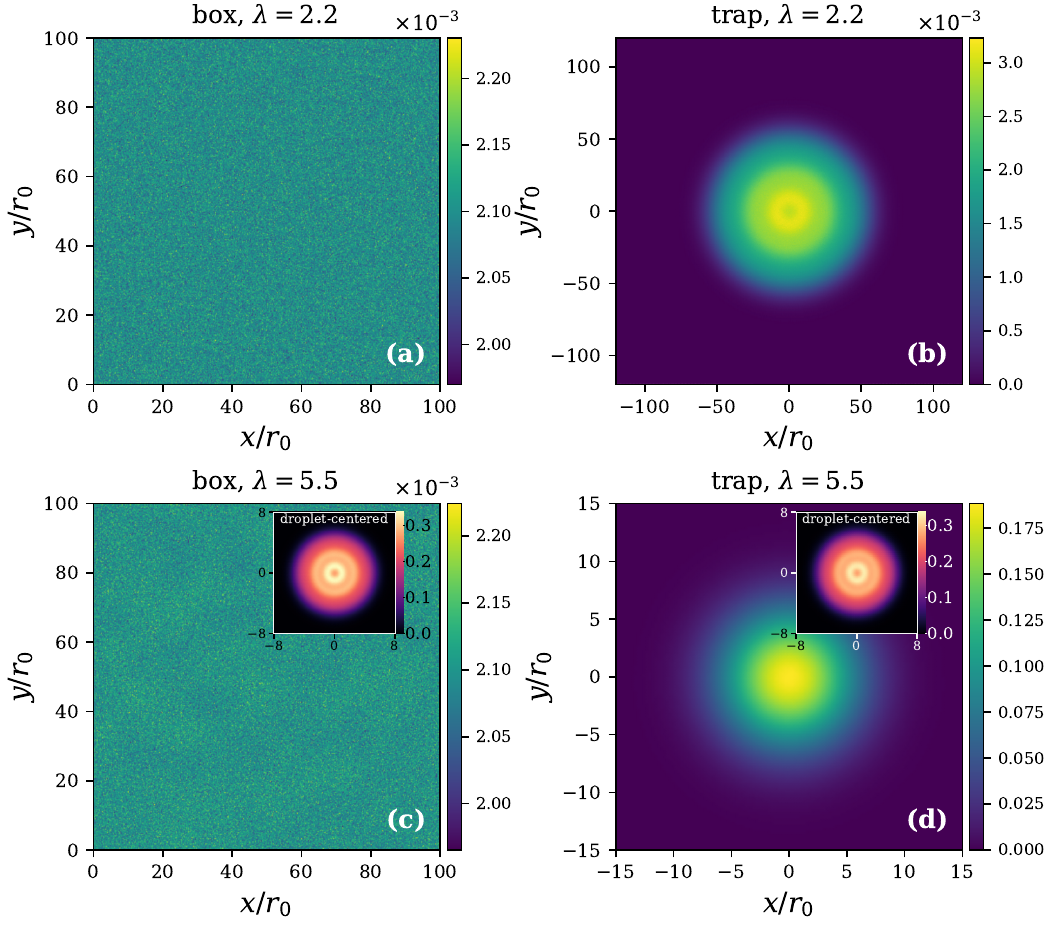}
\caption{Density distribution $n(\mathbf r)r_0^2$ obtained with PfJB in
the periodic box (left column) and harmonic trap (right column), in the gas phase
at $\lambda=2.2$ (top row) and the droplet regime at $\lambda=5.5$ (bottom row).
Insets in (c,d) show the intrinsic densities obtained by
shifting the COM of each compact configuration to the origin.}
\label{fig:density}
\end{figure}

We next examine the density distribution
\begin{equation}
 n(\mathbf r)=\mathbb E_p\left[\sum_i
 \delta^{(2)}(\mathbf r-\mathbf r_i)\right],
 \label{eq:density}
\end{equation}
where $\int d^2r\,n(\mathbf r)=N$. Since the two ans\"atze give consistent density profiles within the resolution of the calculations, we show the density distributions from PfJB in the gas and droplet regimes for both geometries in Fig.~\ref{fig:density}. In the periodic box, translational invariance gives $n=N/L^2$ in both the gas and droplet phases, as shown in the left panels of Fig.~\ref{fig:density}. However, this uniform laboratory density is compatible
with very different internal structures.
In the gas regime, typical configurations extend across
the whole box, whereas in the droplet regime the particles
form a compact cluster whose COM is uniformly distributed
over the box. The laboratory density alone therefore cannot distinguish these states.
To extract the intrinsic droplet profile, we consistently unwrap each sampled compact $\mathbf{R}$-configuration across the periodic boundaries and shift its COM to the origin. The resulting centered-frame density, shown in the inset of Fig.~\ref{fig:density}(c), resolves the internal structure of the droplet.

In the trap, the laboratory-frame densities in Fig.~\ref{fig:density}(b,d) directly display the contraction from the gas to the droplet regime. Equation~\eqref{eq:trapinternal} gives the COM probability density $P(\mathbf R_{\mathrm{COM}})=N
\exp\left[-N|\mathbf R_{\mathrm{COM}}|^2/a_0^2\right]/(\pi a_0^2)$ with characteristic length $a_0/\sqrt N$. The measured density is the convolution of this Gaussian with the intrinsic profile,
$n(\mathbf r)=
\int d^2R_{\mathrm{COM}}\,
P(\mathbf R_{\mathrm{COM}})
n_{\mathrm{int}}(\mathbf r-\mathbf R_{\mathrm{COM}})$, where
$n_{\mathrm{int}}(\mathbf r)=
\mathbb E_p[\sum_i\delta^{(2)}(\mathbf r-\mathbf x_i)]$
is the intrinsic density sampled from $|\Psi_\theta^{\mathrm{int}}(\mathbf X)|^2$.
Shifting the COM of each sampled configuration to the origin
removes the COM broadening and yields the intrinsic droplet
profile shown in the inset of Fig.~\ref{fig:density}(d).
The residual COM fluctuations lead to a broadening of the laboratory-frame density profile. Laboratory and intrinsic profiles become close when $a_0/\sqrt N$ is small compared with the spatial scale on which the intrinsic density varies. In the large-$N$ limit with $a_0/\sqrt N\to0$,
$P(\mathbf R_{\mathrm{COM}})\to
\delta^{(2)}(\mathbf R_{\mathrm{COM}})$,
and the COM fluctuations vanish. Under the condition on spatial scales stated above,
the laboratory density approaches the intrinsic profile,
$n(\mathbf r)\simeq n_{\mathrm{int}}(\mathbf r)$,
described by $\Psi_\theta^{\mathrm{int}}(\mathbf X)$. The radial ripples seen in these finite clouds can contain shell contributions, and similar oscillations also occur in confined free fermions at finite particle numbers~\cite{deanUniversalGroundState2015}.
The essentially same centered density profiles in the two geometries show that the compact droplets studied here have closely related internal structures.

\subsection{Density correlations}
\label{sec:densitycorr}

We next investigate the two-body density correlation
\begin{equation}
G_2(\mathbf r,\mathbf r^{\prime})=\mathbb E_p\left[\sum_{i\neq j}
 \delta^{(2)}(\mathbf r-\mathbf r_i)
 \delta^{(2)}(\mathbf r^{\prime}-\mathbf r_j)\right].
\end{equation}
Introducing the pair COM $\mathbf C=(\mathbf r+\mathbf r')/2$ and relative coordinate $\mathbf s=\mathbf r-\mathbf r'$, we define
\begin{equation}
\begin{aligned}
F(\mathbf s)&=\int d^2C\,
G_2(\mathbf C+\mathbf s/2,\mathbf C-\mathbf s/2),\\
D(\mathbf s)&=\int d^2C\,
n(\mathbf C+\mathbf s/2)n(\mathbf C-\mathbf s/2).
\end{aligned}
\label{eq:FD}
\end{equation}
The normalized density correlation~\cite{naraschewskiSpatialCoherenceDensity1999}
\begin{equation}
g(\mathbf s)=\frac{F(\mathbf s)}{D(\mathbf s)}
\label{eq:g}
\end{equation}
compares the correlated pair-separation density with the product of the one-body
densities. Thus, it quantifies the two-body correlation over the uncorrelated density background, where a value greater than one indicates bunching and a value smaller than one anti-bunching, respectively. For a homogeneous system, $D=Nn$ and Eq.~\eqref{eq:g} reduces to $g(\mathbf s)=G_2(\mathbf s)/n^2$.

In a rotationally invariant bulk state, $F(\mathbf s)$,
$D(\mathbf s)$, and $g(\mathbf s)$ depend only on
$s=|\mathbf s|$, whereas the finite square cell only has $C_4$ rotational symmetry. When $L$ is much larger than the relevant spatial scales,
including the widths of the correlation holes and,
in the self-bound regime, the droplet size,
boundary-induced anisotropies are expected to be weak
over the relevant range of separations. To resolve the dependence on pair separation, we average $F(\mathbf s)$ and $D(\mathbf s)$ separately over the direction of $\mathbf s$ and form $g(s)=F(s)/D(s)$. For a rotationally invariant bulk state, the resulting
radial correlation provides then a finite-size approximation
to its thermodynamic-limit counterpart. The corresponding estimators are
\begin{equation}
\begin{aligned}
 F(s)&=\frac{1}{2\pi s} \mathbb E_p\left[\sum_{i\ne j}
 \delta(s-|\mathbf r_i-\mathbf r_j|)\right],\\
 D(s)&=\frac{1}{2\pi s} \mathbb E_{p\otimes p}\left[\sum_{i,j}
 \delta(s-|\mathbf r_i-\mathbf r'_j|)\right],
\end{aligned}
\label{eq:pairMC}
\end{equation}
where $\mathbf R$ and $\mathbf R'$ are independently sampled configurations and
\[
\mathbb E_{p\otimes p}[O]=\int d\mathbf R\,d\mathbf R'\,
p_{\mathrm{GS}}(\mathbf R)p_{\mathrm{GS}}(\mathbf R')O(\mathbf R,\mathbf R'),
\]
and the factor $2\pi s$ is the area of a complete infinitesimally thin radial shell per unit $ds$.

\begin{figure}[tbp]
\includegraphics[width=\columnwidth]{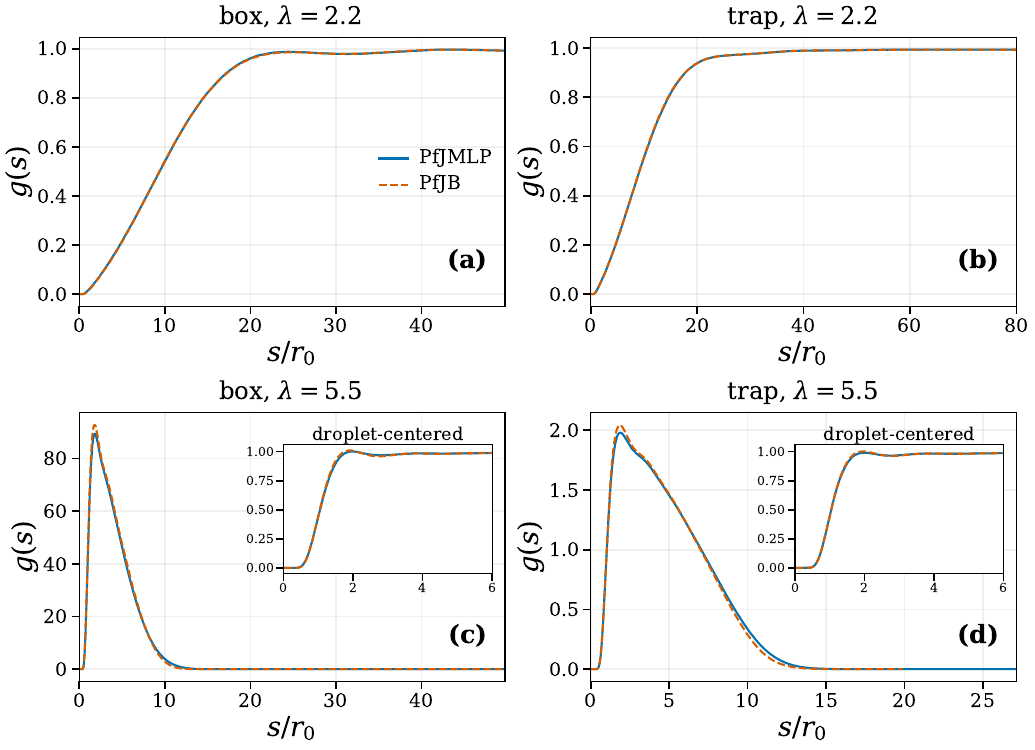}
\caption{Radial density correlation $g(s)=F(s)/D(s)$ in the periodic box (left column) and harmonic trap (right column), in the gas phase
at $\lambda=2.2$ (top row) and the droplet regime at $\lambda=5.5$ (bottom row). The numerator and denominator are separately integrated over the pair COM and averaged over the separation direction as specified in Eq.~\eqref{eq:pairMC}. Blue solid and orange dashed curves denote PfJMLP and PfJB, respectively. Shaded bands indicate one standard error of the Monte Carlo
estimates and are generally too narrow to be resolved at the
scale shown. Insets in (c,d) show the droplet-centered correlations at
$\lambda=5.5$, obtained by shifting the COM of each compact
configuration to the origin.}
\label{fig:densitycorr}
\end{figure}

Figure~\ref{fig:densitycorr} compares $g(s)$ in the gas and droplet regimes for both geometries, giving closely agreeing correlation functions for PfJMLP and PfJB.
In the gas phase shown in Fig.~\ref{fig:densitycorr}(a,b), the short-distance correlation hole reflects both fermionic exchange and shielding repulsion. At larger separations, the curves show weak Friedel
oscillations around a background close to the
independent-particle reference value $1-1/N$ at fixed $N$.
In the thermodynamic limit, $g(s)\to1$ as $s\to\infty$.

In the droplet regime, $F(s)$ is concentrated on
the characteristic intradroplet separations and becomes small beyond the droplet's spatial extent. In the periodic box, the laboratory density remains uniform, giving $D=N^2/L^2$. Accordingly, Fig.~\ref{fig:densitycorr}(c) combines a short-range correlation hole with a large peak near the attractive minimum and a decrease toward zero at larger separations. The peak is a physical signature of clustering relative
to the dilute, uniform laboratory-frame density.
Its magnitude reflects normalization by this density
and should not be identified with the pair correlation
of a homogeneous fluid at the droplet's internal density.
At separations much larger than the droplet size,
$F(s)$ becomes negligible while $D(s)$ remains finite,
causing $g(s)$ to approach zero rather than the
independent-particle reference value $1-1/N$ at fixed $N$. To extract the intrinsic droplet correlations, we recenter each Monte Carlo configuration at the origin and evaluate $g(s)$ in the droplet-centered frame. This leaves all same-configuration pair separations, and hence $F(s)$, unchanged, but replaces $D(s)$ by the autocorrelation of the intrinsic density.
The resulting correlation function, shown in the inset of Fig.~\ref{fig:densitycorr}(c), resolves the internal short-range correlation structure, removing the enhancement associated with the freely distributed cluster position.

In the trap with finite particle numbers, the COM distribution described by
$P(\mathbf R_\mathrm{COM})$ broadens the laboratory density distribution  and modifies $D(s)$ without changing the relative separations entering $F(s)$. Similar to the box geometry, $F(s)$ then decreases more rapidly than $D(s)$ beyond the typical intradroplet separations, accounting for the decline of the ratio $g(s)=F(s)/D(s)$ at large $s$. Consequently, $g(s)$ decreases toward zero over the
large-separation range shown in Fig.~\ref{fig:densitycorr}(d). The laboratory density is nevertheless much more concentrated
than the uniform box density, giving a larger $D(s)$ over
the separations containing the correlation peak.
For comparable intradroplet pair distributions $F(s)$,
this accounts for the substantially lower peak in $g(s)$
[Fig.~\ref{fig:densitycorr}(d)]. After recentering, the intrinsic correlation functions in the two geometries nearly coincide [insets of Figs.~\ref{fig:densitycorr}(c,d)]. This agreement shows that the compact droplets have similar internal pair correlations despite their different COM distributions, when their size is much smaller than both $L$ and $a_0$.
At fixed $a_0$, increasing $N$ narrows the COM distribution, so when its width $a_0/\sqrt N$ becomes small compared with
the relevant intrinsic length scales, COM broadening
becomes negligible and the laboratory-frame correlation
function approaches the centered-frame result.

\subsection{Static structure factor}

Finally, we investigate the connected static structure factor
$S_{\mathrm c}(\mathbf k)=
\langle\delta\hat n_{\mathbf k}\delta\hat n_{-\mathbf k}\rangle/N$,
where $\delta\hat n_{\mathbf k}=\hat n_{\mathbf k}-\langle\hat n_{\mathbf k}\rangle$
denotes the fluctuation of the density mode
$\hat n_{\mathbf k}=\sum_i e^{-i\mathbf k\cdot\mathbf r_i}$.
Particle-number conservation immediately gives $S_{\mathrm c}(0)=0$.
The static structure factor is related to the density correlation function through
\begin{equation}
\begin{split}
S_{\mathrm c}(\mathbf k)=1+\frac1N\int d^2s\,e^{-i\mathbf k\cdot\mathbf s}
D(\mathbf s)[g(\mathbf s)-1].
\end{split}
\label{eq:S}
\end{equation}
For a translationally invariant state, $D=Nn$, and
Eq.~\eqref{eq:S} reduces to $S_{\mathrm c}(\mathbf k)=1+n\int d^2s\,
e^{-i\mathbf k\cdot\mathbf s}[g(\mathbf s)-1]$. We evaluate $S_{\mathrm c}(\mathbf k)$ directly using Monte Carlo sampling as
\begin{equation}
 S_{\mathrm c}(\mathbf k)=\frac1N\left\{
 \mathbb E_p[|\hat n_{\mathbf k}(\mathbf R)|^2]
 -|\mathbb E_p[\hat n_{\mathbf k}(\mathbf R)]|^2\right\}.
 \label{eq:SMC}
\end{equation}

\begin{figure}[tbp]
\includegraphics[width=\columnwidth]{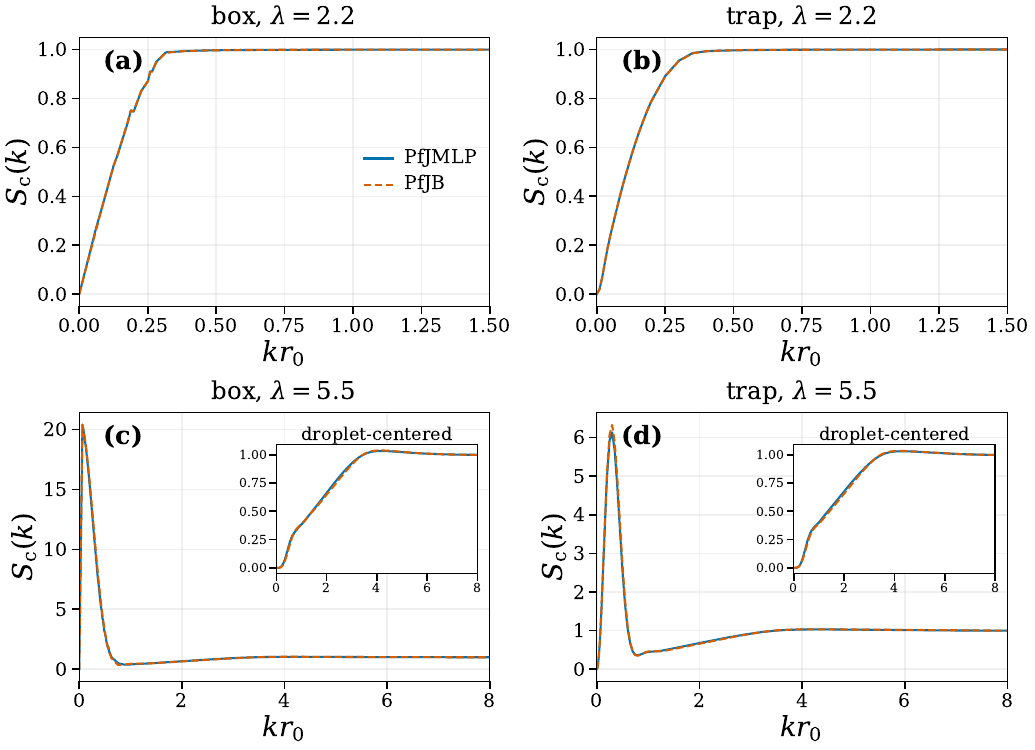}
\caption{Radially averaged connected static structure factor
$S_{\mathrm c}(\mathbf k)$ in the periodic box (left column)
and harmonic trap (right column), at $\lambda=2.2$ (top row) and
$\lambda=5.5$ (bottom row). Blue solid and orange dashed curves denote
PfJMLP and PfJB, respectively. Shaded bands indicate one standard error of the Monte Carlo estimates and are generally too narrow to be resolved at the
scale shown. Box results are averaged over reciprocal
vectors of equal magnitude $|\mathbf k|$, whereas trap results are averaged over the continuous momentum direction. Insets in (c,d) show the intrinsic connected structure factor after recentering each droplet configuration.}
\label{fig:structure}
\end{figure}

For a rotationally invariant bulk state,
$S_{\mathrm c}(\mathbf k)=S_{\mathrm c}(k)$ depends only
on the momentum magnitude $k=|\mathbf k|$. For a finite square box, however, the continuous rotational symmetry is reduced to the discrete $C_4$ symmetry of the simulation cell, so that $S_{\mathrm c}(\mathbf k)$ can weakly depend on the direction of $\mathbf k$. When $L$ is much larger than the relevant spatial scales,
including the widths of the correlation holes and the droplet size in the self-bound regime, boundary-induced anisotropies are expected to be weak
over the momentum range of interest. We therefore average $S_{\mathrm c}(\mathbf k)$ over momentum directions to obtain a radial structure factor $S_{\mathrm c}(k)$ that approximates its rotationally invariant thermodynamic-limit counterpart.
Figure~\ref{fig:structure} shows the resulting structure factors in the gas and droplet regimes for both geometries.
In the gas phase, $S_{\mathrm c}(k)$ increases from small values at low momentum and approaches unity at large momentum [Fig.~\ref{fig:structure}(a,b)]. In the box, the approximately linear low-momentum dependence is compatible with a homogeneous long-wavelength regime. In the long-wavelength regime dominated by the acoustic
density mode, the static structure factor obeys
$S_{\mathrm c}(k)\simeq\hbar k/(2Mc)$,
where $c$ is the sound velocity.

In the droplet phase, $S_{\mathrm c}(k)$ develops a pronounced low-momentum peak [Fig.~\ref{fig:structure}(c,d)]. In the periodic box, the origin of this enhancement can
be understood from the collective COM degree of freedom. For wavelengths much larger than the droplet size, $kR_g\ll1$, all particles acquire nearly the same phase and
$\hat n_{\mathbf k}\simeq N e^{-i\mathbf k\cdot\mathbf R_{\mathrm{COM}}}$.
The uniformly distributed COM in the periodic box gives
$\langle\hat n_{\mathbf k}\rangle=0$ at nonzero allowed momenta $\mathbf k$, whereas $\langle|\hat n_{\mathbf k}|^2\rangle\simeq N^2$ and hence $S_{\mathrm c}(k)\sim N$ in the low-momentum regime. This large response therefore originates predominantly from the collective displacement of a compact droplet, rather than from an intrinsic long-wavelength density fluctuation within the droplet.

In the harmonic trap, localization of the COM keeps
$\langle\hat n_{\mathbf k}\rangle$ nonzero at small nonzero momentum. The subtraction in Eq.~\eqref{eq:SMC} therefore reduces the peak compared with the periodic box. As for the density and density correlations, we therefore also evaluate the structure factor in the droplet-centered frame, shown in the insets of Figs.~\ref{fig:structure}(c,d).
After removing the COM contribution, the intrinsic structure factors in the two geometries nearly coincide, consistent with the similar intrinsic densities and density correlations. This agreement further demonstrates that the internal
correlations of the compact droplets studied here depend
only weakly on the external geometry, consistent with
their sizes being much smaller than both $L$ and $a_0$. With increasing particle number, the trapped COM distribution
narrows as $a_0/\sqrt{N}$. Its contribution to the connected
structure factor depends on both this width and the Fourier
amplitude of the intrinsic density. The laboratory-frame
and droplet-centered results become close over momentum
ranges where this contribution is negligible.

The intrinsic structure factor also resembles that of finite helium droplets~\cite{fabrociniIntroductionModernMethods2002}: both show suppressed low-momentum fluctuations, recovery toward unity at large momentum, and a broad intermediate-momentum maximum only slightly above unity. This qualitative similarity, together with the short-range
correlations discussed above, supports the interpretation
of the self-bound dipolar droplet as a strongly correlated
quantum liquid with internal structural correlations
analogous to those of helium droplets, despite the very
different microscopic interactions and energy scales.

\section{$p$-Wave Superfluidity with Dual-Microwave Shielding}
\label{sec:pwave}

We now turn to $p$-wave superfluidity in MSPMs. To access strong correlations while maintaining microwave shielding, we employ a dual-microwave configuration. Increasing the attractive interaction generally enhances pairing but also drives the gas toward self-binding and droplet formation, as analyzed in Sec.~\ref{sec:results}. The independent FHNC analysis~\cite{shiWherePWaveSuperfluid2026} finds the largest $p$-wave pairing gap near $k_F\sigma=0.7$, close to the local-stability boundary of the homogeneous fluid, where attractive correlations are strong. Motivated by this result, we use the periodic-box geometry and fix the density to $n=k_F^2/(4\pi)$ with $k_F\sigma=0.7$. For each particle number $N$, the box length is adjusted according to $L=\sqrt{N/n}$, so that the density remains fixed throughout the finite-size particle number scan. The dual-microwave interaction has the normalized shape specified in Appendix~\ref{app:interaction}, and its overall strength is varied through $\lambda$.

Beyond the gas regime, the system reorganizes into a dense droplet whose equilibrium reflects the competition among attraction, Fermi pressure, and the short-range shielding core. We therefore first determine the finite-size crossover to compact configurations at the density specified by $k_F\sigma=0.7$. The NQS calculations give $\lambda_c\simeq4.4$ for $N=21$, and $\lambda_c\simeq4.0$ for $N=37$. The downward shift with increasing $N$ indicates appreciable
finite-size dependence of the crossover over the calculated range. These values exceed the crossover near $\lambda_c\simeq3.6$ found for $N=21$ at $k_F\sigma\simeq0.18$ in Sec.~\ref{sec:results}. This ordering is consistent with the density-stabilization mechanism discussed in Sec.~\ref{sec:results}A. The homogeneous-fluid FHNC calculation gives a local-stability limit near $\lambda_c\simeq3.6$ at $k_F\sigma=0.7$ for the universal interaction~\cite{shiWherePWaveSuperfluid2026}. We choose $\lambda=3.0$ and $3.5$, where the optimized finite systems remain extended, to follow the growth of pairing as the attraction approaches the instability region predicted in the thermodynamic limit by FHNC. We express energies in units of $\varepsilon_F=\hbar^2k_F^2/(2M)$ and lengths in units of $k_F^{-1}$.

\subsection{Symmetry resolution of many-body states}
\label{symmetry}

The Hamiltonian in the periodic square is invariant under continuous
translations, fourfold rotations, and mirror reflection.
Its eigenstates can therefore be classified by how they transform
under these symmetries.
An unconstrained neural-network optimization may produce a wave
function containing several symmetry components because of finite
sampling, stochastic optimization, or near degeneracies.
Symmetry projection separates these components and determines their
weights and energies, allowing us to improve the variational energy
estimate and distinguish degenerate states within a ground state manifold.

In the weak-pairing $p$-wave reference state, particles with opposite nonzero momenta $(\mathbf k,-\mathbf k)$ form pairs with zero total momentum, while the zero-momentum mode remains unpaired because of the odd parity of the pairing orbital~\cite{readPairedStatesFermions2000,liAttentionAllYou2025}. For positive chemical potential, the zero-momentum mode is occupied. Consequently, an odd particle number can accommodate this mode while all remaining particles form pairs, giving zero total momentum. 
The odd-$N$ PfJMLP ansatz is translationally invariant by construction,
a choice supported by the unrestricted PfJB optimization, which
independently finds a state lying almost entirely in the zero-momentum
sector, with weight $w_{\mathbf0}=\langle\Psi_{\mathrm{GS}}|
\mathcal P_{\mathbf0}|\Psi_{\mathrm{GS}}\rangle\simeq0.999$.
Here, $\mathcal P_{\mathbf K}\Psi(\mathbf R)=\int_{\mathcal S} d^2a\,e^{-i\mathbf K\cdot\mathbf a}\Psi(\mathbf R+\mathbf a)/\mathcal S$ projects onto total momentum $\mathbf K$, with $\mathcal S=L^2$ denoting the area of the box.

For even $N$, the corresponding weak-pairing reference state contains an unpaired Bogoliubov quasiparticle with finite momentum. In the small-gap regime considered here, the lowest excitation lies near the Fermi surface, with an energy controlled by the pairing gap and the discrete momenta available in the finite box. Several symmetry-related momenta with the same modulus can share this minimum. A superposition of degenerate momentum eigenstates has the same energy as its components, although it is not itself a total-momentum eigenstate.
It is therefore unnecessary to restrict the initial even-$N$ optimization to one momentum sector when seeking the lowest energy. The resulting state can subsequently be resolved into definite momentum sectors using $\mathcal P_{\mathbf K}$. 

\begin{figure}[t!]
\centering
\includegraphics[width=\columnwidth]{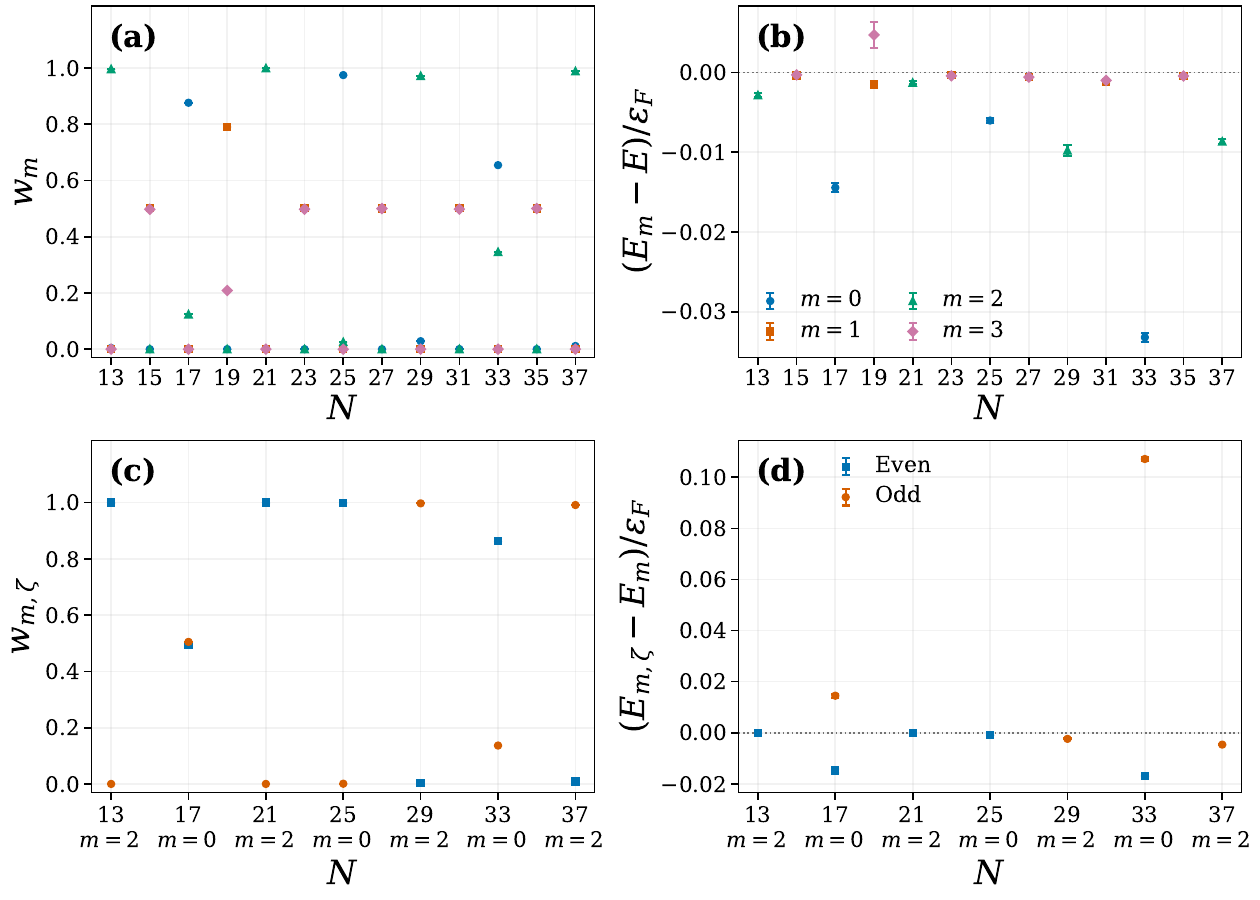}
\caption{Rotational and mirror-symmetry decomposition of PfJB states
at $\lambda=3.5$ and $k_F\sigma=0.7$. (a) Weights $w_m$
of the four $C_4$ sectors. (b) Projected energy shifts $(E_m-E)/\varepsilon_F$ relative to the
unprojected energy at the same $N$. Both $m=1,3$ components are shown
for odd pair number $N_{\mathrm p}=(N-1)/2$, while for even $N_{\mathrm p}$, the lowest-energy populated sector is shown.
(c) Conditional mirror weights $w_{m,\zeta}$.
(d) Mirror-projected energy shifts $(E_{m,\zeta}-E_m)/\varepsilon_F$.
The preceding rotational sector $m$ is indicated below each particle
number in (c,d). Blue squares and orange circles denote even
($\zeta=+1$) and odd ($\zeta=-1$) mirror parity, respectively.
Error bars indicate one-standard-error Monte Carlo uncertainties.}
\label{projection}
\end{figure}

We focus next on the rotational symmetry of odd-$N$ states, whose weak-pairing reference contains $N_{\mathrm{p}}=(N-1)/2$ Cooper pairs and the occupied zero mode. Each $p_x\pm ip_y$ pair carries relative angular momentum $\pm1$
in the continuum chiral description, giving total angular momentum
$m_{\mathrm{tot}}=\pm N_{\mathrm p}$ for the two chiral reference states. In a finite square box, continuous rotational symmetry is reduced
to the discrete fourfold rotational symmetry $C_4$. The generator $\widehat R$ rotates all particles by $\pi/2$ and satisfies $\widehat R^4=1$. Its four sectors labeled by $m=m_{\mathrm{tot}}\pmod4$ satisfy $\widehat R|\Psi_{\mathrm{GS},m}\rangle=e^{im\pi/2}|\Psi_{\mathrm{GS},m}\rangle$. Here, the normalized projected state is
$|\Psi_{\mathrm{GS},m}\rangle=
\mathcal P_m|\Psi_{\mathrm{GS}}\rangle/\sqrt{w_m}$,
where $\mathcal P_m=\sum_{j=0}^{3}
e^{-imj\pi/2}\widehat R^j/4$ projects onto sector $m$ and
$w_m=\langle\Psi_{\mathrm{GS}}|\mathcal P_m|\Psi_{\mathrm{GS}}\rangle\geq0$
is the corresponding sector weight. For an occupied sector, its projected energy is $E_m=\langle\Psi_{\mathrm{GS},m}|H|\Psi_{\mathrm{GS},m}\rangle$. Since $E=\sum_m w_mE_m$, at least one projected component has energy no larger than the unprojected average. Resolving the sectors therefore identifies the lowest-energy component and can improve the variational estimate. Figures~\ref{projection}(a,b) show the weights $w_m$ and energy shifts $E_m-E$ for PfJB at $\lambda=3.5$.

For $N=13$, the six Cooper pairs give two chiral branches $m_{\mathrm{tot}}=\pm6$, and both belong to $m=m_{\mathrm{tot}}\pmod4=2$. Nearly the entire optimized weight lies in this sector [Fig.~\ref{projection}(a)]. The projector $\mathcal P_2$ removes the small higher-energy admixture and slightly lowers the energy, but it cannot distinguish the two chiral branches because they have the same $C_4$ character. This structure occurs whenever $N-1\equiv4\pmod8$, including $N=21,29,37$.

For $N=15$, the seven pairs instead give $m_{\mathrm{tot}}=\pm7$, corresponding to the two distinct sectors $m=3$ and $m=1$. This explains the two dominant weights in Fig.~\ref{projection}(a). Within the chiral pairing description, $\mathcal P_1$ and $\mathcal P_3$ select the $p_x-ip_y$ and $p_x+ip_y$ branches, respectively, for this particle number. Their projected energies agree within numerical accuracy [Fig.~\ref{projection}(b)]. The same sector structure applies whenever $N_\mathrm{p}$ is odd, corresponding to $N-1\equiv2,6\pmod8$. The chiral character of the resolved states is examined directly through their pair modes in Sec.~\ref{sec:TBDM_ODLRO}.

For $N=17$, the eight pairs give $m_{\mathrm{tot}}=\pm8$, so both branches belong to $m=0$. The unprojected PfJB state also contains a small admixture of a low-lying state in a different rotational sector $m=2$ [Fig.~\ref{projection}(a)]. Projection selects the lower-energy $m=0$ component [Fig.~\ref{projection}(b)], but again does not separate the opposite chiral branches. Both chiral branches belong to the $m=0$ sector whenever $N-1\equiv0\pmod8$, including $N=17,25,33$.

The remaining symmetry content in the self-conjugate sectors $m=0,2$ can be resolved using mirror reflection. The operator $\widehat M$ implements $(x,y)\mapsto(x,-y)$, satisfies $\widehat M^2=1$, and exchanges opposite chiralities, $|m_{\mathrm{tot}}\rangle\leftrightarrow|-m_{\mathrm{tot}}\rangle$. For $m=0$ and $m=2$, because mirror reflection leaves the $C_4$ sector invariant, we can further project the normalized rotationally projected state
$|\Psi_{\mathrm{GS},m}\rangle$ onto mirror parity $\zeta=\pm1$ with $\mathcal P_\zeta=(1+\zeta\widehat M)/2$. The resulting normalized states are
$|\Psi_{\mathrm{GS},m\zeta}\rangle=
\mathcal P_\zeta|\Psi_{\mathrm{GS},m}\rangle/\sqrt{w_{m,\zeta}}$,
where
$w_{m,\zeta}=
\langle\Psi_{\mathrm{GS},m}|\mathcal P_\zeta|
\Psi_{\mathrm{GS},m}\rangle$
is the conditional weight of mirror parity $\zeta$ within sector $m$.
The corresponding projected energies $E_{m,\zeta}=\langle\Psi_{\mathrm{GS},m\zeta}|H|\Psi_{\mathrm{GS},m\zeta}\rangle$ satisfy $E_m=\sum_\zeta w_{m,\zeta}E_{m,\zeta}$. Figures~\ref{projection}(c,d) show the mirror weights and the energy shifts $E_{m,\zeta}-E_m$. Resolving
the mirror symmetry allows us to identify the lowest-energy
component and further improve the variational estimate of the
ground-state energy. 
For the closed-shell particle numbers
$N=13,21,25,29,37$, the optimized states in the relevant $m=0,2$ sectors are already nearly eigenstates of $\widehat M$ [Fig.~\ref{projection}(c)]. For $N=17,33$, both mirror parities have appreciable weights and the mirror projection lowers the energy of one component [Fig.~\ref{projection}(c,d)], selecting the corresponding mirror eigenstate as an improved
variational approximation to the finite-system ground state. A nondegenerate finite-system ground state in $m=0$ or $m=2$ must have definite mirror parity since $[\widehat M,H]=0$. Within a two-branch chiral description, it is a symmetry-restored superposition
$\bigl(|m_{\mathrm{tot}}\rangle
+\zeta|-m_{\mathrm{tot}}\rangle\bigr)/\sqrt{2}$. In a phase with spontaneous chiral order, the splitting between
the two mirror combinations vanishes as the thermodynamic limit
is approached. The degenerate mirror eigenstates can then be
recombined into the two symmetry-breaking chiral states. At finite size, rotation and mirror projection resolve the symmetry eigenstates but do not isolate a single chirality in these self-conjugate $m=0,2$ sectors.

The sectors $m=1$ and $m=3$ behave differently. The rotational and mirror operators obey $\widehat M\widehat R\widehat M=\widehat R^{-1}$, so reflection maps $m$ to $-m\pmod4$. Since both operators commute with $H$,  reflection maps an exact energy eigenstate in $m=1$ onto an orthogonal eigenstate of the same energy in $m=3$. The projected variational energies are close for most particle
numbers, even though a residual difference is visible at $N=19$
[Fig.~\ref{projection}(b)]. 
Although reflection maps any state in $m=1$ to an equal-energy state in $m=3$, the two components of the optimized NQS are not necessarily related
by this reflection, but rather their small energy difference can show unequal
optimization accuracy within the two decoupled symmetry sectors.
In the paired states studied here, the two rotation sectors provide separate representatives of the opposite chiralities.

We use this analysis to select the lowest resolved variational energy at each $N$. For even $N$, the optimization is not restricted to one total-momentum sector, and $C_4$ projection exhibits very similar weights $w_m$ and energies $E_m$ in all four $m$-sectors, but we nevertheless choose the lowest projected state slightly refining the variational energy.
For odd $N$, PfJMLP is translationally invariant and the PfJB state has negligible weight outside zero total momentum. The $C_4$ projection then resolves their rotation character. When $N-1\equiv2,6\pmod8$, the two chiral branches lie in
$m=1,3$, and the $C_4$ projection separates the opposite-chirality
$p_x\pm ip_y$ components associated with this symmetry doublet.
When $N-1\equiv0,4\pmod8$, the two chiral branches share the same rotational sector, $m=0$ or $m=2$. Mirror projection resolves their finite-size splitting and selects the lower-energy
mirror eigenstate as a variational approximation to the ground
state. If the low-energy states are described by two opposite chiralities,
$p_x+ip_y$ and $p_x-ip_y$, the mirror eigenstate is their symmetric
or antisymmetric superposition, corresponding to even or odd
mirror parity. We apply the additional mirror projection where it lowers the variational energy.

\subsection{Odd--even energy staggering and pairing gap}

\begin{figure}[tbp]
\includegraphics[width=\columnwidth]{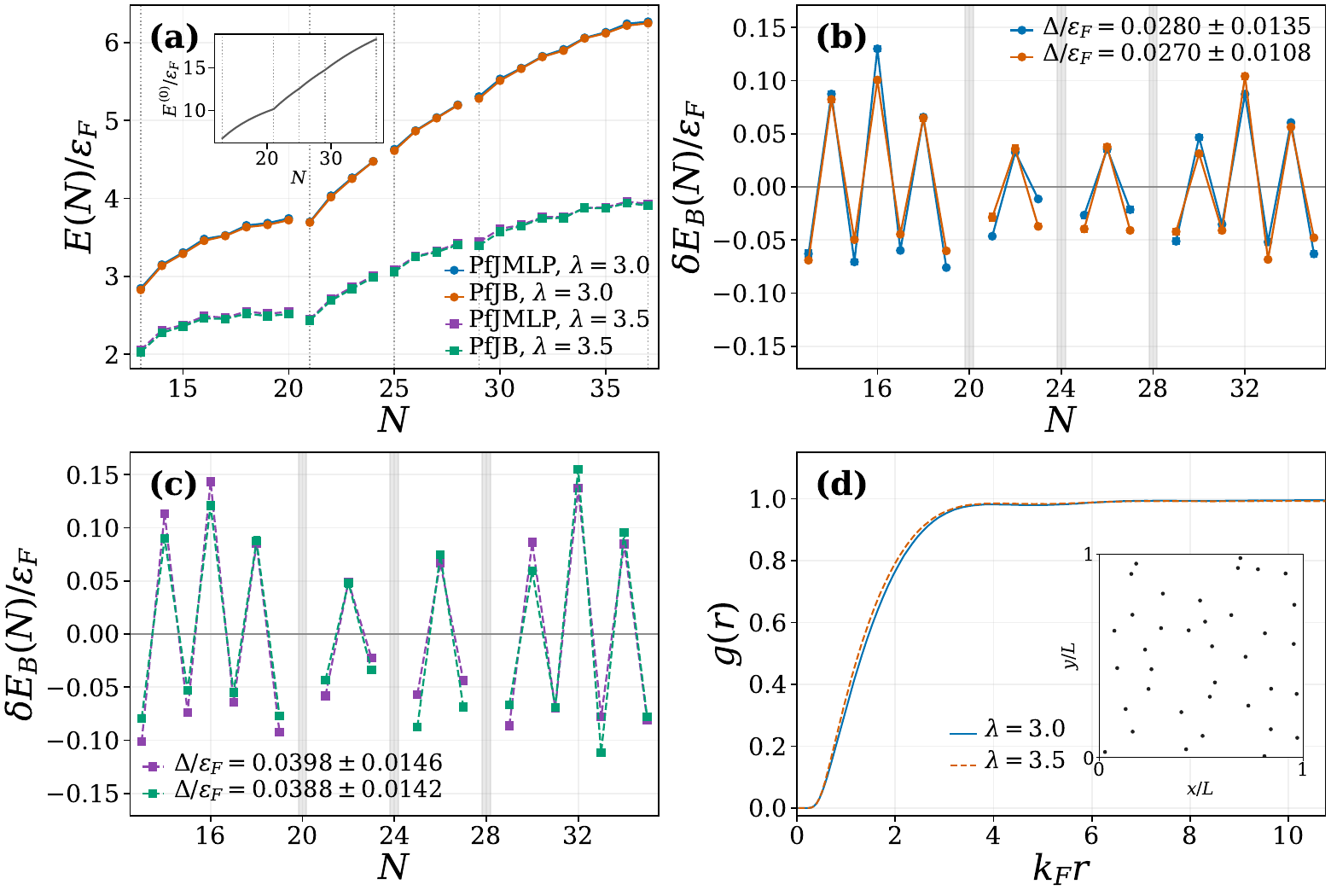}
\caption{Finite-size pairing diagnostics at fixed density
$k_F\sigma=0.7$ for PfJMLP and PfJB at $\lambda=3.0$ and $3.5$.
Energies are the lowest resolved symmetry-projected variational estimates: $C_4$ sectors are resolved for both particle-number parities, with an additional mirror projection where it further lowers the energy.
(a) Total energy $E(N)/\varepsilon_F$. The four colors distinguish the ansatz and coupling combinations, with circles and solid lines for
$\lambda=3.0$ and squares and dashed lines for $\lambda=3.5$.
The inset shows the noninteracting energy $E^{(0)}(N)/\varepsilon_F$ at the same density. Dotted
vertical lines mark closed shells.
(b,c) Shell-subtracted curvature
$\delta E_B(N)$ at $\lambda=3.0$ and
$3.5$, respectively. Gray bands mark excluded $N$, for which
the middle system $N+1$ is a closed shell. Error bars indicate one-standard-error Monte Carlo uncertainties. The gap values quoted in (b,c) are averages over the admissible particle numbers, with uncertainties given by their standard
deviations. (d) Density correlation $g(r)$ for the unprojected PfJMLP states at
$N=37$. Blue solid and orange dashed curves denote $\lambda=3.0$ and
$3.5$, respectively. The inset shows a representative snapshot of particle positions at $\lambda=3.0$.}
\label{fig:pwave_energy}
\end{figure}

Having resolved the relevant symmetry sectors, we calculate the lowest variational energies $E(N)$ while adjusting the box size to maintain a fixed density. Their dependence on particle-number parity provides a finite-size measure of the pairing scale. We quantify this dependence through the discrete curvature
\begin{equation}
 E_B(N)=E(N)+E(N+2)-2E(N+1).
 \label{eq:pairbinding}
\end{equation}

Figure~\ref{fig:pwave_energy}(a) shows an increasing energy envelope with regular oscillations for both $\lambda=3.0$ and $3.5$. The pronounced valleys near $N=21,25,29$ reflect the discrete single-particle closed shells of the finite periodic cell.
To reduce this shell contribution, we subtract the noninteracting
curvature
$E_B^{(0)}(N)=E^{(0)}(N)+E^{(0)}(N+2)-2E^{(0)}(N+1)$,
evaluated at the same density, and define
$\delta E_B(N)=E_B(N)-E_B^{(0)}(N)$. The corresponding noninteracting energies are shown in the inset of Fig.~\ref{fig:pwave_energy}(a).

The shell-corrected curvature alternates around zero in Figs.~\ref{fig:pwave_energy}(b,c), corresponding to $\lambda=3.0$ and $3.5$. We exclude the points for which the intermediate system $N+1$ is a closed shell, as indicated by the gray bands, because these points remain particularly sensitive to shell structure. In the weak-pairing $p$-wave regime, odd $N$ accommodates the occupied zero-momentum mode while the remaining particles form pairs of nonzero opposite momenta. The adjacent even-$N$ sectors instead contain a finite-energy blocked quasiparticle.
This reverses the odd--even pattern familiar from conventional
$s$-wave pairing yielding $\delta E_B(N)<0$ for odd $N$ and
$\delta E_B(N)>0$ for even $N$. 

We estimate the finite-size pairing gap from the staggering amplitude as $\Delta(N)=|\delta E_B(N)|/2$~\cite{palkanoglouOddevenStaggeringPairing2020}.
Averaging over the admissible curvatures constructed from the calculated systems with $13\leq N\leq37$ gives consistent results for PfJMLP and PfJB, with
$\Delta/\varepsilon_F\simeq0.0270$--$0.0280$ at $\lambda=3.0$ and
$\Delta/\varepsilon_F\simeq0.0388$--$0.0398$ at $\lambda=3.5$. The uncertainties quoted in the legends of
Figs.~\ref{fig:pwave_energy}(b,c) are the standard deviations
of the gap estimates across the admissible particle numbers. The latter agrees in scale with the FHNC maximum $\Delta_{\max}/\varepsilon_F=0.0376$ at $k_F\sigma=0.7$ and $\lambda=3.567$ for the universal interaction~\cite{shiWherePWaveSuperfluid2026}. Both approaches thus find appreciable pairing near the homogeneous-fluid instability. The NQS values are finite-size estimates, with their particle-number dependence and Monte Carlo uncertainties shown in Fig.~\ref{fig:pwave_energy}(a-c).

Finally, Fig.~\ref{fig:pwave_energy}(d) shows the normalized density correlation function $g(r)$ for $N=37$ at the two interaction strengths. As the separation decreases from large distances, $g(r)$ drops below unity because exchange-induced antibunching suppresses the probability of finding two fermions close together, producing the Pauli hole. At even shorter separations, the shielding core, whose scale is set by the potential minimum $\sigma=0.7/k_F$, further suppresses $g(r)$ toward zero. This additional suppression reflects the interaction-induced correlations and shows how microwave shielding reduces close molecular encounters in the paired gas. The coherence and internal structure of the pairs are examined through the TBDM in the next section.

\subsection{TBDM and chiral $p$-wave pairing}
\label{sec:TBDM_ODLRO}

\begin{figure}[tbp]
\includegraphics[width=\columnwidth]{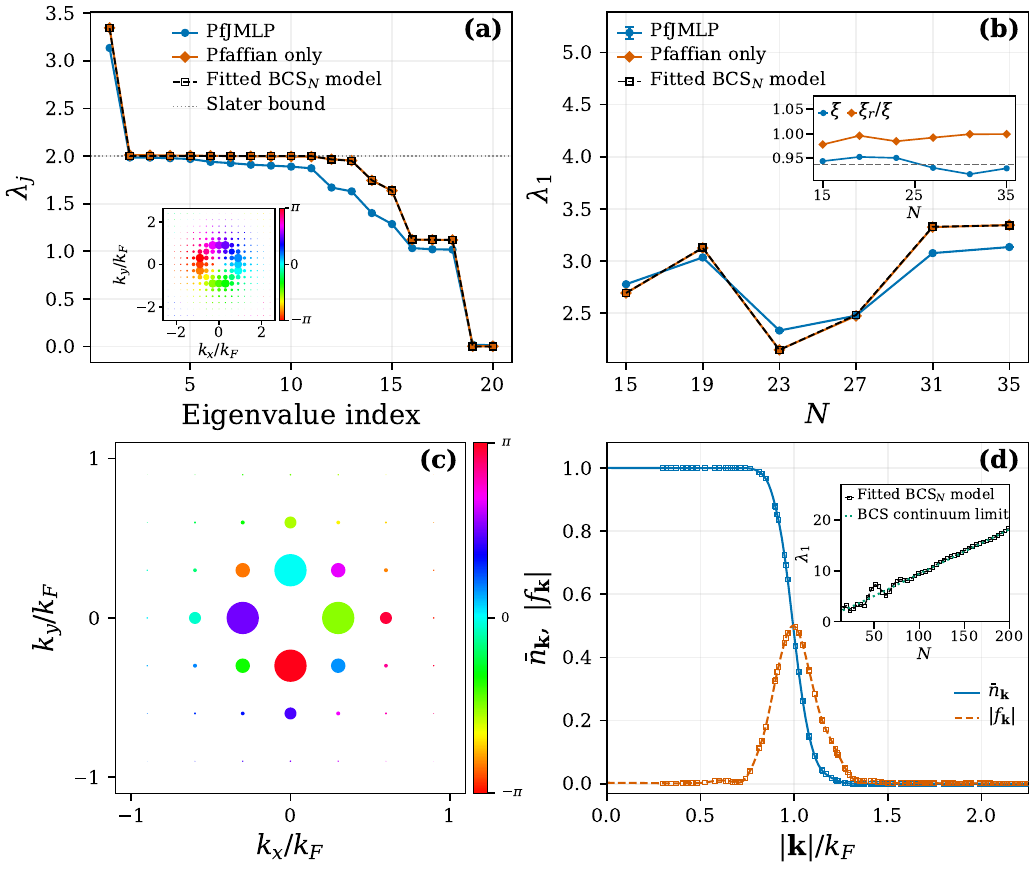}
\caption{Pair correlations and reconstructed pairing orbital of the
$C_4$-projected PfJMLP states at $\lambda=3.5$ and $k_F\sigma=0.7$.
(a) Twenty largest eigenvalues of the zero-pair-momentum TBDM for $N=35$: the full PfJMLP state (blue circles), the bare-Pfaffian comparison (orange diamonds), and the number-projected BCS model obtained from the common occupation profile (black dashed lines with open squares). The dashed horizontal line marks the Slater bound $2$.
The inset shows the corresponding leading PfJMLP pair
eigenfunction in momentum space, with marker area encoding its
magnitude and color indicating its phase. (b) Largest eigenvalue versus $N$ for the same three states.
The inset shows the zero-pair-momentum TBDM trace ratio $\xi$ of the full PfJMLP state and the bare-Pfaffian comparison over the same momentum window by blue dots. The dashed line marks the mean
$0.938\pm0.006$, with the standard error evaluated across six particle numbers. The orange diamonds further show the ratio $\xi_r/\xi$ approaching one when $N$ increases.  (c) The single-Pfaffian pairing orbital $\widetilde\phi_{\mathbf k}$ for $N=35$, with marker area encoding its magnitude and color indicating its phase.
(d) Angularly averaged occupation $\bar n_{\mathbf k}$ of the common fitted profile and the associated $|f_{\mathbf k}|=\sqrt{\bar n_{\mathbf k}(1-\bar n_{\mathbf k})}$. The underlying profile $\bar n_{\mathbf k}$ is 2D
and $C_4$-symmetric. For the plotted radial diagnostic, the square root is taken
after angular averaging of the occupation. The inset extends the number-projected BCS leading
eigenvalue to $N\leq200$ and compares it with the continuum grand-canonical reference for the same profile.}
\label{fig:pwave_tbdm}
\end{figure}

To characterize pair condensation and resolve the internal structure of the Cooper pairs, we consider the TBDM
\begin{equation}
 G^{(2)}(\mathbf r_1,\mathbf r_2;\mathbf r_1',\mathbf r_2')=
 \langle \Psi_{\mathrm{GS}}|
 \hat\psi^\dagger(\mathbf r_1')\hat\psi^\dagger(\mathbf r_2')
 \hat\psi(\mathbf r_2)\hat\psi(\mathbf r_1)
 |\Psi_{\mathrm{GS}}\rangle,
 \label{eq:tbdm}
\end{equation}
where $\hat\psi^\dagger(\mathbf r)$ and $\hat\psi(\mathbf r)$ are fermionic field operators. For a normalized first-quantized wave function $\Psi_{\mathrm{GS}}(\mathbf R)$, the corresponding $N$-particle state in second quantization is
\begin{equation}
|\Psi_{\mathrm{GS}}\rangle=
\frac{1}{\sqrt{N!}}
\int d\mathbf R\,
\Psi_{\mathrm{GS}}(\mathbf R)
\prod_{j=1}^{N}\hat\psi^\dagger(\mathbf r_j)|0\rangle,
\end{equation}
where $|0\rangle$ denotes the vacuum. Since $|\Psi_{\mathrm{GS}}\rangle$ has a fixed particle number, $\operatorname{Tr}G^{(2)}=N(N-1)$. As discussed in Sec.~\ref{symmetry}, for
$N-1\equiv2,6\pmod8$, rotational projection separates the two opposite chiralities into the $m=1,3$ sectors corresponding to
$p_x\pm ip_y$ superfluid states. We therefore consider $N=15,19,23,27,31,35$, for which the pair number $N_{\mathrm p}=(N-1)/2$ is odd, and examine the pair structure within the selected chiral branch.

Translational symmetry block-diagonalizes $G^{(2)}$ into sectors of fixed COM momentum $\mathbf Q$ as
\begin{equation}
G^{(2)}(\mathbf r_1,\mathbf r_2;\mathbf r_1',\mathbf r_2')
=
\frac{1}{\mathcal S}
\sum_{\mathbf Q}
e^{i\mathbf Q\cdot(\mathbf r_c-\mathbf r'_c)}
G_{\mathbf Q}(\mathbf x,\mathbf x'),
\end{equation}
where $\mathbf r_c=(\mathbf r_1+\mathbf r_2)/2$ and
$\mathbf r'_c=(\mathbf r_1'+\mathbf r_2')/2$
are the corresponding COM coordinates. Within each $\mathbf Q$ sector,
$G_{\mathbf Q}(\mathbf x,\mathbf x')$ depends only on the relative coordinates
$\mathbf x=\mathbf r_1-\mathbf r_2$ and
$\mathbf x'=\mathbf r_1'-\mathbf r_2'$. Fourier transformation of the relative coordinates further gives
\begin{equation}
G_{\mathbf Q}(\mathbf x,\mathbf x')
=
\frac{1}{\mathcal S}
\sum_{\mathbf k,\mathbf k'}
e^{i\mathbf k\cdot\mathbf x-i\mathbf k'\cdot\mathbf x'}
\Gamma_{\mathbf Q}(\mathbf k,\mathbf k'),
\label{GQ}
\end{equation}
with the pair density matrix
$\Gamma_{\mathbf Q}(\mathbf k,\mathbf k')
=
\langle
\hat\Delta_{\mathbf Q}^{\dagger}(\mathbf k')
\hat\Delta_{\mathbf Q}(\mathbf k)
\rangle$
in momentum space, where the corresponding pair and single-particle operators are
$\hat\Delta_{\mathbf Q}(\mathbf k)=
\hat c_{\mathbf Q/2-\mathbf k}
\hat c_{\mathbf Q/2+\mathbf k}$ and
$\hat c_{\mathbf k}=
\int d\mathbf r\,
e^{-i\mathbf k\cdot\mathbf r}
\hat\psi(\mathbf r)/\sqrt{\mathcal S}$.
Diagonalizing $\Gamma_{\mathbf Q}(\mathbf k,\mathbf k')$ yields orthonormal pair modes
$\Phi_{\nu}^{(\mathbf Q)}(\mathbf k)$
and corresponding eigenvalues
$\lambda_{\nu,N}^{(\mathbf Q)}$. A leading eigenvalue proportional to $N$ in the thermodynamic limit signals pair off-diagonal long-range order ~\cite{yangConceptOffDiagonalLongRange1962}.

The significance of the spectrum can be seen by first considering an unpaired Slater-determinant state describing noninteracting fermions in the periodic box. Wick's theorem gives the Hartree--Fock (HF) expression
\begin{equation}
\Gamma_{\mathbf Q}^{\mathrm{HF}}(\mathbf k,\mathbf k')
=
\gamma_{\mathbf Q}(\mathbf k)
\gamma_{\mathbf Q}(-\mathbf k)
\left(
\delta_{\mathbf k,\mathbf k'}
-
\delta_{\mathbf k,-\mathbf k'}
\right),
\end{equation}
where $\gamma_{\mathbf Q}(\mathbf k)=
\langle
\hat c_{\mathbf Q/2+\mathbf k}^{\dagger}
\hat c_{\mathbf Q/2+\mathbf k}
\rangle$
is the occupation of the single-particle mode $\mathbf Q/2+\mathbf k$.
An occupied pair of distinct modes, i.e., $\gamma_{\mathbf Q}(\mathbf k)=\gamma_{\mathbf Q}(-\mathbf k)=1$, gives eigenvalues $2$ and $0$. The factor of two reflects the inclusion of both $\mathbf k$
and $-\mathbf k$ in the relative-momentum basis. Thus, no single Slater determinant can produce an eigenvalue larger than $2$. For a grand-canonical BCS state, Wick's theorem gives
$\Gamma_{\mathbf Q}
=
\Gamma_{\mathbf Q}^{\mathrm{HF}}
+
\Gamma_{\mathbf Q}^{\mathrm{pair}}$, where
$\Gamma_{\mathbf Q}^{\mathrm{pair}}(\mathbf k,\mathbf k')
=
\langle\hat\Delta_{\mathbf Q}^{\dagger}(\mathbf k')\rangle
\langle\hat\Delta_{\mathbf Q}(\mathbf k)\rangle$
is the anomalous contribution associated with Cooper pairing, and $\Gamma_{\mathbf Q}^{\mathrm{HF}}$ has the same form
as above, with $\gamma_{\mathbf Q}$ evaluated in the BCS state. This contribution $\Gamma_{\mathbf Q}^{\mathrm{pair}}$ generates a collective pair mode whose eigenvalue can exceed the Slater bound $2$. For zero-COM pairing it occurs at $\mathbf Q=0$. Number projection makes the anomalous expectation $\langle\hat\Delta_{\mathbf Q}\rangle$ vanish, but preserves the pair coherence contained in the TBDM.

We analyze $\Gamma_{\mathbf Q}$ primarily within PfJMLP, whose explicit pair orbital permits a direct interpretation of the correlations. Appendix~\ref{app:additional_results} presents the corresponding PfJB spectra and pair modes, which show the same qualitative pairing signatures. Among the pair-momentum sectors examined, the largest eigenvalue occurs at $\mathbf Q=0$. We therefore focus on this sector and order its eigenvalues $\lambda_{\nu,N}^{(0)}$ in descending order. For $N=35$, the blue dots in Fig.~\ref{fig:pwave_tbdm}(a) show a single eigenvalue above the Slater bound $2$, clearly separated from the remaining spectrum. This identifies a dominant coherent pair mode beyond a single Slater determinant and provides direct evidence for Cooper
pairing in the zero-COM-momentum sector. The pair mode wave function $\Phi_1^{(\mathbf 0)}(\mathbf k)$ in momentum space, shown in the inset of Fig.~\ref{fig:pwave_tbdm}(a), has a $2\pi$ phase winding around the origin, characteristic of chiral $p$-wave pairing. Fermionic antisymmetry requires
$\Phi_1^{(\mathbf 0)}(-\mathbf k)
=
-\Phi_1^{(\mathbf 0)}(\mathbf k)$
and hence
$|\Phi_1^{(\mathbf 0)}(\mathbf 0)|=0$. The particle-number dependence of the leading eigenvalue $\lambda_{1,N}^{(\mathbf 0)}$ is shown by the blue dots in Fig.~\ref{fig:pwave_tbdm}(b). Together with the symmetry analysis and energy staggering, these spectra support chiral pairing in the finite systems studied. The thermodynamic condensate fraction is determined by the large-$N$ limit of $\lambda_{1,N}^{(0)}/N$.

To interpret Figs.~\ref{fig:pwave_tbdm}(a,b), we express the unprojected PfJMLP state as a number-projected BCS reference dressed by Jastrow correlations:
\begin{equation}
|\Psi[J,\phi]\rangle
=\frac{1}{\sqrt{\mathcal Z_J}}\,\mathcal U[J]|\mathrm{BCS}(\phi)\rangle_N,
\end{equation}
where $\mathcal Z_J={}_N\langle\mathrm{BCS}(\phi)|
\mathcal U^\dagger[J]\mathcal U[J]|\mathrm{BCS}(\phi)\rangle_N$. Introducing $J(\mathbf R)=\sum_{i<j}j(\mathbf r_i-\mathbf r_j)$, the nonunitary operator generating the Jastrow correlations is
\begin{equation}
\mathcal U[J]=e^{\frac12\int d^2r_1\,d^2r_2\,
j(\mathbf r_1-\mathbf r_2)
\hat\psi^\dagger(\mathbf r_1)\hat\psi^\dagger(\mathbf r_2)
\hat\psi(\mathbf r_2)\hat\psi(\mathbf r_1)}.
\end{equation}
The reference state is $|\mathrm{BCS}(\phi)\rangle_N=
\widehat P_N|\mathrm{BCS}(\phi)\rangle/\sqrt{Z_N}$, where
$\widehat P_N$ projects onto $N$ particles and $Z_N$ normalizes the projected state. The underlying odd-parity BCS state reads
\begin{equation}
|\mathrm{BCS}(\phi)\rangle
=\hat c_{\mathbf 0}^{\dagger}
\prod_{\mathbf k\in\mathcal K_+}
\left(
u_{\mathbf k}
-
v^*_{\mathbf k}
\hat c_{\mathbf k}^{\dagger}
\hat c_{-\mathbf k}^{\dagger}
\right)|0\rangle.
\label{eq:sec4_BCS}
\end{equation}
Here, $\mathcal K_+$ contains one representative of each nonzero momentum pair $\{\mathbf k,-\mathbf k\}$. We take the Bogoliubov amplitudes $u_{\mathbf k}\in\mathbb R$ and
$v_{\mathbf k}=|v_{\mathbf k}|e^{-i\varphi_{\mathbf k}}$, with $|u_{\mathbf k}|^2+|v_{\mathbf k}|^2=1$. The occupied zero-momentum mode accounts for the unpaired fermion in the
odd-$N$ weak-pairing state. The Bogoliubov amplitudes are
related to the Fourier transform of the pairing orbital,
$\phi_{\mathbf k}=\int d\mathbf r\,
\phi(\mathbf r)e^{-i\mathbf k\cdot\mathbf r}/\sqrt{\mathcal S}$,
through
$v_{\mathbf k}=-a_N\phi_{\mathbf k}^*u_{\mathbf k}$ and
$u_{\mathbf k}=1/\sqrt{1+|a_N\phi_{\mathbf k}|^2}$. The positive coefficient $a_N$ is chosen so that
$2\sum_{\mathbf k\in\mathcal K_+}|v_{\mathbf k}|^2=N-1$. This fixes the mean number of the auxiliary grand-canonical BCS state $|\mathrm{BCS}(\phi)\rangle$,
and an overall rescaling of the pairing orbital changes only the normalization after projection onto fixed $N$. This choice provides a grand-canonical reference at the same
mean particle number, whose correlation functions can be
evaluated efficiently using Wick's theorem. For local
number-conserving observables, the projected and grand-canonical
descriptions become equivalent in the thermodynamic limit.

The normalized rotation-projected states are
$|\Psi_m\rangle=\mathcal P_m|\Psi[J,\phi]\rangle/\sqrt{w_m}$, with $w_m=\langle\Psi[J,\phi]|\mathcal P_m|\Psi[J,\phi]\rangle$. We find that the Jastrow exponent is nearly invariant under the square-cell rotations.
This motivates us to construct a single-Pfaffian representation $|\Psi[J,\widetilde\phi]\rangle$ of the projected many-body state, where the pairing orbital $\widetilde\phi$ is constructed from
the orbital projection $\mathcal P_\ell\phi$ into the sector
$\ell=\pm1$, with $N_{\mathrm p}\ell\equiv m\pmod4$. As detailed in Appendix~\ref{app:orbital_BCS}, the resulting Jastrow-correlated state $|\Psi[J,\widetilde\phi]\rangle$ has normalized squared overlap greater than $0.99$ with the selected $|\Psi_m\rangle$ for all six particle numbers considered. The reconstructed orbital $\widetilde\phi_{\mathbf k}$ in momentum space for $N=35$, shown in Fig.~\ref{fig:pwave_tbdm}(c), exhibits a $2\pi$ phase winding. This accurate representation identifies a chiral $p_x\pm ip_y$ paired reference state $|\mathrm{BCS}(\widetilde\phi)\rangle_N$ dressed by the Jastrow correlations and permits the effects of the two factors on the pair-density matrix to be examined separately. Appendix~\ref{app:orbital_BCS} derives the zero-COM pair-density matrix $\bar{\Gamma}_{\mathbf Q=0}(\mathbf k,\mathbf p)$ of $|\mathrm{BCS}(\widetilde\phi)\rangle_N$ from its occupations $|v_{\mathbf k}|^2$, the anomalous correlation $f_{\mathbf k}=u_{\mathbf k}v_{\mathbf k}^*$
of the auxiliary grand-canonical BCS state, and the number-projection normalization. Here, a diagonal unitary transformation removes the phases of $f_{\mathbf k}$, so this reference spectrum $\bar{\lambda}_{\nu,N}^{(\mathbf 0)}$ depends on $|v_{\mathbf k}|^2$ but not on the pairing phases. Its eigenvectors contain the phase information and therefore resolve the chirality of the pair mode. For comparison, we independently compute the spectrum of the
$C_4$-projected bare state
$\mathcal P_m|\mathrm{BCS}(\phi)\rangle_N$
by Monte Carlo sampling shown by the orange diamonds in
Fig.~\ref{fig:pwave_tbdm}(a). Its agreement with the reconstructed
reference spectrum provides an additional check of
the single-Pfaffian representation with pairing orbital
$\widetilde\phi$. The leading eigenvalue
$\bar{\lambda}_{1,N}^{(\mathbf 0)}$
provides a finite-system measure of coherent pairing
in this reference state. Figure~\ref{fig:pwave_tbdm}(b) compares the corresponding leading eigenvalues with those $\lambda_{1,N}^{(\mathbf 0)}$ of the full PfJMLP state.

The blue dots in the inset of Fig.~\ref{fig:pwave_tbdm}(b)
show the zero-COM trace ratio
$\xi=\operatorname{tr}\Gamma_{\mathbf0}/
\operatorname{tr}\bar\Gamma_{\mathbf0}$
between the full state and the bare-Pfaffian reference,
evaluated over the same momentum window. Averaging $\xi$ over the six particle numbers gives $0.938\pm0.006$,
where the uncertainty is the standard error of the mean
across these particle numbers. The trace $\operatorname{tr}\Gamma_{\mathbf0}
=\sum_{\mathbf k\ne\mathbf0}
\langle \hat c^\dagger_{\mathbf k}\hat c_{\mathbf k}\hat c^\dagger_{-\mathbf k}\hat c_{-\mathbf k}\rangle$ counts the total weight of opposite-momentum pairs. For a complete momentum basis, the number-projected BCS reference has $\operatorname{tr}\overline\Gamma_{\mathbf0}=N-1$, because every nonzero-momentum particle is accompanied by its opposite-momentum partner. We further verify convergence with respect to the momentum cutoff by enlarging the momentum window, which leaves
$\operatorname{tr}\Gamma_{\mathbf0}$ unchanged within numerical accuracy, while the reference trace still satisfies
$\operatorname{tr}\bar\Gamma_{\mathbf0}=N-1$ to the same accuracy. The Jastrow factor generates configurations in
which $\mathbf k$ and $-\mathbf k$ are not necessarily occupied together, by transferring momentum between particles belonging to different pairs in the reference state. This can redistribute pair weight from $\mathbf Q=0$ to finite-$\mathbf Q$
sectors, reducing the zero-COM trace while preserving the total
many-body momentum and the total two-body trace $N(N-1)$. This redistribution has two visible effects on the spectrum.
First, several nonleading eigenvalues get further reduced compared to the reference state [Fig.~\ref{fig:pwave_tbdm}(a)]. Their eigenmodes are predominantly associated with momenta near the Fermi surface, consistent with interaction-induced broadening of the occupation distribution. Second, the leading eigenvalue is modified, with a reduction visible at the larger sizes $N>27$. Shell effects can mask or reverse this reduction in smaller systems, as seen for $N=15$ and $23$ in Fig.~\ref{fig:pwave_tbdm}(b). The complete spectra in Fig.~\ref{fig:pfjmlp_jastrow_spectra} of Appendix~\ref{app:orbital_BCS} show both changes across all six particle numbers. 

We further fit the orbital-derived BCS occupations $|v_{\mathbf k}|^2$ for $N=15,19,23,27,31,35$ with a common bounded, $C_4$-symmetric momentum-space profile $\bar n_{\mathbf k}$, as detailed in Appendix~\ref{app:orbital_BCS}. These are the occupations of the auxiliary grand-canonical BCS reference. The associated 2D coherence magnitude is $|f_{\mathbf k}|=\sqrt{\bar n_{\mathbf k}(1-\bar n_{\mathbf k})}$. Figure~\ref{fig:pwave_tbdm}(d) displays the angularly averaged occupation and $|f_\mathbf{k}|$ derived from it, while the TBDM uses the 2D coherence amplitudes before angular averaging. Remarkably, evaluating the common profile on the momentum grid of each finite system reproduces the full bare-Pfaffian spectra $\bar\lambda_{\nu,N}^{(\mathbf 0)}$, as shown by the black squares in Figs.~\ref{fig:pwave_tbdm}(a,b) and~\ref{fig:pfjmlp_jastrow_spectra} of
Appendix~\ref{app:orbital_BCS}. This agreement indicates that the particle-number dependence of $|\mathrm{BCS}(\widetilde\phi)\rangle_N$ is
captured predominantly by the changing momentum discretization, rather than by a substantial change in the underlying continuum
occupation profile $\bar n_{\mathbf k}$. Increasing $N$ introduces additional
momentum modes sampling the same functions $\bar n_{\mathbf k}$ and
$|f_{\mathbf k}|$, providing an auxiliary BCS model that can be continued to larger sizes. For this reconstructed BCS model, the number-projected and grand-canonical leading eigenvalues approach the same extensive behavior at fixed density. The inset of Fig.~\ref{fig:pwave_tbdm}(d) compares their continuation to $N\leq200$ and shows a common asymptotic slope of approximately $0.088$. With the ordered-pair normalization used here, the fraction of particles in the pair condensate of the BCS reference is
$f_c^{\mathrm{BCS}}
=\lim_{N\to\infty}\bar\lambda_{1,N}^{(0)}/N
=n^{-1}\int d^2k
\bar n_{\mathbf k}(1-\bar n_{\mathbf k})/(2\pi)^2
\simeq 0.088$,
where $n=N/\mathcal S$. This expression connects the extensive eigenvalue directly to the integrated $|f_\mathbf{k}|^2$. For a conventional BCS occupation profile with a small gap $\Delta_{\mathrm{BCS}}$, the coherence is concentrated in a narrow region around the Fermi surface, giving the familiar scaling $f_c^{\mathrm{BCS}}\sim C\Delta_{\mathrm{BCS}}/\varepsilon_F$, with a dimensionless coefficient $C$ set by the momentum dependence of the pairing.

We now consider how the Jastrow factor modifies the condensate
fraction of the reference state. The measured reduction of the zero-COM trace due to the Jastrow factor is
$1-\xi=(6.24\pm0.57)\%$
[the inset of Fig.~\ref{fig:pwave_tbdm}(b)], with the uncertainty
again taken across particle numbers.
This trace reduction alone does not determine the depletion
of the leading pair mode. For a Fermi-surface broadening of
fixed physical width $\delta k$, the number of affected
momentum modes scales as $L^2k_F\delta k$, and hence as $N$
at fixed density, representing a fraction
$\sim\delta k/k_F$ of the total particle number.
The nonleading spectrum can therefore carry an extensive
change in pair weight even when each of its eigenvalues
remains of order unity. To estimate the thermodynamic condensate fraction of the full
Jastrow--Pfaffian state, we therefore separate the leading
eigenvalue from the remaining spectral weight in the zero-COM
sector. We define
$\lambda_{r,N}^{(0)}
=\operatorname{tr}\Gamma_{\mathbf0}-\lambda_{1,N}^{(0)}$
and
$\bar\lambda_{r,N}^{(0)}
=\operatorname{tr}\bar\Gamma_{\mathbf0}
-\bar\lambda_{1,N}^{(0)}$,
and introduce the ratios
$\xi_1=\lambda_{1,N}^{(0)}/\bar\lambda_{1,N}^{(0)}$
and
$\xi_r=\lambda_{r,N}^{(0)}/\bar\lambda_{r,N}^{(0)}$.
Together with the trace ratio $\xi$, these satisfy the exact
identity
\begin{equation}
\xi_1
=
\xi+(\xi-\xi_r)
\left(
\frac{\operatorname{tr}\bar\Gamma_{\mathbf0}}
{\bar\lambda_{1,N}^{(0)}}-1
\right),
\end{equation}
where the particle-number dependence of the ratios is left
implicit. Since $\operatorname{tr}\bar\Gamma_{\mathbf0}=N-1$,
the factor in parentheses approaches
$1/f_c^{\mathrm{BCS}}-1$ in the thermodynamic limit.

The inset of Fig.~\ref{fig:pwave_tbdm}(b) shows $\xi_r/\xi$
as orange diamonds. Although the leading-mode ratio exhibits
appreciable finite-size variations, $\xi_r/\xi$ lies close
to unity and approaches it more closely for the largest
systems considered. This behavior supports an extrapolation
in which the leading and remaining spectral weights acquire
the same relative suppression at large $N$.
Assuming that this trend continues and that the trace ratio
approaches a value consistent with its measured mean,
$\xi_\infty\simeq0.938$, the identity above gives
$\xi_1\to\xi_\infty$, since
$\bar\lambda_{1,N}^{(0)}/(N-1)\to f_c^{\mathrm{BCS}}>0$.
The resulting estimate is
$f_c^{\mathrm{PfJMLP}}
\simeq\xi_\infty f_c^{\mathrm{BCS}}\simeq0.083$.

In the thermodynamic BCS limit, the dominant pair eigenmode
of $\bar\Gamma_{\mathbf0}$ approaches the normalized anomalous
correlation $f_{\mathbf k}$. Since
$f_{\mathbf k}=-a_N\widetilde\phi_{\mathbf k}/
(1+|a_N\widetilde\phi_{\mathbf k}|^2)$,
it has the same chiral phase structure as the reconstructed
pairing orbital, up to an overall phase.
The leading mode of the full pair-density matrix in the inset
of Fig.~\ref{fig:pwave_tbdm}(a) exhibits the same winding.
Thus, the observed Jastrow-induced changes in the pair spectrum
coexist with a robust chiral structure of the dominant mode
in the finite systems studied.

\section{Conclusions and outlook}
\label{sec:conclusion}

We have developed an NQS description of self-binding
and chiral $p$-wave pairing in quasi-2D fermionic
MSPMs. The calculations resolve the
finite-system crossover from an extended gas to a compact droplet
and show how self-binding can be identified even when the many-body
state preserves translational symmetry. In particular, a uniform
laboratory density can conceal an internally localized droplet,
while its freely distributed COM produces a large low-momentum
density response. Intrinsic densities, pair correlations, and
connected structure factors separate this collective motion from
the internal liquid structure. Once the droplets are small compared
with the confinement scales, their intrinsic correlations agree
closely between the periodic box and harmonic trap, and their
structure factors resemble those of finite helium droplets.

In the extended gas, symmetry projection, particle-number
staggering, and TBDM provide complementary
signatures of chiral pairing. The symmetry analysis distinguishes
opposite chiral branches from their finite-system symmetry-restored
combinations, while the energy staggering reflects the occupied
zero-momentum mode of the odd-$N$ weak-pairing state. The resulting
finite-size gap estimates reach approximately $0.04\varepsilon_F$,
consistent in scale with the companion FHNC prediction near the
homogeneous-fluid instability~\cite{shiWherePWaveSuperfluid2026}.
The dominant zero-COM pair mode exhibits the phase winding of
$p_x\pm ip_y$ pairing. Moreover, the compact PfJMLP representation
permits a high-overlap reconstruction of the selected chiral states
as number-projected BCS references dressed by Jastrow correlations.
A common continuum occupation profile captures most of the
particle-number dependence of the TBDM leading eigenvalue.
Continuing this reference to larger systems and incorporating the
observed trends in the relative spectral weights supports an
estimate $f_c^{\mathrm{PfJMLP}}\simeq0.083$ for the thermodynamic
condensate fraction of the correlated state. This construction
connects the finite-system spectra to an explicit description of
coherent pairing and additional short-range correlations.

The comparison between PfJMLP and PfJB also illustrates the role of
physical structure in neural variational calculations. With approximately $300$ parameters, PfJMLP captures the principal
physical signatures obtained with the approximately
$8000$-parameter PfJB benchmark ansatz. Its explicit orbital and Jastrow
structure also provides a direct interpretation of the underlying
correlations. The additional flexibility of PfJB yields further
energetic improvements in some regimes but requires greater
computational effort for optimization. In our droplet calculations,
the physically motivated envelope is important for reliably
optimizing self-bound states even with the flexible PfJB ansatz. Particle-transfer moves further facilitate sampling between
gas-like and competing clustered configurations to achieve ergodicity. The analytic core Jastrow factor addresses the more general
challenge posed by singular repulsive interactions. By incorporating
the two-body short-distance solution, it suppresses local-energy
outliers and stabilizes optimization. This construction extends
beyond MSPMs to repulsive cores $V(s)\sim bs^{-p}$ with $b>0$
and $p>2$, providing a general strategy for incorporating the
required asymptotic behavior into neural wave functions.

A central open question is whether the self-bound fermionic
droplets themselves support chiral pairing. Addressing this
possible coexistence requires determining the equilibrium density
and pair coherence together, including the effects of the droplet
surface and finite particle number. Such a study would connect the
structural analogy with helium liquids to the question of
superfluid order in a molecular droplet. Finite-temperature
extensions should further distinguish pair formation from phase
coherence and determine how superfluid stiffness, vortex
fluctuations, and thermal expansion constrain the accessible paired
regime. Time-dependent calculations could then examine how
microwave and confinement ramps prepare these states or instead
induce nucleation and fragmentation.

The tunability of microwave dressing offers additional ways to
explore this competition. Anisotropic interactions and structured
confinement could modify both the pairing symmetry and the tendency
toward spatial order, motivating extensions of the present approach
beyond the isotropic continuum system. Studies of finite-temperature
bosonic molecular liquids and microwave-induced supersolidity
already illustrate the range of correlated phases accessible on
this platform~\cite{zhangQuantumPhasesFiniteTemperature2025,
zhangSupersolidPhasesMicrowaveShielded2025}.
The combination of explicit pairing orbitals, short-range
correlations, and flexible neural features provides a starting
point for investigating their fermionic counterparts.

For experiments, the calculated density correlations, structure
factors, and pairing scales provide quantitative targets for
distinguishing self-binding from an extended paired gas as the
interaction and confinement are varied. Establishing this
distinction is essential when seeking strong pairing near a
density instability. A further step is to calculate vortex and
boundary excitations of the correlated molecular states and
determine whether they support the Majorana modes associated with
weak-pairing chiral superfluids~\cite{readPairedStatesFermions2000,
ivanovNonAbelianStatistics2001}. Together with studies of their
preparation and stability, this would connect the many-body physics
resolved here to molecular realizations of non-Abelian excitations
and their use in topological quantum
computation~\cite{nayakNonAbelianAnyons2008}.

\section*{Acknowledgments}
We thank Arthur Christianen, Xiaoling Cui, Dajun Wang, and Su Yi for useful discussions. This work was supported by the National Key Research and Development Program of China (Grant Nos.~2021YFA1408604 and 2021YFA0718304) and the NSFC (Grant Nos.~12525413 and 12135018).

\appendix
\section{Numerical settings and convergence of the variational optimization}
\label{app:numerics}

The sampling and SR methods are introduced
in Secs.~\ref{sec:vmc} and~\ref{sec:SR}. Here, we summarize their
numerical settings and the checks used to distinguish convergence of
the variational state from too restrictive optimization or insufficient
equilibration of the Monte Carlo walkers.

Table~\ref{tab:numerics} summarizes the network architecture,
sampling parameters, and initial SR settings. Fresh runs use
Xavier-initialized network weights \cite{glorotUnderstandingDifficultyTraining2010} and initial particle positions uniformly placed in a disk
of radius $10r_0$ around the origin. In Sec.~\ref{sec:results}, independent optimizations are followed by hysteresis tests, continuing trained states toward both stronger and weaker interactions initializing from the previous optimized variational parameters.
These warm starts are particularly important near the
gas--droplet transition, where independent runs can converge
to competing metastable states. We select the lowest
converged energy found among the optimization attempts.
In Sec.~\ref{sec:pwave}, we first optimize the states at $\lambda=3$ for the
particle-number scan. The optimized
$\lambda=3$ states then initialize the $\lambda=3.5$
calculations warm-started at the same particle number.
The initial values in Table~\ref{tab:numerics} refer to
fresh baseline runs. Warm starts inherit the variational
parameters and may use more conservative initial SR settings,
with smaller $q_{\max}$ and $\Delta_{\mathrm{SR}}$ to stabilize
the optimization after transfer.

For $\lambda>0$, the core Jastrow scale $\alpha_{\mathrm{core}}$ is fixed by the interaction
coefficient $b_5$ given by Eq.~\eqref{eq:core_mspm_contact}, while at $\lambda=0$, the core factor is absent. After initial equilibration, each parameter update is followed by Metropolis--Hastings steps with the updated wave function.
The adaptive widths $w_{\mathrm a}$ and $w_{\mathrm t}$ are
multiplied or divided by $1.1$ when their acceptance rates
lie above or below the respective target intervals,
within the bounds listed in Table~\ref{tab:numerics}.

\begin{table}[t]
\caption{Baseline numerical settings for the calculations in
Secs.~\ref{sec:results} and~\ref{sec:pwave}. Symbols follow
Sec.~\ref{sec:method}, with $r_0=10^3a_B$. GELU denotes the Gaussian error linear unit. Values apply to both ans\"atze
unless indicated. For adaptive proposal widths and SR parameters, the initial value is
followed by its allowed range in brackets. }
\label{tab:numerics}
\centering\small
\begin{tabular}{@{}p{0.60\columnwidth}p{0.35\columnwidth}@{}}
\toprule
Setting & Value\\
\midrule
\multicolumn{2}{@{}l}{\emph{Wave function}}\\
Pfaffians per unprojected state & $1$\\
MLP hidden layers / width & $1$ / $16$\\
Hidden activation & GELU \cite{hendrycksGaussianErrorLinear2023} \\
Interaction layers $T$ (PfJB) & $2$\\
Initial envelope $\kappa_{\mathrm{rel}}r_0^2$, $\kappa_{\mathrm{int}}r_0^2$  & $0.01$ (both)\\
Core order $q$ & $3/2$\\
Core scale $\alpha_{\mathrm{core}}$ & $2\sqrt{Mb_5}/3$\\
\midrule
\multicolumn{2}{@{}l}{\emph{Sampling}}\\
Total walkers $N_{\mathrm w}$ & $2048$\\
Initial equilibration steps & $5000$\\
Steps between parameter updates & 40 \\
$(p_{\rm G},p_{\rm tr},p_{\rm COM})$, box & $(0.5,0.4,0.1)$\\
$(p_{\rm G},p_{\rm tr},p_{\rm COM})$, trap & $(0.6,0.4,0)$\\
All-particle width $w_{\mathrm a}/r_0$ & $0.02\ [10^{-5},5]$\\
Transfer probability $\epsilon$ & $0.5$\\
Transfer width $w_{\mathrm t}/r_0$ & $1.5\ [0.8,3]$\\
Broad width $w_{\mathrm b}$, box / trap & $L/4$ / $a_{0}$\\
Target acceptance, Gaussian  & $[0.50,0.55]$\\
Target acceptance, transfer & $[0.05,0.30]$\\
\midrule
\multicolumn{2}{@{}l}{\emph{Stochastic reconfiguration}}\\
Damping $d_{\mathrm{SR}}$ & $10^{-3}$\\
$q_{\max}$ & $5\ [0.15,10]$\\
$\Delta_{\mathrm{SR}}$ & $3\times10^{-4}\ [10^{-6},10^{-3}]$\\
\bottomrule
\end{tabular}
\end{table}

To reduce sensitivity to rare local-energy outliers, we clip
the real and imaginary parts separately when constructing
the SR energy-gradient estimator. The real part is clipped
within five mean absolute deviations about its batch median,
while the imaginary part is clipped symmetrically about zero within five times the batch mean absolute value of the imaginary part.
Note that this clipping affects only the optimization update,
while reported energies are measured without clipping.

As defined in Sec.~\ref{sec:SR}, $q_{\max}$ controls the kept eigenmodes, whereas $\Delta_{\mathrm{SR}}$ determines the physical step length and the damping $d_{\mathrm{SR}}$ is fixed. Increasing $q_{\max}$ admits
additional update directions, corresponding to more and more redundant parameter changes, while increasing $\Delta_{\mathrm{SR}}$ enlarges the
displacement along the selected direction. Reducing either parameter
can stabilize optimization, but may also suppress useful energy descent.

A controller monitors blockwise energy changes and their uncertainties, where confirmed energy increases or variance explosions trigger rollback to a trusted checkpoint with more conservative values of $q_{\max}$ and $\Delta_{\mathrm{SR}}$. Suspicious energy blocks are checked with
additional, independently evolved walker populations at fixed
parameters to distinguish deterioration of the variational state from
temporary sampling lag.

A flat energy trajectory does not necessarily indicate a variational minimum.
A small $q_{\max}$ can exclude useful directions, while a too small
$\Delta_{\mathrm{SR}}$ can suppress descent along a genuine downhill direction. On a stable
plateau, the controller therefore saves the trusted state and tests
a bounded sequence of less restrictive updates. It first increases
$q_{\max}$ at fixed $\Delta_{\mathrm{SR}}$ and subsequently tests larger $\Delta_{\mathrm{SR}}$.
A statistically resolved improvement is accepted, and optimization
continues from the improved state. Convergence is checked from the absence of resolved further descent, where repeated blocks must show negligible energy drift and stable variance for a total of $10000$ optimization steps.

After optimization, we hold the variational parameters fixed
and measure observables in a separate Monte Carlo run,
evaluating reported energies without clipping. To account
for correlations between successive samples, we divide the
measurement series into consecutive blocks and estimate
standard errors from the fluctuations between their averages.
We check the stability of these estimates by combining
neighboring blocks and comparing the results from the first
and second halves of the run, quoting the largest error
estimate when several block sizes are tested.

\section{Two-body origin of the core Jastrow}
\label{app:core}

\subsection{General rotationally invariant potential}

Consider two identical fermions of mass $M$ with relative coordinate
$\mathbf s=\mathbf r_1-\mathbf r_2$ and separation $s=|\mathbf s|$.
Suppose their rotationally invariant interaction has the form
\begin{equation}
 V(s)=\frac{b}{s^p}+V_{\mathrm{sub}}(s),\qquad
 V_{\mathrm{sub}}(s)=o(s^{-p})
 \label{eq:core_potential}
\end{equation}
with $b>0$ and $p>2$. We use $f(s)=o(g(s))$ to mean
$\lim_{s\to0}f(s)/g(s)=0$, so $V_{\mathrm{sub}}$ is less singular
than the repulsive term $b/s^p$.
The reduced mass is $M/2$, giving the relative kinetic operator
$-\nabla_{\mathbf s}^2/M$ with $\hbar=1$. In the two-body Schr\"odinger equation, a finite energy
is subleading to $b/s^p$ as $s\to0$, so we first solve the
zero-energy relative equation for the leading interaction,
\begin{equation}
 \left[-\frac{1}{M}\nabla_{\mathbf s}^2+\frac{b}{s^p}\right]
 \psi_{\mathrm{2B}}(\mathbf s)=0.
 \label{eq:core_twobody}
\end{equation}

Using polar coordinates $\mathbf s=s(\cos\varphi,\sin\varphi)$ and
$\nabla_{\mathbf s}^2=\partial_s^2+s^{-1}\partial_s
+s^{-2}\partial_\varphi^2$, we write
$\psi_m(s,\varphi)=R_m(s)e^{im\varphi}$, where $m\in\mathbb Z$ is odd due to fermionic antisymmetry and $R_m$ needs to fulfill the radial equation
\begin{equation}
 \left[\partial_s^2+\frac{1}{s}\partial_s
 -\frac{m^2}{s^2}-\frac{Mb}{s^p}\right]R_m(s)=0.
 \label{eq:core_radial}
\end{equation}
Setting $q=(p-2)/2$, $\alpha_{\mathrm{core}}=\sqrt{Mb}/q$, and $z=\alpha_{\mathrm{core}}s^{-q}$,
its solutions are the modified Bessel functions of the first and second kind, respectively, $I_{|m|/q}(z)$ and $K_{|m|/q}(z)$.
As $s\to0$, the first solution grows exponentially, while the second
decays as $e^{-z}$, thus the physically admissible solutions to Eq.~\eqref{eq:core_twobody} are
$\psi_m(s,\varphi)=K_{|m|/q}(\alpha_{\mathrm{core}}s^{-q})e^{im\varphi}$ for odd $m$.

Next, we want to turn to the many-body wavefunction and match it to a solution of this two-body problem as particles 1 and 2 approach one another, such that the kinetic energy then exactly cancels the $bs^{-p}$ divergence of the interaction.

\subsection{Matching to the many-body wave function}

Let $\mathbf C=(\mathbf r_1+\mathbf r_2)/2$ denote the COM of the chosen pair and
$\widetilde{\mathbf R}=(\mathbf r_3,\ldots,\mathbf r_N)$ the remaining spectator particles.
For the ansatz of Eq.~\eqref{eq:ansatz}, we write the full wave
function as
$\psi(\mathbf s,\mathbf C,\widetilde{\mathbf R})
=e^{j(s)}\Phi(\mathbf s,\mathbf C,\widetilde{\mathbf R})$,
where $j(s)$ is the radial core exponent of particles 1 and 2
that we want to determine in order to match the two-body solution. The remainder $\Phi$ contains the Pfaffian, the learned correlation and
envelope terms, and the core factors of all other pairs, so it has the explicit form
\begin{equation}
 \Phi=
 \exp\left[J_{\mathrm{corr}}+J_{\mathrm{env}}
 +\sum_{\substack{i<j\\(i,j)\ne(1,2)}}j(s_{ij})\right]
 \operatorname{Pf}A_\theta .
 \label{eq:core_Phi}
\end{equation}

We now take $s\to0$ at fixed $(\mathbf C,\widetilde{\mathbf R})$,
with no spectator approaching $\mathbf C$ and no other pair at
contact. Writing $\mathbf{s}=s(\cos\varphi,\sin\varphi)$, the remainder can then be expanded as
\begin{equation}
\begin{aligned}
 \Phi(\mathbf s,\mathbf C,\widetilde{\mathbf R})
  &=sA_1(\varphi,\mathbf C,\widetilde{\mathbf R})+O(s^2),
\end{aligned}
\label{eq:core_Phi_expansion}
\end{equation}
where $A_1=\mathbf a_1(\mathbf C,\widetilde{\mathbf R})\cdot(\cos\varphi,\sin\varphi)$ for some $\mathbf{a}_1$, so $A_1$ is a linear combination of $e^{i\varphi}$ and
$e^{-i\varphi}$. The first-order term of $\Phi$ can therefore be
matched to the $m=\pm1$ two-body solutions by enforcing that the many-body wavefunction behaves as $R(s)A_1(\varphi)$ for $s\to0$, where $R(s)=K_{1/q}(\alpha_{\mathrm{core}}s^{-q})$.

To give the leading term of the many-body wave function
$e^{j(s)}\Phi$ this radial behavior, we set
$s e^{j(s)}=R(s)$, hence we need to choose the core Jastrow of the two selected particles as
\begin{align}
 j(s)
 &=\log K_{1/q}(\alpha_{\mathrm{core}}s^{-q})-\log s \notag\\
 &=-\alpha_{\mathrm{core}}s^{-q}
   +\left(\frac q2-1\right)\log s \notag\\
 &\quad+\frac12\log\left(\frac{\pi}{2\alpha_{\mathrm{core}}}\right)
   +O(s^q).
 \label{eq:core_jastrow_term}
\end{align}
This is the pair exponent $j_{\mathrm{core}}(s)$ used in Eq.~\eqref{eq:Jcore} of the main text.
At large $s$, $K_{1/q}(\alpha_{\mathrm{core}}s^{-q})\propto s$, so
$j(s)$ approaches a constant, which only affects the
normalization of the wave function. Thus, near contact of the two particles, the Jastrow contribution in Eq.~\eqref{eq:core_jastrow_term} cancels the leading divergence of the interaction potential, while the wave function keeps its variational freedom beyond short-ranged contact.
Alternatively, our tests using the MSPM interaction as detailed in Sec.~\ref{app:core_interaction} show that the same effect can be achieved by keeping only the first two orders in the expansion of Eq.~\eqref{eq:core_jastrow_term}, but additionally supplying a variational distance $s_c$ at which $j(s)$ is switched to a constant.

\subsection{Relation to the many-body local energy}

We now ask what the factor derived from the two-body problem does to
the full many-body local energy. We hold $\mathbf C$ and
$\widetilde{\mathbf R}$ fixed as above. Writing
$\psi(\mathbf s,\mathbf C,\widetilde{\mathbf R})
=\Psi(\mathbf C+\mathbf s/2,\mathbf C-\mathbf s/2,
\widetilde{\mathbf R})$ and
$\nabla_1^2+\nabla_2^2
=\nabla_{\mathbf C}^2/2+2\nabla_{\mathbf s}^2$, the local energy defined in Eq.~\eqref{eq:localenergy} can be written as
\begin{equation}
 E_L(\mathbf s)
 =-\frac{1}{M}\frac{\nabla_{\mathbf s}^2\psi}{\psi}
  +V(s)+E_{\mathrm{rest}}(\mathbf s),
 \label{eq:core_local_energy}
\end{equation}
where
\begin{equation}
\begin{aligned}
 E_{\mathrm{rest}}={}&-\frac{1}{4M}
 \frac{\nabla_{\mathbf C}^2\psi}{\psi}
 -\frac{1}{2M}\sum_{k=3}^{N}\frac{\nabla_k^2\psi}{\psi}
 +\sum_iV_{\mathrm{trap}}(\mathbf r_i)\\
 &+\sum_{\substack{i<j\\(i,j)\ne(1,2)}}V(\mathbf r_i-\mathbf r_j).
\end{aligned}
\label{eq:core_rest}
\end{equation}
Note that we just omitted explicitly writing out all dependencies, but $\psi$, $E_{\mathrm{rest}}$ and $E_L$ are still
functions of $(\mathbf s,\mathbf C,\widetilde{\mathbf R})$, so Eq.~\eqref{eq:core_local_energy} is exact and no two-body approximation has entered.

Inserting $\psi=e^{j(s)}\Phi$ into its relative kinetic term yields
\begin{align}
 \frac{\nabla_{\mathbf s}^2\psi}{\psi}
 ={}&\mathcal L(s)
 +2j'(s)
 \left(\frac{\partial_s\Phi}{\Phi}-\frac{1}{s}\right)
 +\frac{\nabla_{\mathbf s}^2\Phi}{\Phi},\notag\\
 \mathcal L(s)
 ={}&j''(s)+[j'(s)]^2
   +\frac{3j'(s)}{s}
 =\frac{R''+s^{-1}R'-s^{-2}R}{R},
 \label{eq:core_kinetic}
\end{align}
where a prime denotes the derivative with respect to $s$. The radial equation~\eqref{eq:core_radial} for $m=\pm1$ gives
$\mathcal L(s)=Mb s^{-p}$ exactly, therefore the $b/s^p$ potential
and this part of the local kinetic energy cancel as desired, leaving
\begin{equation}
 E_L=
 -\frac{2j'}{M}
 \left(\frac{\partial_s\Phi}{\Phi}-\frac{1}{s}\right)
 -\frac{1}{M}\frac{\nabla_{\mathbf s}^2\Phi}{\Phi}
 +V_{\mathrm{sub}}+E_{\mathrm{rest}}.
 \label{eq:core_residual}
\end{equation}

To determine the behavior of
the remaining terms, we must take a closer look at the derivatives of $\Phi$
near contact. Let us take $s\to0$ along a direction with $A_1(\varphi)\ne0$ and write $\Phi=sA_1(\varphi)+B$ with $B=O(s^2)$, $\partial_sB=O(s)$, and
$\nabla_{\mathbf s}^2B=O(1)$. Hence
\begin{align}
 \frac{\partial_s\Phi}{\Phi}-\frac1s
 &=\frac{s\partial_sB-B}{s(sA_1+B)}=O(1),\notag\\
 \frac{\nabla_{\mathbf s}^2\Phi}{\Phi}
 &=\frac{\nabla_{\mathbf s}^2B}{sA_1+B}=O(s^{-1}),
 \label{eq:core_remainder_bounds}
\end{align}
where $\nabla_{\mathbf s}^2(sA_1)=0$ because $\partial^2_\varphi A_1=-A_1$. Using the expansion of the modified Bessel function in Eq.~\eqref{eq:core_jastrow_term}, we further have $j'(s)=\sqrt{Mb}\,s^{-p/2}+O(s^{-1})$. Regarding $E_\mathrm{rest}$ in Eq.~\eqref{eq:core_rest}, since $j(s)$ is independent of $\mathbf C, \widetilde{\mathbf{R}}$ the kinetic ratios are
$\nabla_{\mathbf y}^2\Phi/\Phi=O(s^{-1})$ for
$\mathbf y\in\{\mathbf C,\mathbf r_3,\ldots,\mathbf r_N\}$
where we assume that the corresponding second derivatives remain bounded.
The other pair potentials stay
finite, so $E_{\mathrm{rest}}=O(s^{-1})$. Finally, considering all contributions to the local energy in Eq.~\eqref{eq:core_residual}, we then find
\begin{equation}
 E_L(s,\varphi)=V_{\mathrm{sub}}(s)
 +O(s^{-p/2})+O(s^{-1}).
 \label{eq:core_bound}
\end{equation}
We thus successfully removed the leading $\sim bs^{-p}$ divergence of the local energy, so the next leading term is either $V_{\mathrm{sub}}(s)$ or an $O(s^{-p/2})$ contribution from the cross term of $j'(s)$ and $\partial_s\Phi/\Phi$.

\subsection{Interaction of MSPMs and contact sampling}
\label{app:core_interaction}

For the quasi-2D interaction introduced in Appendix~\ref{app:interaction},
the contact expansion is
\begin{equation}
\begin{aligned}
 V(s)={}&\frac{b_5}{s^5}+\frac{b_3}{s^3}+O(s^{-1}),\\
 b_5={}&\sqrt{\frac{\pi}{2}}\frac{\sigma_z^5}{128}
 (48c_{60}+8c_{62}+3c_{64}),\\
 b_3={}&-\sqrt{\frac{\pi}{2}}\frac{\sigma_z^3}{256}
 (16c_{60}+8c_{62}+5c_{64}).
\end{aligned}
\label{eq:core_mspm_contact}
\end{equation}
The coefficients $c_{60},c_{62},c_{64}$ are defined in
Appendix~\ref{app:interaction}, and $\sigma_z$ is the harmonic
oscillator length of the transverse confinement.
We can now read off $p=5$, so $q=3/2$ and $\alpha_{\mathrm{core}}=2\sqrt{Mb_5}/3$ to be inserted in Eq.~\eqref{eq:core_jastrow_term}. Using Eq.~\eqref{eq:core_bound}, we obtain the remaining singularities of the local energy as $s\to0$ to be
\begin{equation}
 E_L(s,\varphi)=\frac{b_3}{s^3}+O(s^{-5/2}).
 \label{eq:core_mspm_bessel_residual}
\end{equation}
The potential term $b_3/s^3$ could in principle be cancelled by
adding $h_3(s)=b_3\sqrt{M/b_5}\,s^{1/2}$ to $j$. However, cancelling the remaining singularity due to the cross terms of $j'(s)$ and higher orders of $\Phi$ is generally not feasible without explicit knowledge of the expansion of $\Phi$ in Eq.~\eqref{eq:core_Phi_expansion}.
Also, in the periodic box, evaluating the core Jastrow in
Eq.~\eqref{eq:core_jastrow_term} at
$d_{\mathrm P}(\mathbf s)=s+O(s^3/L^2)$
instead of $s$ preserves the leading $s^{-5}$ cancellation
but modifies the subleading terms at order $s^{-3}$.
The local energy may therefore still diverge pointwise, so we next
consider how often the corresponding configurations are sampled.

Indeed, using the expansion of the modified Bessel function in Eq.~\eqref{eq:core_jastrow_term}, we get
$e^{j(s)}\sim\sqrt{\pi/(2\alpha_{\mathrm{core}})}\,s^{-1/4}e^{-\alpha_{\mathrm{core}}s^{-3/2}}$
for the MSPM interaction. Along directions with $A_1(\varphi)\ne0$,
the leading behavior of $\Phi$ in Eq.~\eqref{eq:core_Phi_expansion}
and the 2D radial measure give
\begin{equation}
 s\,ds\,|\psi(s,\varphi)|^2
 \propto s^{5/2}e^{-2\alpha_{\mathrm{core}}s^{-3/2}}\,ds
 \quad (s\to0).
 \label{eq:core_sampling}
\end{equation}
For comparison, without the core Jastrow a generic antisymmetric
initial state has $\psi\sim sA_1(\varphi)$ and radial sampling weight
proportional to $s^3ds$. Thus, sampling from the wave function containing the core Jastrow term ~\eqref{eq:core_jastrow_term} for each pair exponentially suppresses the energy outliers that previously destabilized optimization of the initial state.

\FloatBarrier
\onecolumngrid
\section{Effective 2D interaction of microwave-dressed molecules}
\label{app:interaction}

In this appendix, we derive the quasi-2D interactions
for single- and dual-microwave shielding. Assuming each molecule
occupies the transverse harmonic-oscillator ground state with
oscillator length $\sigma_z$, the relative coordinate $z=z_1-z_2$
has the normalized distribution
$e^{-z^2/(2\sigma_z^2)}/(\sqrt{2\pi}\sigma_z)$.
Averaging the 3D potential in Eq.~\eqref{eq:V3D}
over this distribution, as in Eq.~\eqref{eq:V2D},
gives~\cite{shiWherePWaveSuperfluid2026}
\begin{equation}
 V_{\mathrm{2D}}(\rho)
 =\bar C_3u_3(\rho)
 +(c_{60}+c_{62}+c_{64})I_3(\rho)
 -(c_{62}+2c_{64})\frac{\rho^2}{\sigma_z^2}I_4(\rho)
 +c_{64}\frac{\rho^4}{\sigma_z^4}I_5(\rho),
\label{eq:effective2D}
\end{equation}
where $\bar C_3=C_3/\sigma_z^3$. To express the shielding contribution,
we define
$\bar C_{6l}=C_{6l}/\sigma_z^6$ and write
\begin{equation}
 \sum_{l=0,2,4}\bar C_{6l}Y_{l0}(\hat{\mathbf r})
 =c_{60}+c_{62}\cos^2\vartheta+c_{64}\cos^4\vartheta,
\label{eq:shieldingpolynomial}
\end{equation}
where the coefficients, each with units of energy, are
\begin{equation}
\begin{aligned}
 c_{60}=\frac{\bar C_{60}}{\sqrt{4\pi}}
 -\frac14\sqrt{\frac5\pi}\,\bar C_{62}
 +\frac9{16\sqrt\pi}\,\bar C_{64},\qquad
 c_{62}=\frac34\sqrt{\frac5\pi}
 \left(\bar C_{62}-\frac32\sqrt5\,\bar C_{64}\right),\qquad
 c_{64}=\frac{105}{16\sqrt\pi}\,\bar C_{64}.
\end{aligned}
\label{eq:shieldingcoefficients}
\end{equation}
The dimensionless integral expressions in
Eq.~\eqref{eq:effective2D} are
\begin{equation}
\begin{aligned}
 u_3(\rho)&=\frac{\sigma_z^2}{\sqrt{2\pi}}
 \int_{-\infty}^{\infty}dz\,e^{-z^2/(2\sigma_z^2)}
 \frac{2z^2-\rho^2}{(\rho^2+z^2)^{5/2}},\\
 I_n(\rho)&=\frac{\sigma_z^{2n-1}}{\sqrt{2\pi}}
 \int_{-\infty}^{\infty}dz\,
 \frac{e^{-z^2/(2\sigma_z^2)}}{(\rho^2+z^2)^n}.
\end{aligned}
\label{eq:transverseintegrals}
\end{equation}
The dipolar contribution has the closed form
\begin{equation}
 u_3(\rho)=\frac{e^{\rho^2/(4\sigma_z^2)}}{2\sqrt{2\pi}}\bigg[
 \frac{\rho^2}{\sigma_z^2}
 K_1\!\left(\frac{\rho^2}{4\sigma_z^2}\right)
 -\left(\frac{\rho^2}{\sigma_z^2}+2\right)
 K_0\!\left(\frac{\rho^2}{4\sigma_z^2}\right)\bigg],
\label{eq:u36}
\end{equation}
where $K_\nu$ is the modified Bessel function of the second kind.
The remaining three integrals evaluate to
\begin{equation}
 I_3(\rho)=\frac{\sigma_z^5}{8\sqrt{2\pi}\,\rho^5}\Bigg[
 \sqrt{2\pi}\,\frac{\rho}{\sigma_z}
 \left(3-\frac{\rho^2}{\sigma_z^2}\right)
 +\pi e^{\rho^2/(2\sigma_z^2)}
 \operatorname{erfc}\!\left(\frac{\rho}{\sqrt2\sigma_z}\right)
 \times\left(
 \frac{\rho^4}{\sigma_z^4}-2\frac{\rho^2}{\sigma_z^2}+3
 \right)\Bigg],
\label{eq:I3}
\end{equation}
\begin{equation}
 I_4(\rho)=\frac{\sigma_z^7}{48\sqrt{2\pi}\,\rho^7}\Bigg[
 \sqrt{2\pi}\,\frac{\rho}{\sigma_z}
 \left(\frac{\rho^4}{\sigma_z^4}
 -4\frac{\rho^2}{\sigma_z^2}+15\right)
 -\pi e^{\rho^2/(2\sigma_z^2)}
 \operatorname{erfc}\!\left(\frac{\rho}{\sqrt2\sigma_z}\right)
 \times\left(
 \frac{\rho^6}{\sigma_z^6}-3\frac{\rho^4}{\sigma_z^4}
 +9\frac{\rho^2}{\sigma_z^2}-15\right)\Bigg],
\label{eq:I4}
\end{equation}
and
\begin{equation}
\begin{split}
 I_5(\rho)={}&\frac{\sigma_z^9}{384\sqrt{2\pi}\,\rho^9}\Bigg[
 \sqrt{2\pi}\,\frac{\rho}{\sigma_z}
 \times\left(105-25\frac{\rho^2}{\sigma_z^2}
 +5\frac{\rho^4}{\sigma_z^4}-\frac{\rho^6}{\sigma_z^6}\right)\\
 &+\pi e^{\rho^2/(2\sigma_z^2)}
 \operatorname{erfc}\!\left(\frac{\rho}{\sqrt2\sigma_z}\right)
 \times\bigg(\frac{\rho^8}{\sigma_z^8}
 -4\frac{\rho^6}{\sigma_z^6}+18\frac{\rho^4}{\sigma_z^4}
 -60\frac{\rho^2}{\sigma_z^2}+105\bigg)\Bigg].
\end{split}
\label{eq:I5}
\end{equation}
Here $\operatorname{erfc}$ is the complementary error function.

For an attractive potential with
$V_{\mathrm{2D}}(\rho)\to0$ as $\rho\to\infty$, we determine the
minimum position $\sigma$ from $V_{\mathrm{2D}}'(\sigma)=0$ with
$V_{\mathrm{2D}}''(\sigma)>0$. Defining
$\lambda=-2V_{\mathrm{2D}}(\sigma)/E_\sigma$ and
$v(\rho/\sigma)=-V_{\mathrm{2D}}(\rho)/[2V_{\mathrm{2D}}(\sigma)]$,
we obtain the dimensionless form
\begin{equation}
 \frac{V_{\mathrm{2D}}(\rho)}{E_\sigma}
 =\lambda
 v\!\left(\frac{\rho}{\sigma}\right),
 \qquad E_\sigma=\frac{\hbar^2}{2M\sigma^2},
 \label{eq:wellnormalizedpotential}
\end{equation}
where $\lambda$ is the dimensionless interaction strength,
and the well depth is $\lambda E_\sigma/2$.
The dimensionless shape satisfies $v(1)=-1/2$, $v'(1)=0$,
and $v''(1)>0$. Thus $(\lambda,\sigma)$ specify the strength
and characteristic length, while $v$ contains the remaining
dependence on microwave dressing and transverse confinement.

\subsection{Single-microwave shielding}

Single-microwave shielding is a special case of
Eq.~\eqref{eq:shieldingpolynomial}, with
$(c_{60},c_{62},c_{64})=(C_6/\sigma_z^6)(1,0,-1)$, so
the shielding contribution is proportional to
$1-\cos^4\vartheta$.

For a circularly polarized microwave, the reduced dressed-channel
interaction then has the form~\cite{dengEffectivePotentialSuperfluidity2023}
\begin{equation}
 V_{\mathrm{3D}}(\mathbf r)
 =\frac{C_3}{r^3}(3\cos^2\vartheta-1)
 +\frac{C_6}{r^6}(1-\cos^4\vartheta),
\label{eq:singlemw3D}
\end{equation}
where $C_3,C_6>0$ are the dipolar and shielding coefficients.
Its in-plane minimum is at $r_{\mathrm{min}}=(2C_6/C_3)^{1/3}$.
With $\alpha=\sigma_z/r_{\mathrm{min}}$,
transverse averaging using Eq.~\eqref{eq:effective2D} gives
\begin{equation}
\begin{split}
 \frac{V_{\mathrm{2D}}(\rho)}{E_\sigma}
 &=\lambda v_{\mathrm{circ}}\!\left(\frac{\rho}{\sigma}\right),\qquad
 v_{\mathrm{circ}}(s)=-\frac{F_{\mathrm{circ}}(s)}{2F_{\mathrm{circ}}(1)},\\
 F_{\mathrm{circ}}(s)&=2\alpha^3u_3(s\sigma)
 +2\frac{s^2\sigma^2}{\sigma_z^2}I_4(s\sigma)
 -\frac{s^4\sigma^4}{\sigma_z^4}I_5(s\sigma),
\end{split}
\label{eq:singlemwshape}
\end{equation}
where $s=\rho/\sigma$ is the dimensionless separation and
the normalization satisfies $v_{\mathrm{circ}}(1)=-1/2$.
Consequently, fixing $\alpha$ fixes the normalized shape.

\subsection{Dual-microwave shielding}

For simultaneous circular and linear microwave dressing, all three
angular coefficients in Eq.~\eqref{eq:shieldingpolynomial} contribute
to the shielding interaction~\cite{dengTwoManybodyPhysics2025}.
For $C_3,c_{60}>0$, the unaveraged in-plane minimum of the 3D interaction potential is
$r_{\mathrm{min}}=(2\sigma_z^6c_{60}/C_3)^{1/3}$, so that
$C_3/\sigma_z^3=2\alpha^3c_{60}$. Equation~\eqref{eq:effective2D} then gives for the quasi-2D interaction
\begin{equation}
\begin{split}
 \frac{V_{\mathrm{2D}}(\rho)}{E_\sigma}
 &=\lambda v_{\mathrm{dual}}\!\left(\frac{\rho}{\sigma}\right),\qquad
 v_{\mathrm{dual}}(s)=-\frac{F_{\mathrm{dual}}(s)}{2F_{\mathrm{dual}}(1)},\\
 F_{\mathrm{dual}}(s)=2\alpha^3u_3(s\sigma)+I_3(s\sigma)
 +\frac{c_{62}}{c_{60}}&\left[
 I_3(s\sigma)-\frac{s^2\sigma^2}{\sigma_z^2}I_4(s\sigma)\right]
 +\frac{c_{64}}{c_{60}}\bigg[
 I_3(s\sigma)-2\frac{s^2\sigma^2}{\sigma_z^2}I_4(s\sigma)
 +\frac{s^4\sigma^4}{\sigma_z^4}I_5(s\sigma)\bigg].
\end{split}
\label{eq:dualnormalizedshape}
\end{equation}
Here $s=\rho/\sigma$, and $\sigma$ and $\lambda$ are determined
from the minimum of the transversely averaged potential, so that
$v_{\mathrm{dual}}(1)=-1/2$. The shape depends on $\alpha$ and
the two ratios $c_{62}/c_{60}$ and $c_{64}/c_{60}$, while setting these ratios to $0$ and $-1$ recovers
Eq.~\eqref{eq:singlemwshape}.

\FloatBarrier
\par\vspace{1.0\baselineskip}
\twocolumngrid

\section{Jastrow correlations across the gas--droplet transition}
\label{app:interpretation}

In this section, we take a closer look at the Jastrow factor in the PfJMLP wavefunction and how it directly relates to the formation of droplets.

In the periodic box, the Jastrow exponent depends on pair separations,
$J_{\mathrm{box}}=\sum_{i<j}j_{\mathrm{box}}(\mathbf s_{ij})$,
where $\mathbf s_{ij}=\mathbf r_j-\mathbf r_i$. Each factor
$e^{2j_{\mathrm{box}}(\mathbf s_{ij})}$ multiplies the Pfaffian probability.

In the trap, the exponent $j_{\mathrm{trap}}(\mathbf C,\mathbf s)$
also depends on the pair center
$\mathbf C=(\mathbf x_i+\mathbf x_j)/2$, with
$\mathbf x_i=\mathbf r_i-\mathbf R_{\mathrm{COM}}$ and
$\mathbf s=\mathbf x_j-\mathbf x_i$. We evaluate this factor at
$\mathbf C=\mathbf0$ and also exclude the separated COM Gaussian from the envelope Jastrow in Eq.~\eqref{eq:envelopes}.

Now, we average each positive Jastrow pair factor $e^{2j}$ over the separation angle and normalize it to its maximum,
\begin{equation}
\begin{aligned}
 W_J^{\mathrm{box}}(s)&=\frac{1}{2\pi}\int_0^{2\pi}d\varphi\,
 e^{2j_{\mathrm{box}}(s\mathbf e_\varphi)},\\
 W_J^{\mathrm{trap}}(s)&=\frac{1}{2\pi}\int_0^{2\pi}d\varphi\,
 e^{2j_{\mathrm{trap}}(\mathbf0,s\mathbf e_\varphi)},\\
 w_J(s)&=\frac{W_J(s)}{\max_s W_J(s)}.
\end{aligned}
\end{equation}
Here $\mathbf e_\varphi=(\cos\varphi,\sin\varphi)$,
and the maximum is taken separately for each curve over
the displayed separation range.

\begin{figure}[!b]
\includegraphics[width=\columnwidth]{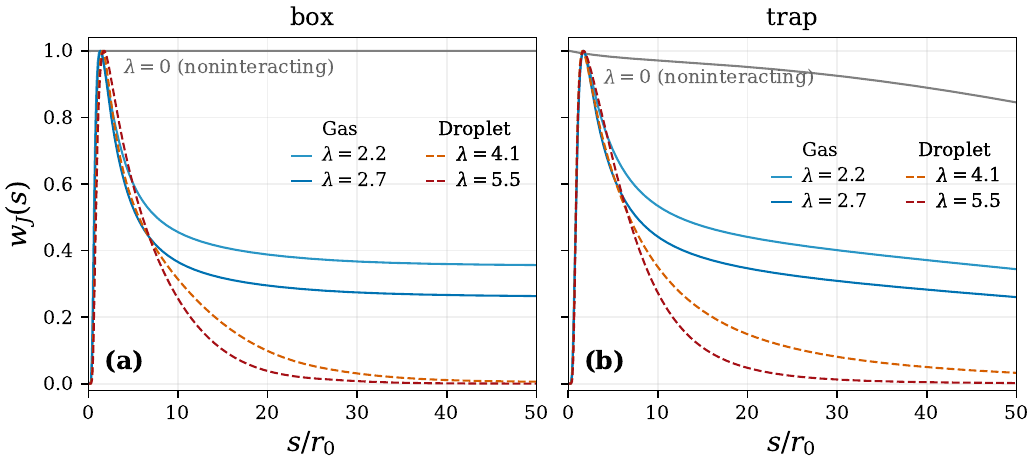}
\caption{Normalized Jastrow pair weights $w_J(s)$ for some PfJMLP states in the periodic box (a) and harmonic trap (b). Blue solid curves show the gas states at $\lambda=2.2,2.7$, orange and red dashed curves show droplets at $\lambda=4.1,5.5$, and gray denotes the noninteracting reference. Curves show the angularly averaged pair factors
$e^{2j_{\mathrm{box}}(\mathbf s)}$ and
$e^{2j_{\mathrm{trap}}(\mathbf0,\mathbf s)}$, normalized to their displayed
maxima. The trap factor is evaluated at pair center $\mathbf C=\mathbf0$
in internal coordinates. Both factors include the learned correlator,
analytic core and envelope, while the separated trap COM Gaussian is excluded.}
\label{fig:jastrow}
\end{figure}

Figure~\ref{fig:jastrow} shows the normalized Jastrow pair factor for the noninteracting system, the gas phase and the droplet phase both in the periodic box and in the harmonic trap.

In the noninteracting case, the box exhibits a nearly constant $w_J$, whereas the trap shows the confining envelope.
For the gas states at $\lambda=2.2,2.7$, the box curves approach finite
plateaus, while the trap envelope produces a gradual decay of this long-distance weight. For the droplets at $\lambda=4.1,5.5$, the weight
falls toward zero, suppressing widely separated pairs and favoring
compact configurations. This clearly shows, that the Jastrow exponent determines whether the PfJMLP state describes a gas or a droplet state, where the wavefunction probability distribution for particle separations far beyond the droplet size are essentially multiplied by zero in the droplet phase.  Also, at short distance, the analytic core suppresses
penetration into the shielding region in both geometries, as expected from Eq.~\eqref{eq:Jcore}.

\section{TBDM from PfJB}
\label{app:additional_results}

\begin{figure*}[t]
\centering
\includegraphics[width=\textwidth]{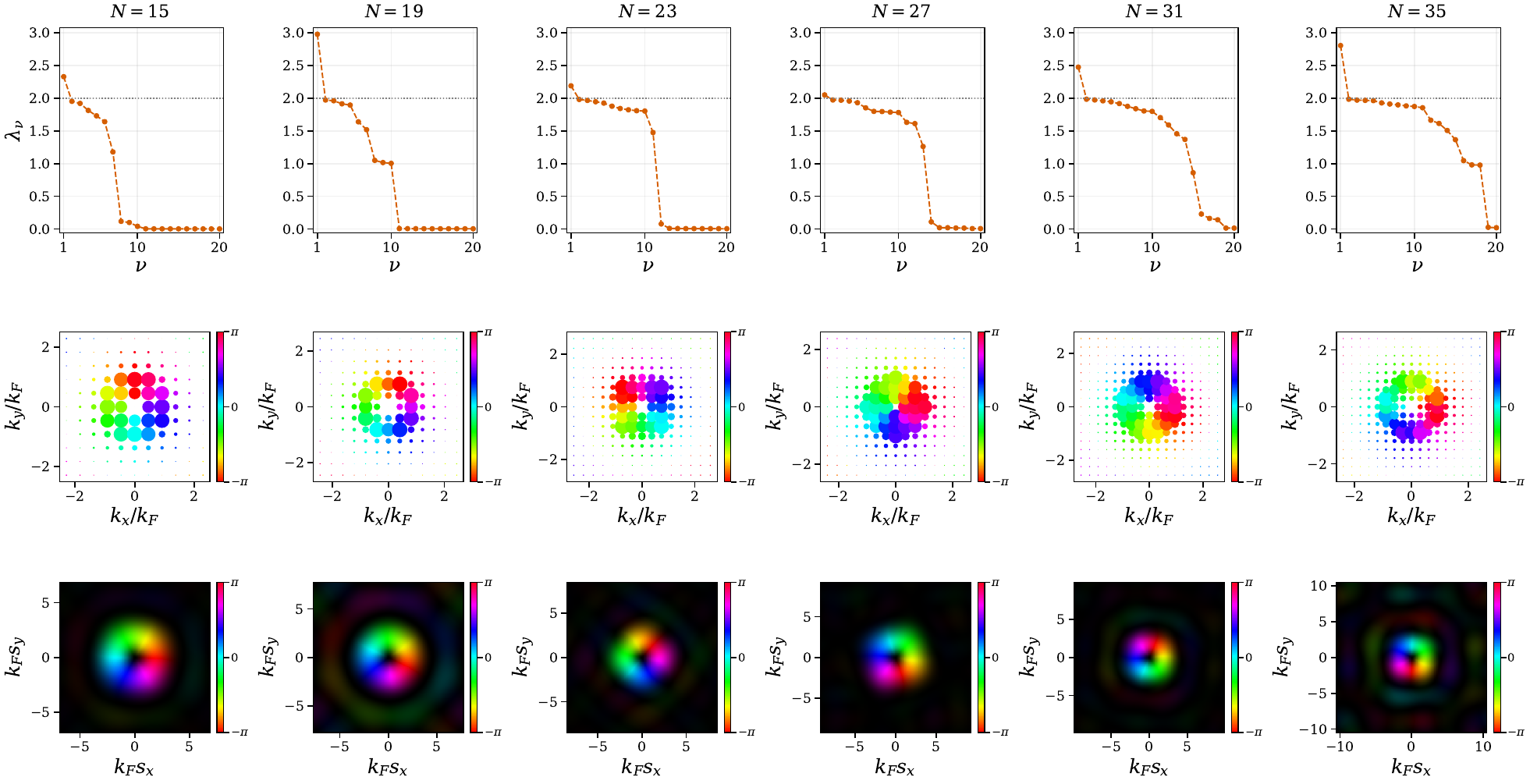}
\caption{Zero-pair-momentum TBDM of the $C_4$-projected PfJB states at
$\lambda=3.5$ and $k_F\sigma=0.7$, with one column per particle number
specified above the panels.
Top row: twenty largest eigenvalues,
where the dotted line marks the Slater-determinant bound $2$.
Middle row: leading eigenfunction in momentum space, with marker area
proportional to its magnitude and color denoting phase.
Bottom row: the corresponding real-space Fourier transform, with hue
denoting phase and brightness encoding magnitude relative to its
panel maximum.}
\label{fig:c4_bf_pair_modes}
\end{figure*}

Figure~\ref{fig:c4_bf_pair_modes} shows the zero-pair-momentum TBDM
of the $C_4$-projected PfJB states at $\lambda=3.5$ for odd pair
numbers $N_{\mathrm p}=(N-1)/2$. For each particle number, we use the lower-energy $m=1$ or $m=3$ component, following the selection described in Sec.~\ref{symmetry}. The results are similar to the PfJMLP results in Fig.~\ref{fig:pfjmlp_jastrow_spectra}, with the leading eigenvalue exceeding the Slater-determinant bound of $2$ and the corresponding eigenfunction showing a $\pm 2\pi$ phase winding around the origin.

\section{From the PfJMLP pairing orbital to a BCS model}
\label{app:orbital_BCS}

Using the pair-annihilation operator $\hat\Delta_{\mathbf0}(\mathbf k)
=\hat c_{-\mathbf k}\hat c_{\mathbf k}$ defined in
Sec.~\ref{sec:TBDM_ODLRO}, we first write the odd-parity BCS state as
\begin{equation}
  |\mathrm{BCS}\rangle
=\hat c^\dagger_{\mathbf0}
\prod_{\mathbf k\in\mathcal K_+}
\left(u_{\mathbf k}-v^*_{\mathbf k}\hat\Delta^\dagger_{\mathbf0}(\mathbf k)\right)|0\rangle.
\label{eq:orbital_BCS_state}
\end{equation}
Here, we choose $u_{\mathbf k}\geq0$,
$v_{\mathbf k}=|v_{\mathbf k}|e^{-i\varphi_{\mathbf k}}$, and
$|u_{\mathbf k}|^2+|v_{\mathbf k}|^2=1$.
The set $\mathcal K_+$ contains one representative of each nonzero
momentum pair $\{\mathbf k,-\mathbf k\}$.

Denoting the number of pairs as $N_{\mathrm p}=(N-1)/2$, we obtain the
unnormalized number-projected BCS state as
\begin{align}
  \hat P_N|\mathrm{BCS}\rangle
  &=\hat c^\dagger_{\mathbf0}
  \sum_{\substack{S\subseteq\mathcal K_+\\|S|=N_{\mathrm p}}}
  \left(\prod_{\mathbf k\in S}-v^*_{\mathbf k}\right)
  \left(\prod_{\mathbf p\in\mathcal K_+\setminus S}u_{\mathbf p}\right)\notag\\
  &\qquad\times
  \prod_{\mathbf k\in S}\hat\Delta^\dagger_{\mathbf0}(\mathbf k)|0\rangle,
\label{eq:orbital_NBCS_state}
\end{align}
where $\hat P_N$ projects onto $N$ particles and the subset
$S\subseteq\mathcal K_+$ contains the $N_{\mathrm p}$ occupied momentum pairs.
The normalization factor reads
\begin{align}
  \mathcal Z_N&=\langle\mathrm{BCS}|\hat P_N|\mathrm{BCS}\rangle\notag\\
  &=\sum_{\substack{S\subseteq\mathcal K_+\\|S|=N_{\mathrm p}}}
  \left(\prod_{\mathbf k\in S}|v_{\mathbf k}|^2\right)
  \left(\prod_{\mathbf p\in\mathcal K_+\setminus S}|u_{\mathbf p}|^2\right),
\label{eq:orbital_ZM}
\end{align}
such that the normalized state is
$|\mathrm{BCS}\rangle_N
=\hat P_N|\mathrm{BCS}\rangle/\sqrt{\mathcal Z_N}$.

\subsection{The single Pfaffian as a number-projected BCS state}

For odd $N$, the PfJMLP wavefunction has a translationally invariant antisymmetric pairing
orbital $\phi(\mathbf r_i-\mathbf r_j)$ and a constant unpaired
orbital $\chi^{(0)}=1$ giving rise to the Pfaffian component
\begin{equation}
  \Phi_N[\phi](\mathbf R)
  \equiv\operatorname{Pf}A(\mathbf{R})
  =\operatorname{Pf}
  \begin{pmatrix}
  [\phi(\mathbf r_i-\mathbf r_j)]_{i,j=1}^N&\boldsymbol1\\
  -\boldsymbol1^{\mathsf T}&0
  \end{pmatrix},
\label{eq:orbital_realspace_Pfaffian}
\end{equation}
where $\boldsymbol1$ is the $N$-component column vector of ones.
We can write the corresponding second-quantized state, up to a
normalization factor, as
\begin{align}
  |\Phi_N[\phi]\rangle
  &\propto\hat c^\dagger_{\mathbf0}
  \left(\sum_{\mathbf k\in\mathcal K_+}
  \phi_{\mathbf k}\hat\Delta^\dagger_{\mathbf0}(\mathbf k)\right)^{N_{\mathrm p}}|0\rangle \notag\\
  &\propto\hat c^\dagger_{\mathbf0}
  \sum_{\substack{S\subseteq\mathcal K_+\\|S|=N_{\mathrm p}}}
  \left(\prod_{\mathbf k\in S}\phi_{\mathbf k}\right)
  \prod_{\mathbf k\in S}\hat\Delta^\dagger_{\mathbf0}(\mathbf k)|0\rangle,
\label{eq:orbital_Pfaffian_state}
\end{align}
where $\phi_{\mathbf k}=\frac1{\sqrt{\mathcal S}}\int_{\mathcal S}d^2r\,
\phi(\mathbf r)e^{-i\mathbf k\cdot\mathbf r}$ is the
Fourier-transformed pairing orbital. Comparing Eq.~\eqref{eq:orbital_Pfaffian_state} with Eq.~\eqref{eq:orbital_NBCS_state}, we find that the Pfaffian defined by its pairing orbital $\phi$ is equivalent to a number-projected BCS state, so we can identify
\begin{equation}
  a_N\phi_{\mathbf k}=-\frac{v^*_{\mathbf k}}{u_{\mathbf k}},
\label{eq:orbital_Bogoliubov}
\end{equation}
where $a_N>0$ fixes the mean particle number of the underlying BCS state to $N$.
Thus the normalized number-projected state is specified by $\phi$,
and we may write $|\mathrm{BCS}\rangle_N=|\mathrm{BCS}(\phi)\rangle_N$,
as in the main text. Its real-space wavefunction then is
$\Phi_N[\phi](\mathbf R)$ up to normalization.

To specify the underlying BCS amplitudes and their momentum profiles,
we introduce the occupation and coherence amplitude
\begin{equation}
  n_{\mathbf k}=|v_{\mathbf k}|^2,
  \qquad
  f_{\mathbf k}=u_{\mathbf k}v_{\mathbf k}^*
  =\sqrt{n_{\mathbf k}(1-n_{\mathbf k})}e^{i\varphi_{\mathbf k}}.
\label{eq:orbital_nf}
\end{equation}
We then fix $a_N$ by the particle-number constraint written over $\mathcal K_+$ as
\begin{equation}
  \langle\hat N\rangle_{\mathrm{BCS}}
  =1+2\sum_{\mathbf k\in\mathcal K_+}n_{\mathbf k}=N,
\label{eq:orbital_parent_number}
\end{equation}
with
\begin{equation}
  n_{\mathbf k}
  =\frac{|a_N\phi_{\mathbf k}|^2}{1+|a_N\phi_{\mathbf k}|^2},
  \qquad
  f_{\mathbf k}
  =-\frac{a_N\phi_{\mathbf k}}{1+|a_N\phi_{\mathbf k}|^2}.
\label{eq:orbital_parent_profiles}
\end{equation}
This fixes a grand-canonical state $|\mathrm{BCS}(\phi)\rangle$
with mean particle number $N$ whose number projection gives the
same single-Pfaffian wavefunction $\Phi_N[\phi](\mathbf R)$.

The Jastrow-correlated PfJMLP state $|\Psi[J,\phi]\rangle$ correspondingly has the real-space representation
\begin{equation}
  \Psi[J,\phi](\mathbf R)
  =e^{J(\mathbf R)}\operatorname{Pf}[A(\mathbf R)]
  =e^{J(\mathbf R)}\Phi_N[\phi](\mathbf R),
\label{eq:orbital_correlated_realspace}
\end{equation}
up to normalization, as in Eq.~\eqref{eq:ansatz}.

\subsection{A single-Pfaffian representation after $C_4$ projection}

Considering particle numbers $N$ corresponding to an odd number of pairs $N_{\mathrm p}$, we first $C_4$-project the NQS wavefunction as described in Sec.~\ref{symmetry}. The projector onto sector $m\in\{0,1,2,3\}$ is
\begin{equation}
  P_m=\frac14\sum_{j=0}^3e^{-imj\pi/2}\hat R^j,
  \qquad
  (\hat R\Psi)(\mathbf R)=\Psi(R\mathbf R),
\label{eq:orbital_C4_projector}
\end{equation}
where $R$ rotates every particle by $90^\circ$ in the periodic square. We find non-zero weight only for $m\in\{1,3\}$ consistent with total
angular momentum $\pm N_{\mathrm p}$ modulo four for a $p_x\pm ip_y$ superfluid. Reflection interchanges these sectors, so their exact spectra are degenerate. However, since they are decoupled, the optimizer can sometimes find a slightly different local minimum of the NQS wavefunction in each sector. For each particle number $N$, we select the lower-energy component $m=1,3$ when the difference is statistically resolved.

Projecting this state gives the coherent superposition
\begin{equation}
  P_m\Psi[J,\phi](\mathbf R)
  =\frac14\sum_{j=0}^3e^{-imj\pi/2}
  e^{J(R^j\mathbf R)}\Phi_N[\phi](R^j\mathbf R),
\label{eq:orbital_projected_sum}
\end{equation}
which is a superposition of four Jastrow-correlated
Pfaffians. Consequently, it cannot in general be identified with
a single number-projected BCS state, even when the Jastrow factor is omitted.

To construct a single-Pfaffian representation, we project the original
pairing orbital itself,
\begin{equation}
  \widetilde\phi(\mathbf r)
  =P_\ell\phi(\mathbf r)
  =\frac14\sum_{j=0}^3e^{-i\ell j\pi/2}\phi(R^j\mathbf r),
  \qquad \ell=\pm1,
\label{eq:orbital_character_projection}
\end{equation}
where $\ell$ is chosen such that $N_{\mathrm p} \ell \equiv m\pmod4$.
The projected orbital then satisfies
$\widetilde\phi(R\mathbf r)=e^{i\ell\pi/2}\widetilde\phi(\mathbf r)$ and since the constant unpaired orbital $\chi^{(0)}$ is invariant under
rotation, the resulting Pfaffian transforms as
\begin{equation}
  \Phi_N[\widetilde\phi](R\mathbf R)
  =e^{i(N-1)\ell\pi/4}\Phi_N[\widetilde\phi](\mathbf R).
\end{equation}
It therefore belongs to the same many-body sector $m$ as the
original projected state $P_m\Psi[J,\phi]$, but each pair factor has the same angular
momentum $\ell$ modulo four. The original projected state can
instead contain pairs with different angular momentum $\ell$ as long as it leads to the same total $m$, for example $N_{\mathrm p}-r$ pairs with angular momentum $\ell$ and an even number
$r$ with angular momentum $\ell\pm2$.

Keeping the unprojected Jastrow factor, we compare the state
$|\Psi[J,\widetilde\phi]\rangle$ with the original projected state
$P_m|\Psi[J,\phi]\rangle$ through the normalized squared overlap
\begin{equation}
  F_N[\widetilde\phi]
  =\frac{|\langle P_m\Psi[J,\phi]\mid
  \Psi[J,\widetilde\phi]\rangle|^2}
  {\|P_m\Psi[J,\phi]\|^2\,\|\Psi[J,\widetilde\phi]\|^2}.
\label{eq:orbital_fidelity_refinement}
\end{equation}
We further optimize the Fourier coefficients of
$\widetilde\phi$ to maximize the normalized squared overlap
between $\Phi_N[\widetilde\phi]$ and $P_m\Phi_N[\phi]$,
while preserving its $C_4$ character.
We then evaluate the Jastrow-correlated fidelity in
Eq.~\eqref{eq:orbital_fidelity_refinement},
obtaining $F_N>0.997$ for all six particle numbers. 

\begin{figure}[!htbp]
\centering
\includegraphics[width=\columnwidth]{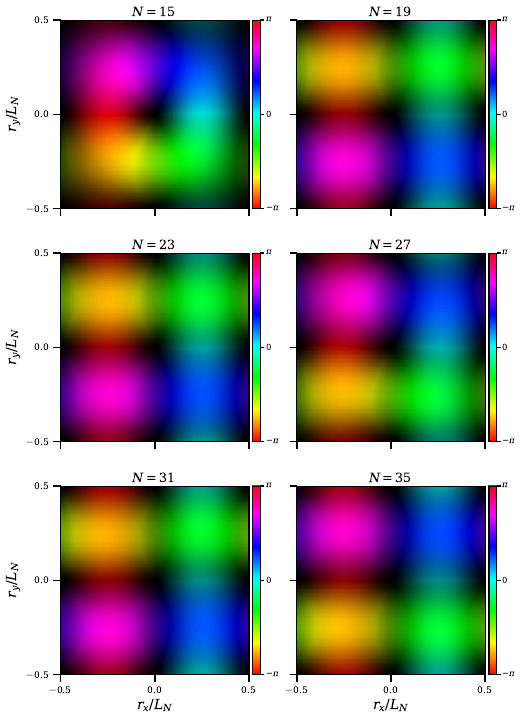}
\caption{Real-space pairing orbitals $\widetilde\phi(\mathbf r)$ of the
single-Pfaffian representation at $\lambda=3.5$ and $k_F\sigma=0.7$,
shown over one periodic box of side $L_N$ for each indicated $N$.
Color denotes phase and brightness encodes relative magnitude.
The winding around the origin is $+2\pi$ for $N=15,27,35$ and
$-2\pi$ for $N=19,23,31$.}
\label{fig:pfjmlp_projected_pairing_orbitals}
\end{figure}

Figure~\ref{fig:pfjmlp_projected_pairing_orbitals} shows the resulting
real-space orbitals $\widetilde\phi$. Their phase winds by $\pm2\pi$
around the central zero, consistent with $p_x\pm ip_y$ pairing, while odd parity and periodicity also impose zeros at half-box displacements.

The nearly perfect overlap of $|\Psi[J,\widetilde\phi]\rangle$ with $P_m|\Psi[J,\phi]\rangle$ allows us then to use
\begin{equation}
  \Psi[J,\widetilde\phi](\mathbf R)
  =e^{J(\mathbf R)}\Phi_N[\widetilde\phi](\mathbf R).
\label{eq:orbital_correlated_candidate}
\end{equation}
in place of
Eq.~\eqref{eq:orbital_projected_sum} to represent the selected
$C_4$-projected state. However, in contrast to Eq.~\eqref{eq:orbital_projected_sum}, the wavefunction in Eq.~\eqref{eq:orbital_correlated_candidate} just uses a single Jastrow-correlated Pfaffian, and thus its Pfaffian part $\Phi_N[\widetilde\phi](\mathbf R)$ directly defines a number-projected BCS state. But still, compared to the unprojected PfJMLP wavefunction in Eq.~\eqref{eq:orbital_correlated_realspace}, its single pairing orbital has a definite character $\ell=\pm1$ modulo four, resolving the previously mixed chiral components of the original unprojected state $|\Psi[J,\phi]\rangle$.
Note that the Jastrow factor is already nearly invariant under $C_4$ rotations,
and replacing $e^J$ by $P_0e^J$ changes the fidelity by less than
$7\times10^{-4}$ for all six states, thus we keep the original
Jastrow factor in Eq.~\eqref{eq:orbital_correlated_candidate}.

\subsection{Individual-$N$ profiles and the number-projected TBDM}

Thus, from the Pfaffian part alone we can directly obtain a corresponding BCS
model from the single-Pfaffian representation of our projected
wavefunction. Replacing $\phi$ by $\widetilde\phi$ in
Eqs.~\eqref{eq:orbital_parent_number} and~\eqref{eq:orbital_parent_profiles}
gives $n_{\mathbf k}^{(N)}=|v_{\mathbf k}|^2$ and
$f_{\mathbf k}^{(N)}=u_{\mathbf k}v_{\mathbf k}^*$ for each $N$ as plotted in Figure~\ref{fig:pfjmlp_orbital_profiles}.

We can now calculate the $\mathbf Q=\mathbf0$ block of the TBDM
for each number-projected BCS model. Following the main text,
we denote the number-projected matrix by $\bar\Gamma_{\mathbf0}$
and its eigenvalues by $\bar\lambda_{\nu,N}^{(\mathbf0)}$.
Ordering the momentum indices as $(\mathbf0,\mathcal K_+,-\mathcal K_+)$ gives
\begin{equation}
  \bar\Gamma_{\mathbf0}
  =\begin{pmatrix}
  0&0&0\\
  0&\bar B&-\bar B\\
  0&-\bar B&\bar B
  \end{pmatrix},
\label{eq:orbital_TBDM_block}
\end{equation}
where $\bar B_{\mathbf k\mathbf p}
=\bar\Gamma_{\mathbf0}(\mathbf k,\mathbf p)$ for
$\mathbf k,\mathbf p\in\mathcal K_+$ is the restriction to one
representative of each momentum pair.
This implies that the nonzero eigenvalues satisfy
$\bar\lambda_{\nu,N}^{(\mathbf0)}=2\bar\beta_{\nu,N}$, where
$\bar\beta_{\nu,N}$ denotes an eigenvalue of $\bar B$.
If $\bar b_{\nu,N}$ is its normalized eigenvector, the corresponding
normalized full pair mode is
$\bar\Phi_\nu^{(\mathbf0)}
=(0,\bar b_{\nu,N},-\bar b_{\nu,N})/\sqrt2$.

For the number-projected state in
Eq.~\eqref{eq:orbital_NBCS_state}, the corresponding expression is
\begin{equation}
  \bar B_{\mathbf k\mathbf p}
  =\begin{cases}
  \displaystyle\frac{n_{\mathbf k}
  \mathcal Z_{N-2}^{(\bar{\mathbf k})}}{\mathcal Z_N},&\mathbf k=\mathbf p,\\[12pt]
  \displaystyle\frac{f_{\mathbf k}f_{\mathbf p}^*
  \mathcal Z_{N-2}^{(\bar{\mathbf k},\bar{\mathbf p})}}{\mathcal Z_N},
  &\mathbf k\ne\mathbf p,
  \end{cases}
\label{eq:orbital_NBCS_TBDM}
\end{equation}
where we define
\begin{align}
  \mathcal Z_{N-2}^{(\bar{\mathbf k})}
  &=\sum_{\substack{T\subseteq\mathcal K_+\setminus\{\mathbf k\}\\|T|=N_{\mathrm p}-1}}
  \left(\prod_{\mathbf q\in T}n_{\mathbf q}\right)
  \left(\prod_{\mathbf q'\notin T\cup\{\mathbf k\}}
  (1-n_{\mathbf q'})\right),\notag\\
  \mathcal Z_{N-2}^{(\bar{\mathbf k},\bar{\mathbf p})}
  &=\sum_{\substack{T\subseteq\mathcal K_+\setminus\{\mathbf k,\mathbf p\}\\|T|=N_{\mathrm p}-1}}
  \left(\prod_{\mathbf q\in T}n_{\mathbf q}\right)
  \left(\prod_{\mathbf q'\notin T\cup\{\mathbf k,\mathbf p\}}
  (1-n_{\mathbf q'})\right).
\label{eq:orbital_restricted_Z}
\end{align}
Here all product indices are restricted to $\mathcal K_+$ and
$T$ contains $N_{\mathrm p}-1$ momentum pairs but excludes $\mathbf k$
or $\mathbf k,\mathbf p$, respectively.
The subscript $N-2$ counts the remaining particles, including the
unpaired zero-momentum fermion.
In practice, we use the momentum grid $\mathcal W_N=\{\frac{2\pi}{L_N}(m_x,m_y):m_x,m_y\in\mathbb Z,\ |m_x|,|m_y|\le m_{\max},\ m_x>0\ \text{or}\ (m_x=0,\ m_y>0)\}$ with cutoff $m_{\max}$ to replace $\mathcal K_+$, where
$L_N=\sqrt{N/n}$ is the box length at fixed density and
$K_N=|\mathcal W_N|$ is the number of momentum grid points.
Since $f_{\mathbf k}=\sqrt{n_{\mathbf k}(1-n_{\mathbf k})}
e^{i\varphi_{\mathbf k}}$, the matrix in Eq.~\eqref{eq:orbital_NBCS_TBDM} is a functional of
$n_{\mathbf k}$ and $\varphi_{\mathbf k}$. Its phase dependence
can be removed by the unitary diagonal matrix
$(D_\varphi)_{\mathbf k\mathbf p}=e^{i\varphi_{\mathbf k}}
\delta_{\mathbf k,\mathbf p}$, so that
\begin{equation}
  \bar B[n,\varphi]
  =D_\varphi\bar B[n,0]D_\varphi^\dagger.
\end{equation}
The eigenvalues therefore depend only on $n_{\mathbf k}$, while
the eigenmodes depend on the pairing phase as well.

\subsection{A common BCS profile and its thermodynamic limit}

\begin{figure}[!htbp]
\centering
\includegraphics[width=\columnwidth]{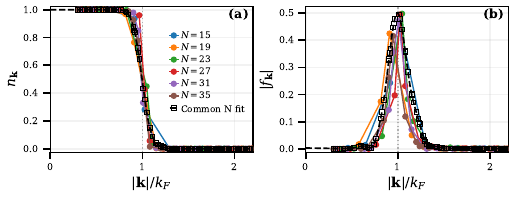}
\caption{Orbital-derived BCS profiles for PfJMLP at
$\lambda=3.5$ and $k_F\sigma=0.7$.
(a) Momentum occupations $n_{\mathbf k}=|v_{\mathbf k}|^2$ averaged over equal-$|\mathbf k|$ shells and
(b) coherence magnitudes $|f_{\mathbf k}|=\sqrt{n_{\mathbf k}(1-n_{\mathbf k})}$,
obtained from the symmetry-preserving, fidelity-refined pairing orbital
$\widetilde\phi$ for each indicated particle number
(colored circles and thin solid lines).
Black dashed lines with open square markers show the common-$N$
occupation fit $\bar n_{\mathbf k}$ and its associated coherence amplitude.}
\label{fig:pfjmlp_orbital_profiles}
\end{figure}

To describe these individual models by one common occupation
profile, we fit $\bar n_{\mathbf k}$ to all individual momentum points. The fitting objective is
\begin{equation}
  \mathcal L[\bar n]=\frac1{|\mathcal N|}
  \sum_{N\in\mathcal N}\frac1{K_N}
  \sum_{\mathbf k\in\mathcal W_N}
  \left[\bar n_{\mathbf k}-n_{\mathbf k}^{(N)}\right]^2,
\label{eq:orbital_common_objective}
\end{equation}
where $\mathcal N=\{15,19,23,27,31,35\}$ contains the used particle numbers.
For $\bar n_{\mathbf k}$, viewed as a function of $\mathbf k/k_F$,
we use a bounded 2D cubic spline satisfying $0\leq\bar n_{\mathbf k}\leq1$
and $\bar n_{R\mathbf k}=\bar n_{\mathbf k}$. We first minimize Eq.~\eqref{eq:orbital_common_objective} and
then reduce the spline curvature while keeping the occupation
root mean squared error below $2\times10^{-4}$ for each $N$.
Finally, the common occupation
profile is normalized to the density $n$ as
\begin{equation}
  n=\int\frac{d^2k}{(2\pi)^2}\,\bar n_{\mathbf k},
  \qquad k_F=\sqrt{4\pi n}.
\label{eq:orbital_common_density}
\end{equation}
The common profiles are shown together with the individual-$N$
results in Fig.~\ref{fig:pfjmlp_orbital_profiles}. For the displayed radial profiles, we first average the
occupation over equal-magnitude shells $|\mathbf{k}|$ for each individual
$N$, and then calculate the radial coherence amplitude $|f_\mathbf{k}|=\sqrt{n_{\mathbf k}
[1-n_{\mathbf k}]}$ from the averaged occupation.

\begin{figure}[!htbp]
\centering
\includegraphics[width=\columnwidth]{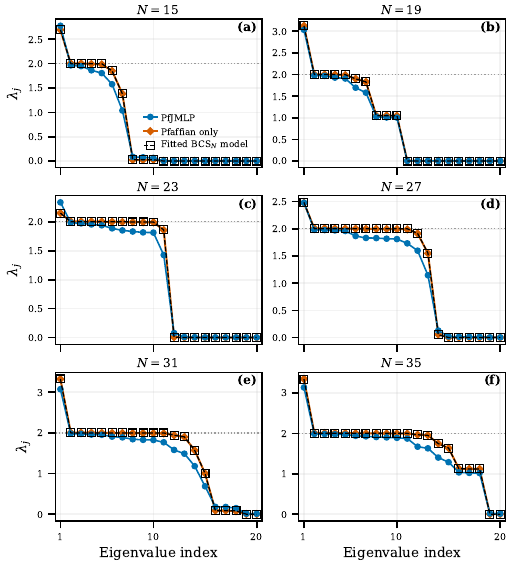}
\caption{Effect of Jastrow correlations on the zero-pair-momentum TBDM
spectrum of PfJMLP at $\lambda=3.5$ and $k_F\sigma=0.7$.
(a--f) Twenty largest eigenvalues for the indicated $N$:
the $C_4$-projected Jastrow-correlated state (blue circles),
the $C_4$-projected bare Pfaffian state (orange diamonds),
and the common orbital-derived number-projected BCS model from the
common profile in Fig.~\ref{fig:pfjmlp_orbital_profiles}
(black dashed lines with open square markers).}
\label{fig:pfjmlp_jastrow_spectra}
\end{figure}

Evaluating the common profile on each finite-$N$ grid gives the
corresponding number-projected spectra. Figure~\ref{fig:pfjmlp_jastrow_spectra} compares the zero-momentum
TBDM spectra of the $C_4$-projected PfJMLP state and its Pfaffian-only
counterpart with the corresponding spectrum of the common-$N$
orbital-derived number-projected BCS model calculated by diagonalizing Eq.~\eqref{eq:orbital_NBCS_TBDM}.
The Pfaffian-only comparison between calculating the zero-momentum TBDM block directly from MC sampling of $P_m \Phi_N[\phi](\mathbf R)$ and from the number-projected BCS model corresponding to $\bar{n}_\mathbf{k}$ tests the single-Pfaffian representation
and the common-$N$ fit. Including the Jastrow factor then shows how the
Jastrow correlations change the spectrum
$\lambda_{\nu,N}^{(\mathbf0)}$ compared to the Pfaffian-only spectrum
$\bar\lambda_{\nu,N}^{(\mathbf0)}$.

For comparison, using Wick's theorem, the corresponding restricted
matrix in the grand-canonical BCS state becomes
\begin{equation}
  B^{\mathrm{BCS}}_{\mathbf k\mathbf p}
  =f_{\mathbf k}f_{\mathbf p}^*
  +n_{\mathbf k}^2\delta_{\mathbf k,\mathbf p}
  =\begin{cases}
  n_{\mathbf k},&\mathbf k=\mathbf p,\\[6pt]
  f_{\mathbf k}f_{\mathbf p}^*,&\mathbf k\ne\mathbf p.
  \end{cases}
\label{eq:orbital_BCS_TBDM}
\end{equation}

For a regular common profile at fixed density, the largest TBDM
eigenvalues of the number-projected and grand-canonical BCS models
grow linearly with $N$ with the same asymptotic slope. Their
finite-size values can differ, but dividing by $N$ gives the
same condensate fraction in the thermodynamic limit.

To obtain the continuum BCS curve in the inset of
Fig.~\ref{fig:pwave_tbdm}(d), we insert the common occupation profile
$\bar n_{\mathbf k}$ and
$|f_{\mathbf k}|=\sqrt{\bar n_{\mathbf k}(1-\bar n_{\mathbf k})}$
in Eq.~\eqref{eq:orbital_BCS_TBDM}.
For clarity, we denote the grand-canonical leading eigenvalue by
$\lambda_{1,N}^{(\mathbf0),\mathrm{BCS}}$, distinguishing it from the
number-projected $\bar\lambda_{1,N}^{(\mathbf0)}$.
The diagonal-plus-rank-one form of $B^{\mathrm{BCS}}$ gives
\begin{equation}
  1=2\sum_{\mathbf k\in\mathcal K_+}
  \frac{|f_{\mathbf k}|^2}
  {\lambda_{1,N}^{(\mathbf0),\mathrm{BCS}}-2\bar n_{\mathbf k}^2}.
\label{eq:orbital_BCS_secular}
\end{equation}
At fixed density $n=N/\mathcal S$, replacing the momentum sum by
an integral gives the smooth continuum reference
\begin{equation}
  1=\frac{N}{n}\int\frac{d^2k}{(2\pi)^2}
  \frac{\bar n_{\mathbf k}(1-\bar n_{\mathbf k})}
  {\lambda_{1,N}^{(\mathbf0),\mathrm{cont}}-2\bar n_{\mathbf k}^2}.
\label{eq:orbital_BCS_continuum}
\end{equation}
The factor of two in Eq.~\eqref{eq:orbital_BCS_secular} converts the
sum over $\mathcal K_+$ into the full momentum plane.
We can then solve Eq.~\eqref{eq:orbital_BCS_continuum} for
$\lambda_{1,N}^{(\mathbf0),\mathrm{cont}}$ by evaluating the integral
using the same 2D common profile $\bar n_{\mathbf k}$.
This provides the thermodynamic reference for the auxiliary orbital-derived BCS model.
The rank-one contribution to $2B^{\mathrm{BCS}}$ has the
single nonzero eigenvalue
$2\sum_{\mathbf k\in\mathcal K_+}|f_{\mathbf k}|^2$.
Since the remaining diagonal contribution has eigenvalues
$2\bar n_{\mathbf k}^2\in[0,2]$, it changes the largest
eigenvalue by at most two. Consequently,
\begin{equation}
  \lambda_{1,N}^{(\mathbf0),\mathrm{BCS}}
  =2\sum_{\mathbf k\in\mathcal K_+}|f_{\mathbf k}|^2+O(1).
\end{equation}
Replacing the sum by an integral therefore gives
\begin{equation}
  \lambda_{1,N}^{(\mathbf0),\mathrm{cont}}
  =\frac{N}{n}\int\frac{d^2k}{(2\pi)^2}
    \bar n_{\mathbf k}(1-\bar n_{\mathbf k})+O(1).
\end{equation}
Dividing by $N$ gives the condensate fraction stated in the
main text. The continuum reference includes the bounded
diagonal contribution, whereas its asymptote is the straight
line $Nf_c^{\mathrm{BCS}}$. The number-projected continuation
additionally includes finite-size shell effects, which become decreasingly smaller in the large-$N$ limit as can be seen in the inset of
Fig.~\ref{fig:pwave_tbdm}(d).

\FloatBarrier
\bibliography{library}
\end{document}